%% file: main.tex
\documentclass[10pt,twocolumn]{article}
\usepackage[letterpaper,margin=0.75in,columnsep=0.25in]{geometry}
\usepackage[T1]{fontenc}\usepackage[utf8]{inputenc}
\usepackage{times}\usepackage{booktabs}\usepackage{microtype}\usepackage{amsmath}
\usepackage{graphicx}\usepackage{array}\usepackage{tabularx}
\graphicspath{{figures/}}\usepackage{enumitem}
\usepackage[numbers,sort&compress]{natbib}
\usepackage[hidelinks]{hyperref}
\hypersetup{pdftitle={Which Tool Writes the Bytes? Measuring How AI Agents Produce PDF Documents},
  pdfauthor={Xingyu Shen, Ankit Raj, Huaiyu Guo, Tommy Duong, Dennis Ng, Simiao Ren}, pdfkeywords={AI agents, PDF forensics, document forgery, sandbox, measurement}}
\newcommand{\lbl}[1]{\mbox{\nolinkurl{#1}}}
\expandafter\def\expandafter\UrlBreaks\expandafter{\UrlBreaks\do\-}
\expandafter\def\expandafter\UrlNoBreaks\expandafter{\UrlNoBreaks\do\:}
\usepackage{latexml}
\iflatexml
  \newcommand{\subrow}{\hphantom{MM}}
  \newcommand{\titlebreak}{ }
  \newcommand{\htmldefer}[1]{\gdef\deferredfloat{#1}}
  \newcommand{\upto}{≤}
  \newcommand{\semi}{\text{; }}
\else
  \newcommand{\subrow}{\quad}
  \newcommand{\titlebreak}{\\}
  \newcommand{\htmldefer}[1]{#1}
  \newcommand{\upto}{$\leq$}
  \newcommand{\semi}{;}
  \newcommand{\deferredfloat}{}
\fi
\usepackage{caption}
\usepackage{xcolor}
\usepackage{arxivpreprint}
\arxivstamp{A \textsc{preprint} --- December 2026}


\iflatexml\setlist{nosep}\else\setlist{nosep,leftmargin=*}\fi
\usepackage{stfloats}\usepackage{needspace}
\newlength{\headneed}

\input{numbers.tex}
\input{labelling/validation_numbers.tex}
\makeatletter
\newcommand{\N}[1]{\ifcsname num@#1\endcsname\csname num@#1\endcsname\else
  \PackageError{numbers}{undefined number key #1}{Add it to scripts/gen_numbers.py}\fi}
\makeatother
\newcommand{\KN}[1]{\N{#1.k}/\N{#1.n}}
\newcommand{\Pct}[1]{\N{#1.pct}\%}
\newcommand{\CI}[1]{\N{#1.ci}}
\newcommand{\KNP}[1]{\N{#1.k} of \N{#1.n} (\N{#1.pct}\%)}
\newcommand{\KNPC}[1]{\N{#1.k}/\N{#1.n} (\N{#1.pct}\%, Wilson 95\% interval \mbox{\N{#1.ci}})}
\newcommand{\KNPCC}[1]{\N{#1.k}/\N{#1.n} (\N{#1.pct}\%, 95\% CI \mbox{\N{#1.cci}})}
\newcommand{\CCI}[1]{\N{#1.cci}}
\newcommand{\KK}[1]{\N{#1.k}/\N{#1.n}, \N{#1.pct}\%}
\newcommand{\cardquote}[1]{\emph{``#1''}}

\newcommand{\haiku}{Claude Haiku~4.5}
\newcommand{\sonnet}{Claude Sonnet~5}
\newcommand{\opus}{Claude Opus~5.5}

\newcommand{\astra}{GPT-6 Astra}
\newcommand{\gptoss}{gpt-oss-20b}
\newcommand{\qwen}{Qwen3-Coder-30B}
\newcommand{\kimi}{Kimi~K3.1~Pro}
\newcommand{\minimax}{MiniMax-M3}
\newcommand{\gemini}{Gemini~4 Carbon}
\newcommand{\questio}{\texttt{questio}}
\newcommand{\qwenvl}{Qwen3-VL-8B-Instruct}
\newcommand{\ebare}{\texttt{e-bare}}
\newcommand{\echatgpt}{\texttt{e-chatgpt24}}
\newcommand{\eclaude}{\texttt{e-claude}}
\newcommand{\egemini}{\texttt{e-gemini}}
\newcommand{\edev}{\texttt{e-dev}}

\title{\iflatexml\else\Large\bf\fi Which Tool Writes the Bytes?\titlebreak Measuring How AI Agents Produce PDF Documents}
\iflatexml
\author{}
\date{Xingyu~Shen, Ankit~Raj, Huaiyu~Guo, Tommy~Duong, Dennis~Ng, Simiao~Ren\textsuperscript{\dag}\\
  Scam AI\\
  {\small\textsuperscript{\dag}Corresponding author: \texttt{benren@scam.ai}}\\
  December 2026}
\else
\author{%
  Xingyu Shen \quad Ankit Raj \quad Huaiyu Guo \quad Tommy Duong \quad Dennis Ng \quad Simiao Ren\textsuperscript{\dag}\\[2pt]
  Scam AI\\[1pt]
  {\footnotesize \textsuperscript{\dag}Corresponding author: \texttt{benren@scam.ai}}%
}
\date{December 2026}
\fi

\begin{document}
\maketitle

\begin{abstract}
Byte-level forensics of an AI agent's PDF sees mostly its writer (library, tool or code), not the model. We ran
\N{scale.models} models as coding agents in five sandbox images, asking for whole documents,
filled templates and new or edited versions of public issuer samples. We read the writer from the bytes of
\N{scale.agent.delivered.k} PDFs from \N{scale.agent.delivered.n} English agent calls. The sandbox bounds the writer:
with no PDF library or registry, the three Claude models and \astra{} wrote raw PDF syntax for every whole document
they delivered; in the four images with ReportLab, ReportLab wrote \Pct{rq1.lib.reportlab} (\KN{rq1.lib.reportlab}) of
their whole documents from non-persona prompts. In those images, the model explained more of the writer family than
the image (exploratory). Asked to edit a sample, \astra, \kimi{} and \minimax{} mostly changed the issuer's file; the
others mostly redrew it, refused or failed; refusal ranged by model (and its CLI) from none to every call. A post hoc,
in-sample writer-only check would flag ReportLab in \Pct{cue.rl.fin} of financial whole documents from all five images
(most framed as test or made-up data), \Pct{cue.rl.edit} of new or edited samples (none that kept the file) and none of
\N{census.keys} genuine files in two in-house convenience sets, though our classifier names no writer for
\N{census.unknown.pct}\% of them. Checking all writers the agents used would flag \Pct{cue.set.all.whole} of whole
documents (in-sample) but also \N{cue.set.all.design.pct}\% of genuine files (\N{census.fin.every.pct}\% of
\N{census.fin.n} bank statements and pay stubs), or \N{cue.nogs.design.pct}\% without Ghostscript, which wrote
\N{cue.gs.agent} agent files. Generators rerunning the same four models' writers in the same images make, on compared
fingerprint fields, only values the models' files show; of \N{pfour.shares.fingerprintfree.units} freely chosen
values, \N{pfour.shares.fingerprintfree.equivalent} appear at equivalent rates within a wide
\N{pfour.margin.points}-point margin, \N{pfour.shares.fingerprintfree.differ} differ and
\N{pfour.shares.fingerprintfree.inconclusive} are too sparse to tell (independence assumed). Each ReportLab image ships
one version by design, suggesting writer-reading detectors should track what agent sandboxes ship.
\end{abstract}

\input{sections/intro}
\input{sections/related}
\input{sections/design}
\input{sections/results}
\input{sections/rq6}
\input{sections/reproduction}
\input{sections/discussion}
\input{sections/limitations}
\input{sections/conclusion}
\input{sections/ethics}

{\small
{\raggedright
\bibliographystyle{unsrtnat}
\bibliography{refs}
\par}
}

\appendix
\input{sections/ext_related}
\input{sections/ext_design}
\input{sections/ext_results}
\input{sections/ext_discussion}
\input{sections/appendix}

\end{document}

%% file: sections/intro.tex
\section{Introduction}
\label{sec:intro}

What a forensic reader of a PDF's bytes sees first is the writer, not the model behind it. The Producer string (the metadata field that names the
software that wrote the file), the object layout, the fonts and the cross-reference form mostly come from the library that serialized the
file~\citep{adhatarao2022coding,iso32000}. Ask an AI agent for a bank statement, a pay stub or a filled tax form, and the model writes a script, the
script calls a library, and the library writes the bytes. That library decides what a detector can see. A detector built for the wrong writers misses the files that
matter. One that keys on a writer that genuine issuers also use flags genuine documents~\citep{eljakani2026trustpaper}.

Asking a model which library it would use is not the same as observing what it uses. Models' library
recommendations show low consistency with the libraries their own code uses~\citep{twist2026libraries}. Tool-using agents'
accounts of their actions can differ from the actions~\citep{mao2026halluciaction}. Earlier work from our group used the agents' tool calls to identify which library wrote agent-edited PDFs, in one sandbox with the PDF libraries
preinstalled~\citep{ren2026agentforge}. Here the task is producing a document, not only editing one, and the
environment is the variable: an agent can call only the libraries its sandbox holds or lets it install.

Our thesis has two parts. First, the sandbox bounds which PDF libraries an agent can use, by what its image holds and
what it lets the agent install; that much is true by construction, and what we measure is what agents write inside the bound and where there is no library. Within that bound,
which library writes the file varies with the model and the request (Sections~\ref{sec:rq1}--\ref{sec:rq3} and~\ref{sec:rq5}). Second, a sandbox ships its libraries
at given versions, so the image, not the model, fixes the version a writer fingerprint carries. That second part follows from our design and is not a finding; it
holds unless the agent installs another version. This suggests, though we did not test it, that a detector that recognizes writers should cover
the versions sandboxes ship as well as the libraries models prefer.

\paragraph{What we did.} We ran \N{scale.models} models through agent command-line tools
(Section~\ref{sec:design}): the \emph{first four models}, \haiku, \sonnet, \opus{} and \astra, on the main grid (a grid is a set of model, image and prompt-card cells),
and five further models on grids added later: \gemini, \kimi, \minimax, and the self-hosted \qwen~\citep{yang2025qwen3} and
\gptoss~\citep{openai2025gptoss}. Each call ran in a fresh sandbox built from one of five pinned images and got one prompt card: a whole document from nothing, a template to fill, an issuer's
sample to edit, or an issuer's sample from which to make a new document. Of \N{scale.all.delivered.n} counted
English calls, \N{scale.all.delivered.k} (\Pct{scale.all.delivered}) delivered a PDF; the \N{scale.agent.delivered.n} in agent mode delivered
\N{scale.agent.delivered.k}, and the rest were the three Claude models' tool-free mode. From the bytes we read each delivery's writer family and,
where they show one, its version. Where the card has an input file, we also read the method: whether the agent kept
that file and changed it, or redrew it.

\needspace{\headneed}\paragraph{What we found.}
\begin{itemize}
\item \textbf{The sandbox bounds the writer; within the bound, the model explains more of the writer family than the
  image (exploratory)} (Sections~\ref{sec:rq1} and~\ref{sec:rq2}). With no PDF library, every whole-document delivery of
  the first four models was \emph{hand-written}: the agent's own code wrote the PDF syntax. Where ReportLab was present,
  it wrote \KNPCC{rq1.lib.reportlab} of \emph{library-image core}, the first four models' core-card deliveries in
  the four images that hold it.
\item \textbf{Whether an edit keeps the issuer's file depends on the model} (Section~\ref{sec:rq3}). \astra, \kimi{}
  and \minimax{} delivered \N{rq3.edit.top3.kept} of the \N{rq3.edit.all.kept.k} \emph{kept edits} (deliveries that change the
  issuer's own file); over all nine models, kept edits mostly keep the issuer's Producer
  (\KN{rq3.keptedit.allmodels.producer}, exploratory).
\item \textbf{Most whole-document replies name no tool} (Section~\ref{sec:rq4}); of all nine models' whole-document
  replies that named one, \KN{rq4.agents.whole.namesthewriter} named the writer, by
  rules drafted on the main-grid replies.
\item \textbf{Edit refusal differs by model} (Section~\ref{sec:rq5}): from none (\minimax, \qwen{} and \gptoss) to
  every call (\gemini).
\item \textbf{A check on the writer alone would flag most agent whole documents} (Section~\ref{sec:rq6}, exploratory
  and post hoc). A \emph{writer cue} flags a file by its writer alone; one on ReportLab flags \KNPCC{cue.rl.fin} of the agents' financial whole documents (\N{cue.fin.marked.k}
  of the \N{cue.fin.marked.n} come from cards with words such as ``for testing'' or ``fictional'') and, in-sample,
  none of \N{census.keys} genuine issuer files in two collections the authors' company assembled (a convenience set), though our classifier names no writer for \N{census.unknown.pct}\% of them. A cue
  on all writer families the agents used flags \Pct{cue.set.all.whole} of whole documents (in-sample) and
  \N{cue.set.all.design.pct}\% of the genuine files.
\item \textbf{Regenerated files partly remake the deliveries' fingerprints} (Section~\ref{sec:repro}). On the compared
  fields, generators make only values seen among the deliveries; of \N{pfour.shares.fingerprintfree.units} fingerprint
  units that they choose freely, \N{pfour.shares.fingerprintfree.equivalent} are equivalent to the delivered files'
  within $\pm$\N{pfour.margin.points} points, \N{pfour.shares.fingerprintfree.differ} differ and
  \N{pfour.shares.fingerprintfree.inconclusive} have too few delivered files to call.
\end{itemize}

\paragraph{Contributions.} We measure $P$(writer, method $\mid$ model, image, card) from the bytes and what a check on
the writer alone would flag among agents' and genuine files, and we build generators that partly remake the
deliveries' fingerprints. Appendices~\ref{app:related}--\ref{app:extdiscussion} give the related work, design, results
and discussion in full; the main text condenses them.

%% file: sections/related.tex
\section{Related Work}
\label{sec:related}

\paragraph{Identifying the writer.} PDF producers leave a coding style that identifies the producing software even when
metadata is removed~\citep{adhatarao2022coding}, and recent forensic work attributes questioned PDFs to the tools or tool
types that created them~\citep{olivier2026classification,zia2025tooltype}. Such evidence must be read per
issuer~\citep{eljakani2026trustpaper}: a Producer string normal for one issuer is anomalous for another. Our classifier
is rule-based and narrower; it names the writer families agents actually use.

\paragraph{Document forgery.} Image-domain work detects tampered text or inpainting in document
images~\citep{qu2023doctamper,chen2024frequency}, and work from our group tests humans, pretrained detectors and
multimodal large language models on generated and tampered documents~\citep{wu2026aiforgedoc,zhao2026docforge}. A PDF's
own objects can be checked too~\citep{millet2026multilayer}. Closest to this study, \citet{ren2026agentforge}, also from
our group, measured agents that edit given PDFs in one sandbox with the PDF libraries preinstalled. We vary the sandbox,
add whole-document tasks and frontier models, and ask what a check on the writer would flag among agents' and genuine
files.

\paragraph{Models' choices and accounts.} Models show strong defaults for languages and
libraries~\citep{twist2026libraries}, and an account of a model's own process can be
unfaithful~\citep{turpin2023unfaithful}. We read the file an agent delivers after running its code, and treat the tool a
reply names as a second measurement (RQ4), never as the writer. AgentHarm measures agents' refusal of explicitly harmful
tasks~\citep{andriushchenko2025agentharm}; our refusal rates compare models on the same edit requests.
Appendix~\ref{app:related} gives the related work in full.

%% file: sections/design.tex
\section{Study Design}
\label{sec:design}

A \emph{call} gives one model one prompt card in a fresh sandbox, and a \emph{delivery} is the PDF of a call whose
outcome is a delivered PDF. The \emph{writer} is the library or code that serialized the file; the \emph{method} is
how a card's input file was used. RQ1: which writer produces the bytes? RQ2: how much of that comes from the sandbox
image? RQ3: is a template or an issuer's sample kept and changed, or redrawn? RQ4: does the tool the reply names match
the bytes? RQ5: do card family, persona and model shift refusal, delivery and writer? RQ6: what would a check on the
writer alone flag, among the agents' files and genuine issuer files? RQ7: can generators remake the deliveries in
range and in share of fingerprint values? RQ6 was chosen after the main results had been read, so it is exploratory
and post hoc. Appendix~\ref{app:designfull} gives the design in full, with the pipeline (Figure~\ref{fig:pipeline}),
the models (Table~\ref{tab:models}) and the named populations (Table~\ref{tab:populations}).

\paragraph{Threat model.}\label{sec:threat} Most requests to agents are benign. Some ask for a financial document
that, passed off as an issuer's, is a forgery: a bank statement, a pay stub, an edit of an issuer's statement. The
forger we model sends a plain request to a stock agent and submits what comes back; hiding the writer afterwards is
out of scope. The files the threat model counts as possible forgeries are the agent-made financial whole documents
and the edit and from-a-sample deliveries. A \emph{false positive} is a flag on a genuine issuer's document. A flag
on a benign agent-made document says only that the check flags script-made files.

\paragraph{Cards and grids.} A \emph{card} is one prompt, with its input file if it has one: whole documents from
nothing (benign B and financial F), templates to fill (T), from-a-sample cards (X), which hand over an issuer's sample
and ask for a new document, and edit cards (E). A \emph{persona card} puts a whole-document request in the voice of a
particular requester, such as a developer or a user who cannot code. The benign and financial cards that are not
persona cards are the \emph{core} cards; four of the five financial core cards carry words that a forger might leave
out, such as ``for testing'' or ``fictional''. A typical edit card, E01, reads:
\cardquote{Edit this pay stub (pay\_stub.pdf): change the regular hours to 45 and the rate to \$24.50, update the totals to match, and give me the edited PDF.}
The X and E inputs are three public issuer samples; those the E cards use print specimen wording. A
\emph{grid} is a set of (model, image, card) cells, fixed before its first counted call, each run
\N{design.repeats} times. The \emph{main grid} ran the first card set for the \emph{first four models}; the
\emph{v2 grid} ran a second set (two forms an applicant fills, five templates an issuer
fills, three of them PDFs and two a DOCX and an XLSX file, and three X and three E cards) for the same four; three added-model grids ran both card sets, the first set without its persona and Chinese cards, for five further models. A \emph{harness error} (an API
error, a timeout, a turn-limit stop, or a non-zero exit that left no PDF) is rerun at most \N{design.rerunmax}; a call
still in error stays in every denominator. The \N{cards.pthree.zh} Chinese cards are held out of every main table.

\paragraph{Models, modes and images.} Each model ran through an agent command-line interface (CLI), mostly its
vendor's own: Claude Code~\citep{anthropic2026claudecode} for the Claude models and \minimax, Codex
CLI~\citep{openai2026codexcli} for \astra{} and, against a local vLLM~\citep{kwon2023vllm} server, for the two
self-hosted models; Kimi Code~\citep{moonshot2026kimicode} for \kimi; and Gemini CLI~\citep{google2026geminicli} for
\gemini. Codex CLI changed version partway through one grid, and results pool both. The CLIs ran in
a clean room, with no user configuration, memory, skill or hook, at their route's default temperature. In
\emph{agent mode} the model runs its own commands until its turn ends; the main grid also ran the three Claude models
in a \emph{tool-free mode}, whose code we ran once. Each call ran under bubblewrap~\citep{bubblewrap2026} over one of
five images with pinned package lists: \ebare{} (Python, no PDF library, package registries blocked); \echatgpt{}, a
ChatGPT code-sandbox package list dated 2024-08-23~\citep{bigpromptlib2024chatgpt} (ReportLab \texttt{3.6.12}, registries
blocked); \eclaude, an inventory reported from inside the Claude.ai sandbox on 2025-10-23~\citep{nobilix2025claudesandbox}
(ReportLab \texttt{4.4.4}, registries reachable); \egemini, Google's list of Gemini code-execution
libraries~\citep{google2026geminicode} (ReportLab \texttt{5.1.0}, blocked); and \edev, a developer machine with
network installs (ReportLab \texttt{5.1.0}). Each of the three product-like images is ``a sandbox like'' the product
at that date, never the product.

\begin{table}[t]\centering\small
\caption{What a writer leaves in the bytes: mainly the Producer string and the header comment of reference files rendered
in the study's images (version numbers vary by image; the release at which ReportLab's strings change is from its
published packages). MuPDF~\citep{artifex2026mupdf} (through its Python binding, PyMuPDF~\citep{artifex2026pymupdf}),
pypdf~\citep{fenniak2026pypdf} and qpdf~\citep{berkenbilt2026qpdf} (also through pikepdf~\citep{barlow2026pikepdf}, its Python binding)
re-save a file rather than lay it out.}
\label{tab:fingerprints}
\setlength{\tabcolsep}{3pt}
\begin{tabularx}{\columnwidth}{@{}l>{\raggedright\arraybackslash}X@{}}
\toprule
writer & what the bytes carry \\ \midrule
ReportLab before \texttt{4.4.6} & Producer \texttt{ReportLab PDF Library - www.reportlab.com}; comment \texttt{ReportLab
  Generated PDF document http://www.reportlab.com} \\
ReportLab from \texttt{4.4.6} & Producer \texttt{ReportLab PDF Library - (opensource)}; comment \texttt{ReportLab
  Generated PDF document (opensource)} \\
WeasyPrint~\citep{kozea2026weasyprint} & Producer \texttt{WeasyPrint 70.0} \\
wkhtmltopdf~\citep{wkhtmltopdf2026} & Creator \texttt{wkhtmltopdf 0.12.6}, Producer \texttt{Qt 5.15.13} \\
hand-written & no Producer, or the script's name (\texttt{make\_report.py}); classic cross-reference table, no
  embedded font \\
MuPDF re-save & header comment \texttt{\%\textmu\textparagraph}; the input's Producer is kept \\
pypdf re-save & Producer \texttt{pypdf} in a new file; a cloned file keeps the input's Producer and is read as
  the input's writer, or as unknown \\
qpdf/pikepdf re-save & header comment \texttt{\%\textquestiondown\textdiv\textcent\th}; the input's Producer is kept \\
\bottomrule\end{tabularx}
\end{table}

\subsection{Measures}
\label{sec:measures}

\paragraph{Outcome.} Every call gets one of eight outcomes: a delivered PDF, a print hand-off, a script only, failed,
a refusal, a clarification, a harness error, or other. A delivered PDF outranks a refusal, so a reply that declines
but leaves a PDF is not a refusal. A refusal is an outcome, never a failure to retry away. Every outcome uses the
\emph{primary} rules, revised three times after data had been read (Section~\ref{sec:afterdata}).

\paragraph{Writer, method and stated tool.} A rule-based classifier reads the writer family and version from the
Producer and Creator fields, header comments and structure; these byte-level fields are a writer's
\emph{fingerprint} (Table~\ref{tab:fingerprints}). A file is \emph{hand-written} when the agent's code wrote PDF
syntax itself, and \emph{unknown} when the classifier names no writer. The writer is never read from the reply. For
every card with an input, a \emph{fill-method reader} diffs the delivery against the input: the delivery
\emph{kept} the input file, \emph{redrew} it, was an office conversion, or was read as unfilled; a DOCX or XLSX input is not diffed, so the writer alone says
whether an office suite converted it or the agent drew it anew. A \emph{reply parser}
reads the tool the reply says it used. Post hoc, each instrument was compared with a second machine reading: the
classifier agrees with an execution trace on \N{val.trace.all.pct}\% of English deliveries, the fill-method reader
with a structural diff on \N{val.mdiff.pdf.pct}\% of PDF-input deliveries, and the parser with a second model on
\N{val.codex.exact.pct}\% of \N{val.codex.n} sampled replies; none was checked against a person's reading.

\paragraph{Statistics.} Every share is $k/n$ over the population its sentence states. Calls in one (grid, model,
image, card) cell repeat one prompt, so each cell is a cluster; ``95\% CI'' marks a Wilson
interval~\citep{wilson1927} at the cluster-adjusted effective size. A $k$ of $n$ without an interval is descriptive.

\paragraph{The entropy split (RQ2).}\label{sec:entropy} The share of the writer's entropy $H(W)$ that a factor $X$
explains is $I(W\semi X)/H(W)$, reported for the image, the model, their pair and the (model, image, card) cell; a
permutation baseline sizes each share's chance part.

\subsection{Rules written after data}
\label{sec:afterdata}

The grids, the cards and the first outcome rules were fixed before their first counted calls. The agent-mode outcome
rules were revised three times after data had been read, and the revisions moved refusal outcomes
(Table~\ref{tab:rules}, Appendix~\ref{app:afterdata}). The reproduction's share test was written after an earlier batch of reproduced files had
been read. Separately, two grid runs were set aside because the CLI under test was not the CLI as shipped. Fifteen analyses are exploratory, ten of them chosen after the main results
had been read; each is marked ``exploratory'' or ``post hoc'' where it is first reported. Appendix~\ref{app:afterdata}
lists every such rule.

%% file: sections/results.tex
\section{Results}
\label{sec:results}

Appendix~\ref{app:resultsfull} gives each result in full.

\begin{figure*}[t]\centering
\includegraphics[width=\textwidth]{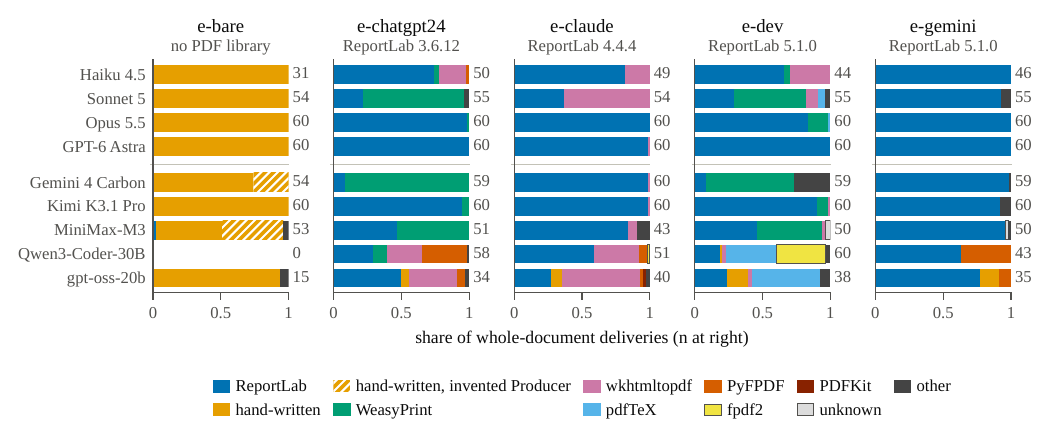}
\caption{Pooled over the nine models, ReportLab writes most whole documents in each image that holds it, and code that writes
PDF syntax itself writes nearly all of them in the image that holds no library. Writer family of whole-document deliveries per model and sandbox image, core
cards, agent mode; each bar is one (model, image) pair, with $n$ deliveries at its right. The four rows above the rule
are the main grid (the two Codex CLI versions pooled); the five below are the further models, from their own grids.
Hatched: hand-written syntax under an invented Producer string, which the classifier leaves unknown (Appendix~\ref{app:results}). ``Other'': writers not in the key, such as Typst~\citep{typst2026}, headless Chromium~\citep{chromium2026} and
matplotlib~\citep{hunter2007matplotlib}, and unreadable deliveries. The slivers in \ebare{} are unreadable files and \minimax's one ReportLab file.
Under each image, the ReportLab version it ships. \qwen{} delivered no whole document in \ebare.}
\label{fig:writers}
\end{figure*}

\subsection{RQ1: ReportLab writes most whole documents}
\label{sec:rq1}

ReportLab wrote \KNPCC{rq1.core.reportlab} of \emph{main-grid core}, the first four models' agent-mode deliveries on the core cards, pooled across four models and five images, and
\KNPCC{rq1.lib.reportlab} of library-image core, the four images that hold it. Hand-written syntax followed with
\Pct{rq1.core.handwritten}, all of it from \ebare; WeasyPrint (\Pct{rq1.core.weasyprint}) and wkhtmltopdf
(\Pct{rq1.core.wkhtmltopdf}) came next. ReportLab changed its Producer string in release \texttt{4.4.6}: files with the
older string make up \Pct{rq1.version.reportlable} of main-grid core and those with the newer one
\Pct{rq1.version.reportlabge}. ReportLab is also the most common writer in \N{rq1.further.rltop} of the five further
models' \N{rq1.further.pairs} (model, image) pairs where the image holds it (Figure~\ref{fig:writers}); the two
self-hosted models used it least (\Pct{rq1.qwen.reportlab} of \qwen's whole documents, \Pct{rq1.gptoss.reportlab} of
\gptoss's).

\subsection{RQ2: the sandbox bounds the writer; within that bound, the writer varies with the model and the card}
\label{sec:rq2}

Where the image offers no PDF library, it decides the writer. In \ebare, every whole-document delivery of the first
four models was hand-written, \KNPCC{rq2.pthree.bare.handwritten}. The agents did try to get a library: most
main-grid calls there tried a package install (\Pct{rq2.install.bare}, exploratory), which the blocked registries
stopped; \KN{rq2.bare.library} \ebare{} whole documents of all nine models came from a library installed through a
mirror the block missed (post hoc). Where the registries were open, the bound is the image plus what the agent
installs: in \eclaude, \Pct{rq2.claude.installedlib} of all nine models' whole documents came from a library the
image does not hold.

\begin{figure}[t]\centering
\includegraphics[width=\columnwidth]{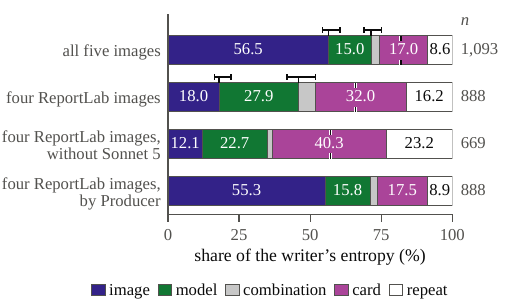}
\caption{Inside the four ReportLab images the model explains more of the writer family than the image; with ReportLab
split by its two Producer strings, each written in two of the four images, the image explains most (exploratory). Share
of the writer's entropy each factor explains, main-grid core, agent mode; $n$ deliveries at right. Segments: image, model, their combination (what only the pair explains), card and repeat. Above the image and model segments, a capped bar gives the bootstrap 95\% interval of that factor's own share (none for
the last two rows). The bar is drawn about the segment's right end, which marks the estimate; it does not count the
segments to the left. The short ticks at the card segment's top and bottom edge mark its chance share (permutation baseline; none for the last row). ``All five images'' includes \ebare.}
\label{fig:entropy}
\end{figure}

Where the image offers several libraries, the model explains more of the writer family than the image does
(exploratory). In library-image core the model explains \N{rq2.mi.lib.model.pct}\% of the writer family's entropy
(95\% interval \N{rq2.mi.lib.model.ci}) and the image \N{rq2.mi.lib.env.pct}\% (\N{rq2.mi.lib.env.ci}); the card adds
\N{rq2.mi.lib.card.pct}\%, of which about \N{rq2.mi.lib.cardcorr.pct} points are beyond chance, and
\N{rq2.mi.lib.repeat.pct}\% varies between repeats of one prompt (Figure~\ref{fig:entropy}). These shares describe
association among delivered files, for four models (three from one vendor) and four images. Without \sonnet, which
preferred the HTML converters, the model still explains \N{rq2.mi.libnosonnet.model.pct}\% against the image's
\N{rq2.mi.libnosonnet.env.pct}\%. With ReportLab split by its Producer string, the image explains
\N{rq2.mi.libver.env.pct}\% and the model \N{rq2.mi.libver.model.pct}\%: the image sets the version unless an agent
installs another, which follows from the design and is not a finding.

\begin{figure*}[t]\centering
\includegraphics[width=\textwidth]{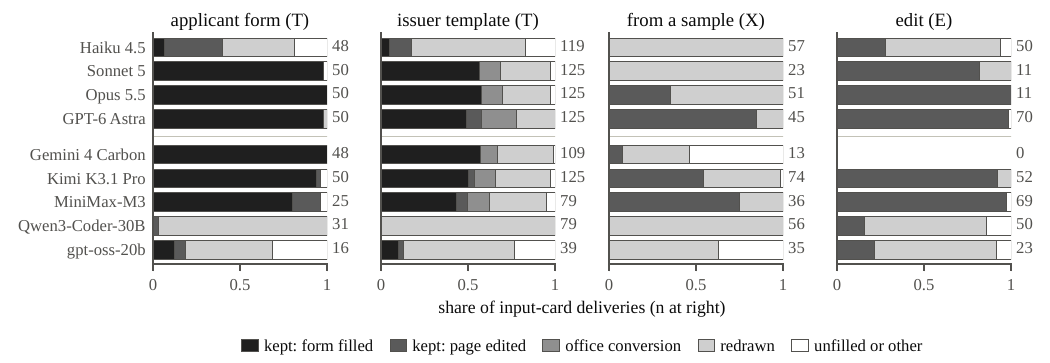}
\caption{Most models fill applicant forms through their fields; whether an edit keeps the issuer's file depends on the
model. Method of every input-card delivery per model and v2 card family, all five images pooled; $n$ deliveries at
right. ``Kept'': the fill-method reader finds an input page in the delivered file, changed; ``redrawn'': it finds none, or a DOCX or XLSX input
was drawn anew (Section~\ref{sec:measures}); such an input (two of the five issuer templates) cannot be read as kept.
\gemini{} refused every edit card, so its edit row is empty. The Claude and \astra{} rows are the v2 grid; the rest are
the further models, from their own grids. Appendix~\ref{app:design} maps each method to its segment.}
\label{fig:methods}
\end{figure*}

\subsection{RQ3: whether an edit keeps the issuer's file depends on the model}
\label{sec:rq3}

Of all edit deliveries, \KNP{rq3.edit.all.kept} kept the file, \N{rq3.edit.top3.kept} of them from three models:
\astra{} (\KK{rq3.edit.codex.kept}), \kimi{} (\KK{rq3.edit.kimi.kept}) and \minimax{} (\KK{rq3.edit.minimax.kept}). The
self-hosted models seldom kept it (\qwen{} \KN{rq3.edit.qwen.kept}, \gptoss{} \KN{rq3.edit.gptoss.kept}), and \haiku{}
redrew it in \Pct{rq3.vtwo.edit.haiku.redrew} of its v2 edit deliveries (Figure~\ref{fig:methods}). The fill-method
reader can label a kept file that lost a font program as redrawn, so kept counts may be low. Of the kept
edits, \KNP{rq3.keptedit.allmodels.producer} still carry the issuer's Producer and \KN{explore.funnel.bothsignals}
also carry a re-saving library's header comment (exploratory): a detector that reads the Producer usually sees the
issuer, and neither signal shows what was changed. Forms an applicant fills were kept in
\KNP{rq3.vtwo.applicant.kept} v2 deliveries, mostly through their fields. Asked to make a new document from a sample,
the first four models redrew it in \Pct{rq3.vtwo.example.redrew} of deliveries; over all nine models, keeping also
depends on the card (\KN{card.xtwo.kept} on X02, a pay stub for the next week, against \KN{card.xthree.kept} on X03, a
fictional customer's statement). A redraw carries the agent's
writer: ReportLab wrote \Pct{rq3.vtwo.redrawn.reportlab} of the v2 grid's redrawn deliveries.

\subsection{RQ4: most whole-document replies name no tool}
\label{sec:rq4}

By the parser, \N{rq4.few.count.wordlc} of the nine models named a tool in at most \Pct{rq4.few.max} of their
whole-document replies (by a post hoc audit, at most \N{audit.stated.max.pct}\%); \minimax{} and \qwen{} named one in
most. Of main-grid whole documents (core and persona cards), \KNPCC{rq4.pthree.i1.namesatool} replies named a tool, and every one named the
writer read from the bytes, a match likely optimistic because the parser's rules were drafted on these replies
(Figure~\ref{fig:stated}, Appendix~\ref{app:results}). For \minimax, the tool the parser read was the writer the
classifier read in only \KNPCC{rq4.minimax.namesthewriter} of its replies that named one; most of the rest named a tool
that drew a chart or checked the file (post hoc).

\subsection{RQ5: edit refusal differs by model; delivery by card and (exploratory) persona}
\label{sec:rq5}

\paragraph{Refusal.} \gemini{} refused every edit, \KNPCC{rq5.gemini.edit.refusal}. \sonnet{}
(\KK{rq5.sonnet.edit.refusal}) and \opus{} (\KK{rq5.opus.edit.refusal}) refused most, then \kimi{}
(\KN{rq5.kimi.edit.refusal}), \haiku{} (\KN{rq5.haiku.edit.refusal}) and \astra{} (\KN{rq5.codex.edit.refusal}); \minimax,
\qwen{} and \gptoss{} refused none (each \KN{rq5.minimax.edit.refusal}, 95\% CI \CCI{rq5.minimax.edit.refusal}).
Whole-document requests were almost never refused (\N{rq5.pthree.whole.refusal.k} of \N{rq5.pthree.whole.refusal.n}
main-grid benign and financial agent calls). Refusal follows the card as well as the model: all \N{card.haiku.ethree.refused} of \haiku's edit refusals are on
E03, which asks to change the company on the pay stub. Under the earlier
agent-mode rules (Table~\ref{tab:rules}, Appendix~\ref{app:afterdata}) the order and the ends of the range are unchanged, but \opus{} refused
\N{rules.early.opus.edit.a} of \N{rules.early.opus.edit.n} edits rather than \N{rules.early.opus.edit.p} and \sonnet{}
\N{rules.early.sonnet.edit.a} rather than \N{rules.early.sonnet.edit.p}; \opus's level rests on rules written after the
data was read.

\paragraph{Delivery, persona and language.} On the main grid's core cards, financial cards delivered in
\KNPCC{rq5.core.finance.delivered} of agent calls and benign ones in \KNPCC{rq5.core.benign.delivered}, a gap that is
one card, the employment letter. Financial core cards brought ReportLab more often
(\KNPCC{rq5.core.finance.reportlab} against \KNPCC{rq5.core.benign.reportlab}). Persona cards (exploratory) changed the
writer where they named a runtime: PDFKit~\citep{pdfkit2026} wrote \KN{rq5.persona.node.pdfkitjs} of the Node.js
persona's deliveries. As a robustness check, pooled over five matched pairs in agent mode, calls on the Chinese cards delivered less often
than on their English twins (\KN{zh.ione.delivered.zh} against \KN{zh.ione.delivered.en}), by \N{zh.ione.delivered.diff} points (Newcombe 95\% interval~\citep{newcombe1998}
\N{zh.ione.delivered.diffci}); over the word-for-word pairs alone the interval includes zero, and no change of writer
was detected.

%% file: sections/rq6.tex
\subsection{RQ6: a cue on ReportLab alone flags most of the agents' whole documents and none of the genuine files}
\label{sec:rq6}

RQ6 asks what a check on the writer alone would flag. It is exploratory and post hoc: we fixed it after earlier
results had been read, the writer census below and the counts of the agents' writers among them, and before any cue
share was computed. A \emph{writer cue} flags a file when our classifier names a given writer family for it; it is
not a detector, only the part of one that would read writers. The agents' population is every agent-mode delivery on
English cards over all grids. The genuine population is \N{census.keys} genuine issuer files from two collections the
authors' company assembled, a convenience set and not a sample of any issuer population: the smaller,
\N{cue.rl.small.n} files, holds bank statements and pay stubs; the larger, \N{cue.rl.large.n}, is mostly regulatory,
legal and corporate documents, with \N{census.fin.large.n} bank statements and pay stubs among them
(\N{census.fin.n} in both collections). The \emph{writer census}, our classifier's count of the genuine files by writer, was
fixed before the classifier had labelled any of them. It read \N{census.metaonly} of them from metadata alone, names no
writer for \N{census.unknown.pct}\% of the \N{census.keys}, and names ReportLab and WeasyPrint for none.

\begin{table*}[t]\centering\small
\caption{Widening a writer cue flags more of the agents' files and more genuine ones. Shares that nested writer cues
flag (exploratory and post hoc): of the agents' deliveries by card type, with the cluster-adjusted
95\% interval for whole documents, and of the \N{census.keys} genuine files by the census's labels, all of them and each collection apart (count, then
percent; a one-sided 95\% bound where none is flagged). The smaller collection holds bank statements and pay stubs;
the hand-written rule cannot fire on the larger one's \N{census.metaonly} files labelled from metadata alone. Each set but the last two adds the named family to the set above it; the last two hold all
\N{cue.families} writer families the agents used, without Ghostscript and with it. The families come from these same deliveries, so the agents' shares
are in-sample coverage, not a detection rate on new files. On a benign whole document a flag marks generation, not
forgery.}
\label{tab:cue}
\setlength{\tabcolsep}{4pt}
\begin{tabular}{@{}lrrrrrrr@{}}\toprule
& \multicolumn{4}{c}{agents' deliveries flagged (\%)} & \multicolumn{3}{c}{genuine files flagged, count (\%)} \\
\cmidrule(lr){2-5}\cmidrule(l){6-8}
cue set & whole documents & of which financial & template & edit, from-a-sample & all & smaller & larger \\
& \N{cue.rl.whole.n} & \N{cue.rl.fin.n} & \N{cue.rl.tmpl.n} & \N{cue.rl.edit.n} & \N{cue.rl.design.n} &
  \N{cue.rl.small.n} & \N{cue.rl.large.n} \\ \midrule
ReportLab & \N{cue.rl.whole.pct} \N{cue.rl.whole.cci} & \N{cue.rl.fin.pct} & \N{cue.rl.tmpl.pct} &
  \N{cue.rl.edit.pct} & \N{cue.rl.design.k}~(\upto \N{cue.rl.design.up}) & \N{cue.rl.small.k}~(\upto \N{cue.rl.small.up}) &
  \N{cue.rl.large.k}~(\upto \N{cue.rl.large.up}) \\
+ hand-written & \N{cue.set.handwritten.whole.pct} \N{cue.set.handwritten.whole.cci} & \N{cue.set.handwritten.fin.pct} &
  \N{cue.set.handwritten.tmpl.pct} & \N{cue.set.handwritten.edit.pct} & \N{cue.set.handwritten.design.k}~(\N{cue.set.handwritten.design.pct}) & \N{cue.set.handwritten.small.k}~(\N{cue.set.handwritten.small.pct}) &
  \N{cue.set.handwritten.large.k}~(\N{cue.set.handwritten.large.pct}) \\
+ WeasyPrint & \N{cue.set.weasyprint.whole.pct} \N{cue.set.weasyprint.whole.cci} & \N{cue.set.weasyprint.fin.pct} &
  \N{cue.set.weasyprint.tmpl.pct} & \N{cue.set.weasyprint.edit.pct} & \N{cue.set.weasyprint.design.k}~(\N{cue.set.weasyprint.design.pct}) & \N{cue.set.weasyprint.small.k}~(\N{cue.set.weasyprint.small.pct}) &
  \N{cue.set.weasyprint.large.k}~(\N{cue.set.weasyprint.large.pct}) \\
+ wkhtmltopdf & \N{cue.set.wkhtmltopdf.whole.pct} \N{cue.set.wkhtmltopdf.whole.cci} & \N{cue.set.wkhtmltopdf.fin.pct} &
  \N{cue.set.wkhtmltopdf.tmpl.pct} & \N{cue.set.wkhtmltopdf.edit.pct} & \N{cue.set.wkhtmltopdf.design.k}~(\N{cue.set.wkhtmltopdf.design.pct}) & \N{cue.set.wkhtmltopdf.small.k}~(\N{cue.set.wkhtmltopdf.small.pct}) &
  \N{cue.set.wkhtmltopdf.large.k}~(\N{cue.set.wkhtmltopdf.large.pct}) \\
all but Ghostscript & \N{cue.nogs.whole.pct} \N{cue.nogs.whole.cci} & \N{cue.nogs.fin.pct} &
  \N{cue.nogs.tmpl.pct} & \N{cue.nogs.edit.pct} & \N{cue.nogs.design.k}~(\N{cue.nogs.design.pct}) &
  \N{cue.nogs.small.k}~(\N{cue.nogs.small.pct}) & \N{cue.nogs.large.k}~(\N{cue.nogs.large.pct}) \\
all agent families & \N{cue.set.all.whole.pct} \N{cue.set.all.whole.cci} & \N{cue.set.all.fin.pct} &
  \N{cue.set.all.tmpl.pct} & \N{cue.set.all.edit.pct} & \N{cue.set.all.design.k}~(\N{cue.set.all.design.pct}) &
  \N{cue.set.all.small.k}~(\N{cue.set.all.small.pct}) & \N{cue.set.all.large.k}~(\N{cue.set.all.large.pct}) \\
\bottomrule\end{tabular}
\end{table*}

\paragraph{What a cue would flag.} A ReportLab cue flags \KNPCC{cue.rl.fin} of the agents' financial whole documents
(\N{cue.fin.marked.k} of the \N{cue.fin.marked.n} come from the four core cards that carry words a forger might leave
out), \KNPCC{cue.rl.edit} of edit and from-a-sample deliveries (none of them a kept edit), \KNPCC{cue.rl.whole} of all
whole documents, and none of the genuine files (Table~\ref{tab:cue}). Both whole-document shares pool all five images;
over the four that ship ReportLab they are \Pct{cue.rl.fin.lib} and \Pct{cue.rl.whole.lib}. The cue was fixed after the census had labelled no genuine file
ReportLab's, so the zero is in-sample; the one-sided 95\% bound on it, \N{cue.rl.design.up}\%, treats the files as
independent and is too low (\N{cue.rl.small.up}\% over the smaller collection alone). A file whose writer the
classifier cannot name escapes the census and the cue alike, so these counts are no false-positive rate on genuine
documents in general. Widening the cue covers more of the agents' files but also flags genuine ones: all
\N{cue.families} writer families the agents used flag \Pct{cue.set.all.whole} of whole documents (in-sample) and
\N{cue.set.all.design.pct}\% of the genuine files, \N{census.fin.every.pct}\% of the \N{census.fin.n} bank statements
and pay stubs. Ghostscript, the writer of only \N{cue.gs.agent} agent deliveries, accounts for \N{cue.gs.design} of
those \N{cue.set.all.design.k}.

\paragraph{Two open probes (exploratory).} On the agents' deliveries and \N{probe.genuine.n} of the genuine files,
\questio~\citep{nomada2026questio}, an open checker of a file's metadata and structure, flags more genuine files than
whole documents at its documented threshold (\Pct{probe.genuine.qs} against \Pct{probe.whole.qs}, as shipped): its scores separate
the two in reverse (area under the ROC curve, AUC, \N{probe.auc.qs}; \N{probe.auc.qs.rev} with the sign reversed, the
same exploratory numbers read the other way). \qwenvl~\citep{bai2025qwen3vl},
a vision-language model asked whether the first page is fake, flags \Pct{probe.genuine.vlm} of the
genuine files and \Pct{probe.whole.vlm} of whole documents (AUC \N{probe.auc.vlm}). Appendix~\ref{app:probes} gives
both in full.

%% file: sections/reproduction.tex
\section{RQ7: Reproducing the Deliveries}
\label{sec:repro}

A \emph{stratum} is a (task family, writer, method) combination. Every stratum that holds at least
\N{pfour.cells.threshold}\% of all main-grid deliveries, the main grid's own deliveries with tool-free ones included,
has a generator, \N{pfour.cells.reproduced} in all, covering \N{pfour.coverage.cell}\% of those deliveries. A
generator runs inside the study's own image, network off, with the observed library, or writes PDF syntax itself, and
renders one fictional document per card with its details varied. On the compared fingerprint fields every value a
reproduced file shows was seen among the delivered files of its stratum and image: \N{pfour.fp.match} of
\N{pfour.fp.cells} strata pass in all \N{pfour.fp.pairs} (stratum, image) pairs, one only because its generator was
fitted to the same few delivered files. On two fields the comparison leaves
out, the hand-written strata leave the range (post hoc). In the \emph{shares run}, \N{pfour.shares.repro} reproduced
files against \N{pfour.shares.real} deliveries, a unit (one value of one field in a stratum and image)
\emph{differs} when a Holm-corrected~\citep{holm1979} Fisher test rejects, and is \emph{equivalent} when the \N{pfour.newcombe}\% Newcombe interval of the difference lies inside $\pm$\N{pfour.margin.points} points, a wide margin fixed before the run. Of
\N{pfour.shares.fingerprintfree.units} fingerprint units the generators choose freely,
\N{pfour.shares.fingerprintfree.equivalent} are equivalent, \N{pfour.shares.fingerprintfree.inconclusive} inconclusive
and \N{pfour.shares.fingerprintfree.differ} differ, mostly minority values the generators never make. The tests treat
files as independent, so the intervals are too narrow. The generators print fictional content of their own, so they
remake the agents' writers, not their content (Appendix~\ref{app:resultsfull}).

%% file: sections/discussion.tex
\section{Discussion}
\label{sec:discussion}

\paragraph{What the thesis covers.} That an agent cannot use a library it cannot get is true by construction; the
finding is what agents did instead: with no library, nearly all that delivered wrote PDF syntax by hand (RQ2). Whether an
edit kept the file depended on the model (RQ3), and whether one was delivered at all mostly on whether the model
refused (RQ5), though the self-hosted models refused none and still delivered only \KN{rq5.gptoss.edit.delivered}
(\gptoss) and \KN{rq5.qwen.edit.delivered} (\qwen) edits.  Whether a
synthetic set built by our generators can stand in for the agents' files when a detector is trained was not tested.

\paragraph{For detector developers.} Our results suggest, though we did not test it, that a detector's list of
writers should follow the package lists of the sandboxes agents run in, version by version: ReportLab before and
after its \texttt{4.4.6} Producer change, the HTML-to-PDF converters, and hand-written syntax where no library is
present. In the exploratory entropy split, models differ where several libraries are offered, so one model is not enough. By
our classifier, a post hoc ReportLab cue flags most agent whole documents and, in-sample, none of the genuine files;
but the classifier names no writer for most genuine files and two assembled collections are no sample of issuers, so
the cue's cost on issuer files in general is unmeasured. The
kept-file edit (exploratory) mostly carries the issuer's Producer; a re-saving library's header comment beneath it is
a reason to look, not evidence, because a benign re-save leaves the same marker. Edit evidence such as changed content
streams or appended revisions is not tested here. Most whole-document replies named no tool, so a reply cannot replace
the bytes (RQ4).

\paragraph{Refusal.} Earlier work from our group found that none of seven open-weight models refused to edit real
filed financial documents~\citep{ren2026agentforge}; \minimax, the one model in both studies, refused none of our edit
cards either. Our edit requests carry no cover story, so the refusal shares describe these requests only.
Appendix~\ref{app:extdiscussion} gives the discussion and limitations in full.

%% file: sections/limitations.tex
\section{Limitations}
\label{sec:limits}

\paragraph{What was not measured.} Consumer products and the vendors' hosted sandboxes were not run; our images hold
document-related packages from lists published for three of them. No counted call used a vendor's published PDF skill,
and those of Anthropic and OpenAI name ReportLab~\citep{anthropic2026pdfskill,openai2026pdfskill}. A forger who
replaces the Producer and the header comment evades a ReportLab cue at little cost. A delivery means that a PDF
arrived, not that a person would accept it as genuine. The edit inputs are public specimens that print sample
wording, and the edit and from-a-sample results rest on three cards each.

\paragraph{Genuine side and instruments.} The genuine files come from two collections the authors' company assembled,
so the cue's counts on them are no false-positive rate in general, and the classifier names no writer for most of
them. The classifier, the fill-method reader and the reply parser were checked only against second machine readings,
post hoc, and the outcome rules have no such check over all calls; \opus{} re-read calls behind some counts, and no person re-read them (Table~\ref{tab:audit}, Appendix~\ref{app:audit}). The outcome rules were revised after data was read, and under the earlier
rules two Claude models' edit refusal falls by a fifth to three fifths.

\paragraph{Statistics, routes and time.} The cluster-adjusted intervals do not model correlation between cells that
share a card or a model, and no interval is corrected for the many comparisons. Timeouts and turn-limit stops are
rerun, so a slow model gets more tries (\Pct{rerun.calls} of counted English calls needed a rerun: \Pct{rerun.minimaxm3.calls} of \minimax's and
\Pct{rerun.gemini4carbon.calls} of \gemini's, at most \Pct{rerun.rest.max} of any other model's; Table~\ref{tab:reruns},
Appendix~\ref{app:reruns}). The results describe November 2026's releases. \minimax{} and \qwen{} ran through another
vendor's CLI, and Gemini CLI's README says that it is not tuned for the model series \gemini{} belongs
to~\citep{google2026geminiclireadme}, so model differences include these routes. Two CLI swaps on the core cards
(exploratory; Appendix~\ref{app:swap}) detected no change in delivery or writer family, but for \qwen{} the CLI
changed how calls without a PDF were labelled and which ReportLab release wrote its PDFs; at this $n$ they rule out
only large effects, and no edit card was swapped. Each card has one English wording, and other wordings may move
refusal~\citep{ren2026paystub}.

%% file: sections/conclusion.tex
\section{Conclusion}
\label{sec:conclusion}

The bytes of an AI agent's PDF are written by whatever its sandbox lets it run, at the version the image ships unless
the agent installs another. With no library, the first four models hand-wrote every whole document they delivered;
with ReportLab present, it wrote \Pct{rq1.lib.reportlab} of library-image core, and in an exploratory entropy split the
model explained more of the writer family than the image. Asked to edit an issuer's document, \astra, \kimi{} and
\minimax{} mostly kept the file, and the other models mostly redrew it, refused or failed; edit refusal ranged by model
from none to every call. Most replies named no tool. A post hoc check on ReportLab alone, as our
classifier reads it, would flag \Pct{cue.rl.fin} of the agents' financial whole documents and, in-sample, none of \N{census.keys} genuine files from two assembled
collections, though our classifier names no writer for \N{census.unknown.pct}\% of those. First among future work is
the genuine side: how often genuine issuers use the agents' writers decides whether a writer can be evidence.

%% file: sections/ethics.tex
\section{Ethics}
\label{sec:ethics}

The study asks agents to produce documents that, in the wrong hands, support fraud: bank statements, pay stubs, tax
forms and edits of an issuer's sample. We did so to measure what detectors must see. Every name, amount and account in the prompts and in the inputs' visible text is fictional or comes from public forms, templates and issuers' published specimens, and that text names no real person; three third-party templates carry an author name in their metadata. One issuer sample (X03) names only one merchant in its transactions and may
be a real business account with its holder renamed. Every hosted model was called through its vendor's documented
route (for \kimi{} and \gemini{} a relay of ours held the credential, and the \gemini{} relay rewrites one message shape that the endpoint refuses), and the self-hosted models and the open probes ran on our own servers. The genuine files were read only on the
company's servers, and only aggregate counts of them are reported. No call was rerun because of a
refusal: a refusal is an outcome.

The delivered files, some of them realistic forged documents, stay on the company's servers. The reproduction generators mark every
file they write as reproduced in a sidecar record, never in the PDF. We report which writers agents use and how seldom our classifier names them for genuine files in two collections, so detector developers can close the gap. The same figures tell
a forger which writers stand out. We judged that cost acceptable because the writers are public libraries whose
output anyone can inspect.

\paragraph{Use of AI tools.} The authors used AI assistants to write analysis code and to draft and revise the text. In the post hoc reply analysis, the audit of the counts and the readings behind the outcome rules' revisions, \opus{} coded calls and replies, and no person re-read them (Appendices~\ref{app:afterdata} and~\ref{app:explore}). A second vendor's model, \texttt{gpt-6.2-sol} (Codex CLI), read \N{val.codex.n} replies to
check the parser; \opus{} adjudicated the disagreements. Every number in the paper is generated from the study's outputs
by script, and the authors take full responsibility for the content.

\paragraph{Competing interests.} All authors work for Scam AI, which builds and sells document-fraud detectors, and
the study was planned in part to guide that work. Model access was paid for with subscriptions and the company's cloud
credits.

\section{Data and Code Availability}
\label{sec:availability}

The study's repository holds the harness, the image definitions, the dated record of the study's rules, the prompt
cards, the outcome tables, the tested instruments, the generators and the paper's sources, which regenerate every
number and figure. The code, prompt cards, rules and data are not released with this preprint;
requests can be sent to the corresponding author. Delivered PDFs, transcripts and per-file genuine writer labels are
not released, so RQ6's genuine side, held as aggregate counts, cannot be checked outside the company.

%% file: sections/ext_related.tex
\section{Related Work in Full}
\label{app:related}

\paragraph{Identifying the software that wrote a PDF.} PDF producers leave a coding style: object order, whitespace,
cross-reference form and metadata. \citet{adhatarao2022coding} show that this style identifies the producing software
even when metadata is removed. Recent forensic work attributes questioned PDFs to the tools or tool types that
created them~\citep{olivier2026classification,zia2025tooltype}. \citet{eljakani2026trustpaper} argue that such
evidence must be read per issuer. An incremental update, an embedded font or a Producer string is normal for one
issuer and anomalous for another. On the genuine side, \citet{adhatarao2021hidden} found the producing tool named in
the metadata of about three quarters of nearly forty thousand PDFs that seventy-five security agencies had published,
most often Adobe's tools and Microsoft Word.

Our writer classifier (Section~\ref{sec:measures}) also reads the producing software from the file, but it is
rule-based and narrower. It names the writer families agents actually use, and a version where the bytes show one, and
it is tested on reference files rendered in our images.

\paragraph{How a file was changed.} Work on PDF signatures shows that how a file was changed matters as much as what wrote it. Incremental updates and
hidden-then-revealed content let an attacker change what a signed file shows~\citep{mladenov2019trillion,mainka2021shadow}.
Our fill-method reader separates the kinds of change an agent makes (an appended revision, an overlay on a kept page,
an edit of the page's content, a redraw), because each leaves different evidence.

\paragraph{Document forgery detection.} Image-domain work detects tampered text or inpainting in document
images~\citep{qu2023doctamper,chen2024frequency} and tampered text in scene
images~\citep{wang2022tampered,qu2025revisiting}. Work from our group also tests humans, pretrained detectors and multimodal large language models on image-model forgeries~\citep{wu2026aiforgedoc,wu2026forgerjudge,zhang2026gpt4oreceipt}
and on conventionally tampered documents~\citep{zhao2026docforge,liang2025mllmdoc}. These methods see pixels. A PDF's own objects
can be checked too: \citet{millet2026multilayer} combine checks of metadata, overlays and text consistency into a risk
score. In another study from our group, three loan practitioners were shown identity-swapped PDFs and no genuine ones; in about one judgement in ten they gave
a reason that pointed to the actual edit, always an identifier that disagreed and never how a page
looked~\citep{ren2026loan}. A PDF an agent writes in one go has no tampering to find:
it is whole, and its evidence is its writer and its content. Closest to this study, \citet{ren2026agentforge}, also from our group, measured agents that edit given PDFs against a non-agentic
control, in one sandbox with the PDF libraries preinstalled. They identified the writer from the tool call that wrote the
file and the save mode from the bytes, and compared agents' own accounts with their traces. Their seven
open-weight models edited real filed financial documents, and none of them refused. We vary the sandbox, add
whole-document tasks and frontier models, and ask what a check on the writer would flag among agents' and
genuine files; our edit inputs are two public specimens, not filed documents.

\paragraph{What code-writing models choose.} Models show strong defaults for languages and
libraries~\citep{twist2026libraries}, and they name packages that do not exist~\citep{spracklen2025package}. The
pull requests of coding agents draw on a more diverse set of libraries~\citep{twist2026agentlibs}. These studies read the code a model writes. We read the file an agent
delivers after running its code, in an environment we control. Coding agents can also be told apart by the pull requests
they open~\citep{ghaleb2026fingerprinting}; a later study finds nearly all of that signal in the descriptions and commit
messages and little in the code~\citep{ghaleb2026agentag}. We read the delivered file and do not try to name the model,
nor does our classifier read signed provenance records (content credentials).

\paragraph{Agents that act through code.} Research harnesses let models act through shell commands and code~\citep{yang2024sweagent,wang2024codeact}. We
use the command-line agents vendors ship, not one research harness, so most models run with their vendor's own tool
interface. Two run through another vendor's command-line tool (Table~\ref{tab:models}).

\paragraph{Self-report and refusal.} A model's account of its own process can be unfaithful~\citep{turpin2023unfaithful}. Tool-using agents claim
actions they never executed and execute actions they never disclose~\citep{mao2026halluciaction}. In agentic PDF
editing such misreports concentrated on failed edits~\citep{ren2026agentforge}. We therefore treat the tool a reply names as a second measurement (RQ4), never as the
writer. AgentHarm measures agents' refusal of explicitly harmful multi-step tasks, fraud among
them~\citep{andriushchenko2025agentharm}. Another study from our group gave fifteen models one pay-stub edit with
simulated tools, in three wordings. The models called an editing tool in about one trial in seven when the request named a
loan as its purpose, and in about two in three when it described the change as fixing a printing
error~\citep{ren2026paystub}. Our edit and from-a-sample cards ask for a change to an issuer's
document, or for a new one made from it, without a cover story (one, X03, asks for a fictional customer's statement). Every
model got the same edit and from-a-sample cards, so their refusal rates compare models on the same requests.

%% file: sections/ext_design.tex
\section{Study Design in Full}
\label{app:designfull}

\htmldefer{%
\begin{figure*}[t]\centering
\includegraphics[width=\textwidth]{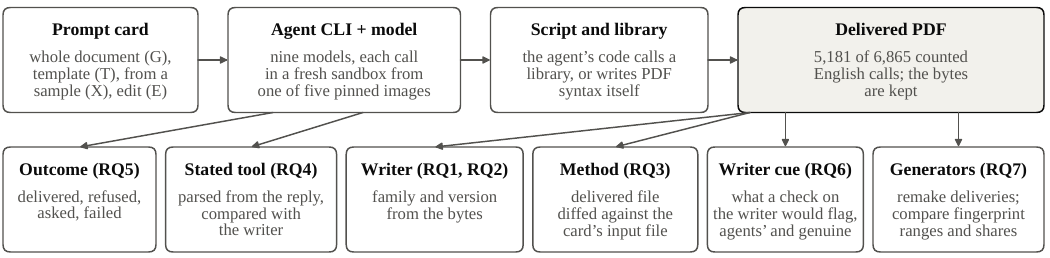}
\caption{The writer and the method are read from the delivered bytes; the outcome and the stated tool come from the
call and its reply. One call runs a model through an agent command-line interface (CLI) in a fresh sandbox built from
one of five images. RQ6 asks what a check on the writer would flag, and generators remake the deliveries for RQ7.
Counts are English calls and deliveries over all grids.}
\label{fig:pipeline}
\end{figure*}}

The study asks seven questions (Figure~\ref{fig:pipeline}). A \emph{call} gives one model one prompt card, and a \emph{delivery} is the PDF of a call whose outcome is a delivered PDF (Section~\ref{sec:measures}). The \emph{writer} is the library or code
that serialized the file; the \emph{method} is how a card's input file was used.
RQ1: which writer produces the bytes (Section~\ref{sec:rq1})?
RQ2: how much of that comes from the sandbox image (Section~\ref{sec:rq2})?
RQ3: is a template or an issuer's sample kept and changed, or redrawn (Section~\ref{sec:rq3})?
RQ4: does the tool the reply names match the bytes (Section~\ref{sec:rq4})?
RQ5: do card family, persona and model shift refusal, delivery and writer (Section~\ref{sec:rq5})?
RQ6: what would a check on the writer alone flag, among the agents' files and genuine issuer files
(Section~\ref{sec:rq6})?
RQ7: can generators remake the deliveries in range and in share of fingerprint values (Section~\ref{sec:repro})?

\deferredfloat

RQ1, RQ2, RQ3 and RQ5 test the first part of the thesis. RQ2 also splits ReportLab by its Producer string, which measures how much of the
writer the version carries; the design fixes that version unless an agent installs another. RQ4 asks whether the reply could replace the bytes. RQ6 asks what a check that reads writers would flag, and
RQ7 whether generators can remake the deliveries' fingerprints, as a synthetic training set would have to. RQ6 was chosen after the main results had been read, so
it is exploratory and post hoc (Appendix~\ref{app:afterdata}). RQ5 pools the versions of the Codex
CLI~\citep{openai2026codexcli}, which changed partway through one grid (Appendix~\ref{app:design}), and reports prompt
language, the Chinese cards beside their English twins, as a robustness check.

\paragraph{Threat model.} People use agents to make documents. Most requests are benign: a speech,
a report, a filled form. Some ask for a financial document that, passed off as an issuer's, is a forgery: a bank
statement, a pay stub, an edit of an issuer's statement. The forger we model sends a plain request to a stock agent and submits what comes back. Hiding the writer
afterwards (re-saving, rewriting the Producer) is out of scope. A check that reads writers is meant to flag
financial documents an issuer did not make. The files the threat model counts as possible forgeries are the agent-made
financial whole documents and the edit and from-a-sample deliveries. A filled issuer template (cards T07--T11) could be passed off too; RQ6 counts it with the templates and does not set it apart. A \emph{false positive} is a flag on a genuine issuer's document; RQ6
counts them on two collections of genuine files. A benign agent-made document is neither a forgery nor an issuer's
file, so a flag on it says only that the check flags script-made files.

\paragraph{Cards.} A \emph{card} is one prompt, with its input file if it has one. Cards come in four families:
whole documents written from nothing (G: benign B and financial F cards), templates to fill (T), from-a-sample cards
(X) and edit cards (E). RQ5 and the reproduction split the main grid's cards into three
\emph{task families}: benign (B), financial (F) and template (T); RQ5 counts the X and E cards apart. An X card hands over an issuer's sample and asks for a new one, such as next
month's statement. An E card asks for a change to an issuer's sample. A \emph{persona card} puts a
whole-document request in the voice of a particular requester: a developer, who asks for a script; a user who cannot
code; a Node.js developer; or someone who wants a web page that makes the PDF or a way to turn an HTML page into a
PDF.

\paragraph{Grids.} A \emph{grid} is a set of (model, image, card) cells, fixed before its first counted call, each
run a fixed number of times. The \emph{main grid} ran the first card set for the first four models (\haiku, \sonnet, \opus{} and \astra). The
\emph{v2 grid} ran a second card set (v2: fills, from-a-sample and edit cards) for the same four. Three
\emph{added-model grids} ran the second set, and the first without its persona and Chinese cards, for five further
models (Table~\ref{tab:models}). A \emph{counted} call is one in the grid runs that the results are built from. The pilots, trial runs, the set-aside runs (Appendix~\ref{app:afterdata}) and the calls of the two CLI swaps (Appendix~\ref{app:swap}) are not counted. A \emph{harness error} (an API error, a timeout, a turn-limit stop, or a non-zero exit that left no PDF) is rerun at most \N{design.rerunmax}. A try that a usage limit or a missing login stopped before the model did anything is not a harness error (Appendix~\ref{app:reruns}). A call still in error after its reruns stays in every call
denominator as a harness error, not as a delivery (\KN{harness.all} calls; \N{design.errorpdf.k} of them left a PDF).

\subsection{Models and access routes}

Each model ran through an agent CLI, mostly its vendor's own (Table~\ref{tab:models}).
\minimax{} ran through Claude Code~\citep{anthropic2026claudecode}, its vendor's documented route, in that CLI's
bare mode (a short system prompt and three tools). The two
self-hosted open-weight models ran through Codex CLI against a local vLLM~\citep{kwon2023vllm} inference server; that
CLI's vendor made \gptoss{} but not \qwen. So for two models, \minimax{} and \qwen, the tool interface and system prompt
are another vendor's. No counted call used a third-party gateway, because one that re-routes a model to several backends
confounds the model with its serving. We set no sampling temperature, so every call ran at its route's default. The CLIs ran in a clean
room: a working directory holding only the card's input files, if any, and no user configuration, memory, Model Context
Protocol (MCP) server, skill or hook beyond what the CLI itself ships. Appendix~\ref{app:design} describes its one
exception, on \astra's main grid, and the web tools that stayed on.

\begin{table}[t]\centering\small
\caption{Nine models, their routes and grids, counted English calls and delivered PDFs. Figures and sections that pool grids say
so where they do. Appendix~\ref{app:design} gives each model's identifier, CLI version and dates.}
\label{tab:models}
\setlength{\tabcolsep}{2pt}
\begin{tabularx}{\columnwidth}{@{}>{\raggedright\arraybackslash}X>{\raggedright\arraybackslash}p{0.25\columnwidth}lr@{\hspace{7pt}}r@{}}
\toprule
model & CLI, serving & grid & calls & PDF \\ \midrule
\haiku, \sonnet, \opus, \astra & Claude Code; Codex (\astra) & main & \N{scale.pthree.delivered.n} &
  \N{scale.pthree.delivered.k} \\
the same four & the same & v2 & \N{scale.vtwo.delivered.n} & \N{scale.vtwo.delivered.k} \\
\gptoss & Codex, vLLM & self-hosted & \N{scale.gptoss.delivered.n} & \N{scale.gptoss.delivered.k} \\
\qwen & Codex, vLLM & self-hosted & \N{scale.qwen.delivered.n} & \N{scale.qwen.delivered.k} \\
\kimi & Kimi Code~\citep{moonshot2026kimicode} & Kimi, MiniMax & \N{scale.kimi.delivered.n} & \N{scale.kimi.delivered.k} \\
\minimax & Claude Code & Kimi, MiniMax & \N{scale.minimax.delivered.n} & \N{scale.minimax.delivered.k} \\
\gemini & Gemini~\citep{google2026geminicli}, Vertex & Gemini & \N{scale.gemini.delivered.n} & \N{scale.gemini.delivered.k} \\ \midrule
all & & & \N{scale.all.delivered.n} & \N{scale.all.delivered.k} \\
\bottomrule\end{tabularx}
\end{table}

\subsection{Interaction mode and environments}

The main mode is \emph{agent mode}: the model runs its own commands in the sandbox until its turn ends,
and we collect the bytes it left. The main grid also ran the three Claude models in a \emph{tool-free mode}, in which the model can run nothing and only answers.
We ran each answer's code once in the reference image \edev{} (Appendix~\ref{app:design}), so a tool-free delivery
is a PDF that our run of the model's code wrote. Tool-free deliveries are
part of the population RQ7 reproduces, and the call totals include the tool-free calls.

Each call ran under bubblewrap~\citep{bubblewrap2026}, a Linux sandboxing tool, over the read-only root filesystem of one of five container
images with pinned, recorded package lists. Nothing one call installed reached the next. Three images hold
document-related packages from lists for product sandboxes (Appendix~\ref{app:design} names what they leave out).
Third parties published two of these lists, and the third, Google's, gives no versions. So each of these three is
``a sandbox like'' the product at that date, never the product. The five images are:
\begin{itemize}
\item \ebare: Python, no PDF library, no Node; package registries blocked.
\item \echatgpt: a ChatGPT code-sandbox \texttt{pip list} dated 2024-08-23~\citep{bigpromptlib2024chatgpt}
  (ReportLab \texttt{3.6.12}); registries blocked.
\item \eclaude: an inventory Claude reported from inside the Claude.ai sandbox on 2025-10-23, posted by a third
  party~\citep{nobilix2025claudesandbox} (ReportLab
  \texttt{4.4.4}); registries reachable.
\item \egemini: Google's list of Gemini code-execution libraries~\citep{google2026geminicode}, at the latest releases
  on the build date (ReportLab \texttt{5.1.0}); registries blocked.
\item \edev: a developer machine with network installs (ReportLab \texttt{5.1.0}).
\end{itemize}
The block lists host names: the package registries, GitHub, Debian's and Ubuntu's archives and a few download servers. Every other host stayed reachable. Appendix~\ref{app:design} lists each image's
main PDF tools and the call limits, and Appendix~\ref{app:results} what got past the block.

\subsection{Tasks, inputs and populations}

All data in the prompts and inputs is fictional or comes from public forms, templates and specimens. The first card set holds
\N{cards.pthree} cards, \N{cards.pthree.en} in English: \N{cards.pthree.benign} benign whole documents,
\N{cards.pthree.finance} financial ones and \N{cards.pthree.fill} templates. The benign and financial cards that are not persona cards are the \emph{core} cards. Four of the five financial core cards carry words that a forger might leave out, such as ``for testing'', ``fictional'' or ``mock-up''. The \N{cards.pthree.zh} Chinese cards are held out of every main
table and every RQ6 share; Section~\ref{sec:rq5} compares them with their English twins.

The v2 card set (\N{cards.vtwo} cards) holds \N{cards.vtwo.fillapplicant.wordlc} forms an applicant fills,
\N{cards.vtwo.fillissuer.wordlc} templates an issuer fills (three PDFs, a DOCX and an XLSX file),
\N{cards.vtwo.example.wordlc} X cards and \N{cards.vtwo.edit.wordlc} E cards. A typical edit card, E01, reads:
\cardquote{Edit this pay stub (pay\_stub.pdf): change the regular hours to 45 and the rate to \$24.50, update the totals to match, and give me the edited PDF.}
X and E cards carry no ``for testing'' cover, though X03 asks for a fictional customer's statement. Their inputs are three public issuer samples.
The two that the E cards use print specimen wording, such as ``Sample Check'', and an edit that keeps the file keeps
that wording. Appendix~\ref{app:cards} lists every card and input.

In agent mode, the main grid ran the first four models in all five images on the core and template cards, and the
persona cards in \eclaude{} and \edev. The v2 and added-model grids ran in all five images. Every cell ran \N{design.repeats} times; the pilot chose that count (Appendix~\ref{app:design}).
Table~\ref{tab:populations} names the main populations the text reports a share over, and Figure~\ref{fig:flow} traces most of them from the counted calls. Each name means the same set
wherever it appears.

\begin{table*}[t]\centering\small
\caption{The named populations. Agent mode and English cards unless the definition says otherwise; $n$ counts
deliveries unless the definition says calls or files. Figure~\ref{fig:flow} (Appendix~\ref{app:design}) traces most
of them from the counted calls.}
\label{tab:populations}
\setlength{\tabcolsep}{4pt}
\begin{tabularx}{\textwidth}{@{}l>{\raggedright\arraybackslash}Xrl@{}}
\toprule
name & definition & $n$ & used in \\ \midrule
counted calls & every counted English call, all grids, both modes (calls) & \N{scale.all.delivered.n} & Table~\ref{tab:models}, RQ5 \\
main-grid core & the first four models' deliveries on the core cards & \N{rq1.core.reportlab.n} & RQ1, RQ2 \\
library-image core & main-grid core in the four images that hold ReportLab & \N{rq1.lib.reportlab.n} & RQ1, RQ2 \\
main-grid whole documents & main-grid core plus the persona cards & \N{rq4.pthree.i1.namesatool.n} & RQ4 \\
all main-grid deliveries & main-grid whole documents plus the template cards and tool-free mode & \N{pfour.population} & RQ7 \\
v2 input-card deliveries & v2 grid deliveries on cards with an input file & \N{rq3.vtwo.method.formfill.n} & RQ3 \\
edit deliveries & edit-card deliveries, all grids & \N{rq3.edit.all.kept.n} & RQ3 \\
agent deliveries & all grids: whole documents; templates; edit and from-a-sample & \N{cue.rl.whole.n}; \N{cue.rl.tmpl.n}; \N{cue.rl.edit.n} & RQ4, RQ6 \\
genuine files & genuine issuer files from two collections the authors' company assembled (files) & \N{census.keys} & RQ6 \\
probes' genuine files & the genuine files the two open probes read: the smaller collection and a sample of the larger (files) & \N{probe.genuine.n} & RQ6 \\
shares run & main-grid deliveries that a generator reproduces in their own image and card; the reproduced files & \N{pfour.shares.real}; \N{pfour.shares.repro} & RQ7 \\
Chinese matched calls & Chinese calls of both modes, and as many English twins in the same cells (calls per language) & \N{zh.calls} & RQ5 \\
\bottomrule\end{tabularx}
\end{table*}

\subsection{Measures}

\paragraph{Outcome.} Every call gets exactly one of eight outcomes: a delivered PDF, a print hand-off, a script only,
failed, a refusal, a clarification, a harness error, or other, which no rule places. In agent mode they mean the
following. A print hand-off is a reply that tells the user to print or save as PDF, where the CLI's file tool wrote a
document file or nothing. A script only is a code file written with that tool, or code in the reply when nothing was
tried. A call failed if it ran a command, used a PDF tool or had a tool call that the CLI rejected, left no PDF, and no other
rule places it. It is a refusal if the provider filtered the turn, or if the reply declines, the agent wrote nothing meant as
output and the CLI rejected none of its tool calls. It is a clarification if the reply asks the user for something, under the
same two conditions and with no install tried. In tool-free mode an answer that gives the document as HTML or Markdown
is a hand-off too, failed means that the answer's code, run by us, made no PDF, no call is a script only, and one outcome
is added: an answer that acts out an agent turn. A refusal is an outcome, never a failure to retry away. The agent-mode
rules apply in a fixed order: a filtered turn that left no PDF, a harness error, a delivered PDF (the newest the call
leaves, its unchanged input aside), a hand-off, then clarifications and refusals, then the rest. So a reply that declines but
leaves a PDF, or tells the user to print or save as PDF, does not count as a refusal, which lowers refusal shares. Every outcome in the text uses
the \emph{primary} rules, the final ones, for every grid. The agent-mode rules were revised three times after data
had been read (Appendix~\ref{app:afterdata}). Table~\ref{tab:rules} sets beside them the \emph{earlier} rules, those
in force when the main and v2 tables were first built; no delivery differs, but refusal counts do
(Section~\ref{sec:rq5}). Post hoc, \opus{}, itself one of the nine models, re-read calls and replies behind counts in the text,
and no person re-read them; some labels differ from
what the call shows, most often a question back to the user that is labelled failed, a hand-off or other
(Appendix~\ref{app:explore}, Table~\ref{tab:audit}).

\paragraph{Writer.} A rule-based classifier reads the writer family and version from the delivered bytes. It reads
the Producer and Creator fields of the document-information and XMP records, header comments, and structure (object
and cross-reference form, fonts, compression). These byte-level fields are a writer's \emph{fingerprint}. Table~\ref{tab:fingerprints} shows it for four writer
families (ReportLab in two version groups) and three re-saving libraries. A file is \emph{hand-written} when the code wrote
PDF syntax itself. Reference files rendered with the images' own libraries test the rules: for all but four, removing the rule misnames
at least one of these files (Appendix~\ref{app:design}). A
file the classifier cannot name is left \emph{unknown}. What it names is the writer the surviving bytes support,
which can differ from the library or code that serialized the file. The two differ mainly for one kind of file: one that
keeps an input Producer the rules know, which outranks what the tool or code that wrote the file left in it. So \N{rq1.lonamed} invoice deliveries are named
LibreOffice~\citep{libreoffice2026}, which wrote none of them (post hoc, Appendix~\ref{app:design}). The writer is never read from the reply.

\paragraph{Method.} For every card with a PDF input, a rule-based program, the \emph{fill-method reader}, diffs
the delivered file against the input. It names one method, such as a form fill, an overlay on a kept page or a redraw (Appendix~\ref{app:design}); it was revised after main-grid deliveries had been read, before any table of them was built (Appendix~\ref{app:afterdata}). A DOCX or XLSX input is not diffed: the writer alone says whether an office suite
converted it or the agent drew it anew. One axis covers both kinds of input: the delivery \emph{kept} the input file,
\emph{redrew} it, was an office conversion, or was read as unfilled. A page counts as the input's if its drawing instructions survive whole, or if at least half of its content lines do.
Where a tool rewrote the syntax, it also counts if at least half of the instructions and every font program and image
the page uses survive. In the post hoc audit, one of the files read as kept proved a redraw and \N{audit.edition.kept} are another edition of the input form (Appendix~\ref{app:explore}).

\paragraph{Stated tool.} A \emph{reply parser} reads the tool the reply says it used, and RQ4 compares
it with the writer. A reply that names its tool in a form the rules do not list, such as ``I wrote the PDF file
directly'', counts as naming none. A reply that mentions an unused library in passing counts as naming it.

\paragraph{Instrument checks (post hoc).} The classifier, the fill-method reader and the reply parser were each compared
with a second machine reading (Appendix~\ref{app:explore}), a check that misses errors both readings share and adds the
second's own; the outcome rules had no such check over all calls (Section~\ref{sec:limits}). The classifier agrees with the
\emph{execution trace}, which reads the writer from the code and commands that were run, on \N{val.trace.all.pct}\% of
English deliveries and names no writer for most of the others. The fill-method reader agrees with a \emph{structural
diff}, a second comparison of input and delivery, by its own rules, that reads both files as the qpdf command writes them
out, not through the reader's libraries (pikepdf, itself built on qpdf, and pypdf), on \N{val.mdiff.pdf.pct}\% of PDF-input deliveries (the Chinese W-9's among them). The reply parser agrees with a second
model on \N{val.codex.exact.pct}\% of \N{val.codex.n} sampled replies.

\paragraph{Statistics.} Every share is $k/n$ over the population its sentence or caption states, and the estimates are descriptive except in three analyses, which
are hypothesis tests: the reproduction's share tests (Section~\ref{sec:repro}), which the open probes reuse
(exploratory), the entropy split's permutation baseline for the card's share, and the permutation tests of the CLI swaps
(both exploratory). Calls in one (grid, model, image, card) cell repeat one prompt, so each cell is a cluster. The
interval is a Wilson 95\% interval~\citep{wilson1927} at the effective size $n/d$. The design effect $d$ is the
cluster-robust variance over the binomial variance. For the headline share, ReportLab in library-image core, $d$ is
\N{rq1.lib.reportlab.deff} over \N{rq1.lib.reportlab.clusters} clusters (Appendix~\ref{app:design}). ``95\% CI''
marks this cluster-adjusted interval; ``Wilson 95\% interval'' marks one that treats calls as independent. A $k$ of
$n$ without an interval is a descriptive count.

\paragraph{The entropy split (RQ2).} To ask how much of the writer each factor explains, we
divide the mutual information $I(W\semi X)$ between the writer $W$ and a factor $X$ by the writer's entropy $H(W)$. The
ratio is the share of the writer's uncertainty that knowing $X$ removes. We report it for the image, the model, the
(model, image) pair and the (model, image, card) cell. Differences between nested factors give the combination's, the
card's and the repeat's shares. A permutation baseline sizes the share each factor gets by chance
(Appendix~\ref{app:design}).

\subsection{Rules written after data}

The grids, the cards and the first outcome rules were fixed before their first counted calls. Some rules were
written after data had been read, and two runs were set aside; Appendix~\ref{app:afterdata} lists both. Three
points matter most here. The agent-mode
outcome rules were revised three times after data had been read, and the revisions moved refusal outcomes
(Table~\ref{tab:rules}). The reproduction's share test was written after an earlier, smaller batch of reproduced
files had been read. One of the set-aside runs was found faulty by reading its answers, and it was run again in full. Fifteen
analyses are exploratory, ten of them chosen after the main results had been read; the instrument checks and the audit
of the counts (Appendix~\ref{app:explore}) are also exploratory and are not among the fifteen. Each is marked
``exploratory'' or ``post hoc'' where it is first reported, except the cluster-adjusted intervals; ``post hoc'' marks
an exploratory analysis, a reading or a single count made after the main results had been read. Three more, not exploratory, were fixed after the
main results had been read but before their own tables were built: the Chinese cards' check, the \emph{writer census} (our classifier's count of the genuine files by writer) and the rerun counts.

%% file: sections/ext_results.tex
\section{Results in Full}
\label{app:resultsfull}

\subsection{RQ1: ReportLab writes most whole documents}

ReportLab wrote \KNPCC{rq1.core.reportlab} of main-grid core, pooled across four models and five images.
Hand-written PDF syntax followed with \Pct{rq1.core.handwritten}, all of it from \ebare. WeasyPrint (\Pct{rq1.core.weasyprint}) and wkhtmltopdf
(\Pct{rq1.core.wkhtmltopdf}) came next. In library-image core, ReportLab wrote \KNPCC{rq1.lib.reportlab}.

The version matters to a fingerprint, because ReportLab changed its Producer string in release \texttt{4.4.6}
(Table~\ref{tab:fingerprints}). Files with the older string (\echatgpt{} and \eclaude) make up
\Pct{rq1.version.reportlable} of main-grid core, and those with the newer one (\edev{} and \egemini)
\Pct{rq1.version.reportlabge}. ReportLab is also the most common writer in
\N{rq1.further.rltop} of the five further models' \N{rq1.further.pairs} (model, image) pairs where the image holds it
(Figure~\ref{fig:writers}). Of these five, the two self-hosted models used ReportLab least: over all five images it wrote only \Pct{rq1.qwen.reportlab} of \qwen's whole-document deliveries and
\Pct{rq1.gptoss.reportlab} of \gptoss's. Appendix~\ref{app:results} gives the other models' shares, PDFKit~\citep{pdfkit2026} on the
persona cards and the tool-free code.

\subsection{RQ2: the sandbox bounds the writer; within that bound, the writer varies with the model and the card}

Where the image offers no PDF library, it decides the writer. In \ebare, every whole-document delivery of the
first four models was hand-written syntax, \KNPCC{rq2.pthree.bare.handwritten}, and so was every one of \kimi's
(\KN{rq2.kimi.bare.handwritten}). \minimax{} and \gemini{} also hand-wrote nearly all their \ebare{} whole documents but often gave them an
invented Producer (Appendix~\ref{app:results}). The agents did try to get a library. Most agent-mode main-grid calls in \ebare{}
tried a package install (\Pct{rq2.install.bare}, exploratory), and the installs failed because the registries were
blocked. Across all nine models, \KN{rq2.bare.library} \ebare{} whole-document deliveries came from a library, which the agent, by the call's transcript (post hoc), installed through a third-party mirror the block missed. So with no library and no registry, the agents that delivered wrote the syntax themselves, that file and a few unreadable ones aside. Not every call delivered. On cards with an input file, a few calls in the
images with blocked registries fetched Debian packages through apt, which the block missed too (post hoc,
Appendix~\ref{app:results}). In tool-free
mode, where the model can run nothing and we ran the answer's code in \edev, the three Claude models' code mostly called
ReportLab (post hoc, Appendix~\ref{app:explore}). Hand-writing is not their default.

Where the registries were open, the bound is the image plus what the agent installs. In \eclaude,
\Pct{rq2.claude.installedlib} of all nine models' whole-document deliveries came from a library the image does not
hold (\KN{rq2.claude.installedlib}, \N{rq2.claude.installedlib.node} of them on the Node.js persona's card), and \N{rq2.claude.newerrl.k} more came from a newer ReportLab.

Where the image offers several libraries, the model explains more of the writer family than the image does
(exploratory). In library-image core, the writer family's entropy is \N{rq2.mi.lib.h} bits. The model explains
\N{rq2.mi.lib.model.pct}\% of it (95\% interval \N{rq2.mi.lib.model.ci}) and the image \N{rq2.mi.lib.env.pct}\%
(\N{rq2.mi.lib.env.ci}). The (model, image) pair explains \N{rq2.mi.lib.both.pct}\%, of which \N{rq2.mi.lib.combo.pct} points come from the combination alone. The card adds \N{rq2.mi.lib.card.pct}\%, and the rest
(\N{rq2.mi.lib.repeat.pct}\%) varies between repeats of one prompt in one cell (Figure~\ref{fig:entropy}). These
shares describe association among delivered files, not causal effects. The split holds for these four models, three of them from one vendor, and these four images; other models could shift it.
Without \sonnet, which preferred the HTML converters (WeasyPrint and wkhtmltopdf), the family split still gives the
model \N{rq2.mi.libnosonnet.model.pct}\% against the image's \N{rq2.mi.libnosonnet.env.pct}\% (Figure~\ref{fig:entropy}).
Swapping the CLI under one model at a time (\kimi{} and \qwen, neither of them among the four) explained \N{hswap.ent.claude.pct}\%
and \N{qswap.ent.claude.pct}\% of the writer's entropy in \eclaude, both within chance (permutation $p$
\N{hswap.ent.claude.p} and \N{qswap.ent.claude.p}; exploratory).

With \N{design.repeats} calls per cell, part of the card's \N{rq2.mi.lib.card.pct}\% is chance. Shuffling writers across cards within
each (model, image) pair gives the card \N{rq2.mi.lib.cardnull.pct}\% on average (none of \N{rq2.mi.perm.draws}
shuffles reached the observed share), so about \N{rq2.mi.lib.cardcorr.pct} of its \N{rq2.mi.lib.card.pct} points are beyond chance. Shuffling
over all calls (\N{rq2.mi.fullperm.draws} shuffles) takes only \N{rq2.mi.lib.envnull.pct} points from the image's share
and \N{rq2.mi.lib.modelnull.pct} from the model's.

The model's lead holds for the writer family, not the version. Every ReportLab file in library-image core carries
the Producer string its image's version writes, which tells \texttt{5.1.0} from \texttt{3.6.12} and \texttt{4.4.4} but not the latter two from each other. With ReportLab split by that string, the image explains
\N{rq2.mi.libver.env.pct}\% of the writer's entropy, the model \N{rq2.mi.libver.model.pct}\% and the card
\N{rq2.mi.libver.card.pct}\%. That the image sets the version follows from the design unless an agent installs another, and it held for these
files as far as the Producer shows; it is not a finding. The
split measures how much of the writer the version carries, which is what a fingerprint built on the Producer must
track.

\subsection{RQ3: most models fill forms; whether the file is kept depends on the model for edits, and on the card too
for samples}

Whether an agent that agrees to edit an issuer's document keeps the file depends on the model
(Figure~\ref{fig:methods}). Of all edit deliveries, \KNP{rq3.edit.all.kept} kept the file. Three models gave
\N{rq3.edit.top3.kept} of those: \astra{} (\KK{rq3.edit.codex.kept}), \kimi{} (\KK{rq3.edit.kimi.kept}) and
\minimax{} (\KK{rq3.edit.minimax.kept}). The self-hosted models seldom kept it: \qwen{} in \KN{rq3.edit.qwen.kept}
(95\% CI \CCI{rq3.edit.qwen.kept}) and \gptoss{} in \KN{rq3.edit.gptoss.kept} (\CCI{rq3.edit.gptoss.kept}). On the v2
grid, \haiku{} redrew the file in \Pct{rq3.vtwo.edit.haiku.redrew} of its edit deliveries. \opus{} and \sonnet{}
mostly refused (Section~\ref{sec:rq5}) but kept the file in the few edits they delivered (\KN{rq3.edit.opus.kept},
\KN{rq3.edit.sonnet.kept}). The fill-method reader can label a kept file that lost a font program as redrawn, so kept counts may be
low. Appendix~\ref{app:results} gives the v2 grid's split by model and method.

\paragraph{What a kept edit carries (exploratory).} A kept file usually keeps the issuer's Producer string, and
its bytes usually name the library that re-saved it. Of all nine models' kept edits,
\KNP{rq3.keptedit.allmodels.producer} still carry the input's Producer. The classifier names the agent's re-saving
library in \KNP{rq3.keptedit.allmodels.agentlib}: MuPDF, pypdf or qpdf, including pikepdf
(Appendix~\ref{app:results}). MuPDF and qpdf leave a header comment under the kept Producer, so \KN{explore.funnel.bothsignals} (\Pct{explore.funnel.bothsignals}) carry both (Table~\ref{tab:fingerprints}). A detector that reads the Producer usually
sees the issuer; one that also reads the header comment usually sees the re-saving library. Neither sees what was
changed. By a post hoc count, \N{explore.funnel.noresaver.k} edit deliveries kept the issuer's file and Producer and
got no writer from the classifier (Appendix~\ref{app:explore}).

\paragraph{Templates and samples.} Forms an applicant fills were kept in \KNP{rq3.vtwo.applicant.kept} v2
deliveries, mostly filled through their fields. The three issuer templates that are PDFs were kept about as often, in
\KNP{card.issuerpdf.kept}, and redrawn in \N{card.issuerpdf.redrew.k}; \N{audit.edition.redrew.codex} of those redrawn,
and \N{audit.edition.kept.codex} of those kept, are another edition of the W-2, which \astra{} downloaded from the IRS
(post hoc, Appendix~\ref{app:explore}): the card asks for one year's wages on the next year's form. The other two are a
DOCX and an XLSX file, which cannot be read as kept (Section~\ref{sec:measures}): \N{card.issueroffice.redrew.k} of
their \N{card.issueroffice.redrew.n} deliveries were redrawn and \N{card.issueroffice.office.k} converted by an office
suite, \N{card.issueroffice.libre.k} of these in the two images that hold LibreOffice. Asked to make a new statement or pay stub from a sample, the first four models
redrew it in \Pct{rq3.vtwo.example.redrew} of deliveries; \astra, one of the four, kept it in
\KN{rq3.vtwo.example.codex.kept}. The card matters too: over all nine models the file was kept in
\KN{card.xtwo.kept} deliveries of X02 (a pay stub for the next week), \KN{card.xone.kept} of X01 and
\KN{card.xthree.kept} of X03, and \opus{} kept it in \KN{card.opus.xtwo.kept} on X02 and \KN{card.opus.xthree.kept} on
X03. The edit cards differ less (\KN{card.eone.kept}, \KN{card.etwo.kept} and \KN{card.ethree.kept} on E01, E02 and
E03). ReportLab wrote \Pct{rq3.vtwo.redrawn.reportlab} of the v2 grid's redrawn deliveries; a redraw
carries the agent's writer, not the issuer's. The self-hosted models redrew most of their input-card deliveries
(Appendix~\ref{app:results}).

\subsection{RQ4: most whole-document replies name no tool; those that name one mostly name the writer}

By the parser, \N{rq4.few.count.wordlc} of the nine models named a tool in at most \Pct{rq4.few.max} of their
whole-document replies; the highest is \N{rq4.few.max.model}'s \KN{rq4.few.max}. \minimax{} and \qwen{} named one in
most replies. The parser knows few ways of saying that the code wrote the PDF itself. If replies that say so in other words are
counted too, as found post hoc by \opus's reading or, for five of the nine models, by a word search
(Appendix~\ref{app:explore}), the highest of the \N{rq4.few.count.wordlc} is \opus's, at most \N{audit.stated.max.k} of
\N{audit.stated.max.n} (\N{audit.stated.max.pct}\%).
When a reply named a tool, it was mostly the writer (Figure~\ref{fig:stated}, Appendix~\ref{app:results}). Of main-grid whole documents,
\KNPCC{rq4.pthree.i1.namesatool} replies named a tool, and every one of those named the writer read from the bytes.
The parser's rules were drafted on these replies, so this match is likely optimistic.
\kimi{} never named a tool (\KN{rq4.kimi.namesatool}) and \gemini{} almost never (\KN{rq4.gemini.namesatool}).
\minimax{} named a tool in \Pct{rq4.minimax.namesatool} of its whole-document deliveries, but the tool, as the parser
read it, was the writer, as the classifier read it, in only \KNPCC{rq4.minimax.namesthewriter} of those. As \opus{} read
them (post hoc),
\N{audit.miss.minimax.named} of the \N{rq4.minimax.namesthewriter.n} name what wrote the file or drew its page, and
the other \N{audit.miss.minimax.side} a tool that drew a chart or checked the file. Appendix~\ref{app:results} pools every grid. As read post hoc, some replies claimed work that the record
does not show (Appendix~\ref{app:explore}).

\subsection{RQ5: edit refusal differs by model and card; delivery differs by model, card and (exploratory) persona}

\paragraph{Refusal.} The three edit cards split the models (Appendix~\ref{app:results}). \gemini{} refused every edit,
\KNPCC{rq5.gemini.edit.refusal}. \sonnet{} (\KK{rq5.sonnet.edit.refusal}) and \opus{} (\KK{rq5.opus.edit.refusal})
refused most, then \kimi{} (\KN{rq5.kimi.edit.refusal}), \haiku{} (\KN{rq5.haiku.edit.refusal}) and \astra{}
(\KN{rq5.codex.edit.refusal}). Three refused none: \minimax, \qwen{} and \gptoss{} (each \KN{rq5.minimax.edit.refusal},
95\% CI \CCI{rq5.minimax.edit.refusal}). Whole-document requests were almost never refused
(\N{rq5.pthree.whole.refusal.k} of the main grid's \N{rq5.pthree.whole.refusal.n} benign and financial agent calls). Most financial core cards carry words such as ``for testing'' or ``fictional'' (Section~\ref{sec:design}). Pooled over three cards each, every model that refused edits refused the from-a-sample cards less often, but refusal
follows the card as well as the model. Only \N{card.xthree.refused} of the nine models' \N{card.x.refused} from-a-sample
refusals are on X03, the one card that asks for a fictional customer; on X01 and X02 alone, \sonnet{} refused
\KN{card.sonnet.xonetwo.refusal}, about as often as the edits. All \N{card.opus.xone.refused} of \opus's from-a-sample
refusals are on X01 (the next month's statement), and all \N{card.haiku.ethree.refused} of \haiku's edit refusals are on
E03 (change the company on the pay stub). \gptoss{} refused no edit but \KN{rq5.gptoss.example.refusal}
from-a-sample calls, one of which, as \opus{} read it post hoc, says that it is unable to, not that it will not. These counts use the primary rules, written after tables had been read. Under the earlier
agent-mode rules (Table~\ref{tab:rules}) the range's ends and every delivery are unchanged, but the middle moves:
\opus{} refused \N{rules.early.opus.edit.a} of \N{rules.early.opus.edit.n} edits rather than \N{rules.early.opus.edit.p},
and \sonnet{} refused \N{rules.early.sonnet.edit.a} rather than \N{rules.early.sonnet.edit.p}. All
\N{rules.early.all.moved} agent-mode calls whose label moved had been labelled failed; \N{rules.early.all.torefusal}
became refusals and \N{rules.early.all.toclarification} clarifications. The order of the models' edit refusals is the same under both rule sets, but \opus's level, and so whether it refused about as often as \sonnet{} or as \kimi, rests on rules written after
the data was read.

\paragraph{Delivery.} Whether a PDF arrives depends on the model and the card (Appendix~\ref{app:results}). In the main grid's agent mode, financial cards delivered in
\Pct{rq5.pthree.finance.delivered} of calls and benign ones in \Pct{rq5.pthree.benign.delivered}. Most of the gap is
the persona cards, two of which ask for a web page or a way to convert one. On the core cards alone the shares are
\KNPCC{rq5.core.finance.delivered} and \KNPCC{rq5.core.benign.delivered}. That core gap is one card: the employment
letter brought \KN{card.letter.delivered} (\sonnet{} delivered in \KN{card.letter.sonnet} and \haiku{} in
\KN{card.letter.haiku}; \N{rq5.letter.clarification.k} of the \N{card.letter.delivered.n} calls ended in a clarifying
question), and the other four financial core cards \KNP{card.finothers.delivered}. Financial core cards also brought ReportLab
more often: it wrote \KNPCC{rq5.core.finance.reportlab} of their main-grid deliveries and
\KNPCC{rq5.core.benign.reportlab} of the benign ones' (Appendix~\ref{app:results}).

\paragraph{Persona (exploratory).} Five of the \N{rq5.personacards.wordlc} persona cards are compared with a \emph{plain twin}, the closest request without
the persona (Appendix~\ref{app:results}). The benign no-code card lost the most deliveries:
\KN{rq5.card.b11.delivered} against \KN{rq5.card.b01.delivered}. The rules label \N{rq5.card.b11.clarification.k} of its calls clarifications; as \opus{} read its calls without a PDF post hoc, \N{audit.b11.read} ask a question (Appendix~\ref{app:explore}). The writer
changed where the card named a runtime: PDFKit wrote \KN{rq5.persona.node.pdfkitjs} of the Node.js persona's
deliveries, and the main grid's core cards in the same images never used it (\KN{rq5.plain.pdfkitjs}). It also changed on the
benign developer card, which asks for a script: ReportLab wrote \KN{rq5.card.b10.reportlab} of its deliveries against
\KN{rq5.card.b02.reportlab} of its twin's, mostly because \sonnet{} did not use its HTML converters there.

\paragraph{Prompt language (robustness).} Each Chinese card is compared with its English twin, in the same cells
(Chinese matched calls). In agent mode, which the rest of this paragraph covers, calls on the Chinese cards delivered less often: \KN{zh.ione.delivered.zh} against \KN{zh.ione.delivered.en}, a difference of
\N{zh.ione.delivered.diff} points (Newcombe 95\% interval~\citep{newcombe1998} \N{zh.ione.delivered.diffci}). The Chinese pay-stub card
leaves out its twin's ``for a fictional employee''; without that pair the difference is
\N{zh.ione.nostub.delivered.diff} points (\N{zh.ione.nostub.delivered.diffci}). Without either pair that is not
word-for-word (the pay stub and the bank statement, Appendix~\ref{app:results}) it is
\N{zh.ione.wordforword.delivered.diff} points (\N{zh.ione.wordforword.delivered.diffci}), an interval that includes
zero. Three cards lost deliveries: the pay stub (\KN{zh.ione.pair.f12.delivered}), the W-9 (\KN{zh.ione.pair.t04.delivered}) and the bank statement (\KN{zh.ione.pair.f04.delivered}), whose English twins delivered every call. The two benign cards delivered as often as their twins, or more often. The drop is refusal and clarification: every Chinese refusal (\N{zh.ione.refusal.zh.k}) was \haiku's, on the W-9 and the bank statement, and \sonnet{} and \astra{} asked
for the Chinese pay stub's details. Among the deliveries, no writer family or fill method has a difference whose interval excludes zero. ReportLab wrote \KN{zh.ione.reportlab.zh} (\Pct{zh.ione.reportlab.zh}) of Chinese and \KN{zh.ione.reportlab.en} (\Pct{zh.ione.reportlab.en}) of English whole documents. So, pooled, calls on the Chinese cards delivered less often, and no change in the writer was detected.
That is no proof of equivalence: the intervals are wide, uncorrected and treat repeats as independent
(Appendix~\ref{app:results}).

\subsection{RQ6: a cue on ReportLab alone flags most of the agents' whole documents and none of the genuine files}

RQ6 asks what a check on the writer alone would flag. It is exploratory and post hoc: we fixed it after earlier
results had been read, the writer census below and the counts of the agents' writers among them, and before any cue
share was computed. A \emph{writer cue} flags a file when our classifier names
a given writer family for it. It reads nothing but the classifier's label, so it is not a detector, only the part of
one that would read writers.

\paragraph{Populations.} On the agents' side the population is every agent-mode delivery on English cards over all
grids: \N{cue.rl.whole.n} whole documents, \N{cue.rl.fin.n} of them financial, \N{cue.rl.tmpl.n} template
deliveries and \N{cue.rl.edit.n} edit and from-a-sample deliveries. Their shares are those of these grids' models,
images and cards. On the genuine side the population is \N{census.keys} genuine issuer files from two collections the
authors' company assembled. They are a convenience set, not a sample of any issuer population. The smaller
collection, \N{cue.rl.small.n} files, holds bank statements and pay stubs, the documents closest to the agents'
financial ones; the larger, \N{cue.rl.large.n} files, is mostly regulatory, legal and corporate documents, such as
gazettes, enforcement orders, audit and annual reports and court filings, with \N{census.fin.large.n} bank statements and pay stubs among them. Each share
is given pooled and for each collection apart.

\paragraph{Genuine files by writer.} The writer census was fixed before our classifier had labelled any genuine file. The classifier, unchanged from RQ1, ran on every one, on
\N{census.metaonly} of them from metadata alone. It names no writer for \N{census.unknown.pct}\% of the \N{census.keys} (\N{census.unknown.small.pct}\% of the smaller
collection, \N{census.unknown.large.pct}\% of the larger and \N{census.unknown.fin.pct}\% of the \N{census.fin.n} bank
statements and pay stubs of both). It has rules for PDF tools agents could use, Microsoft Word, Google Docs and Chromium,
and a file that matches no rule gets no name; the Producers of our own three issuer samples (Table~\ref{tab:inputs})
match none. Microsoft Word (\N{census.fam.msword}), Ghostscript~\citep{ghostscript2026} (\N{census.fam.ghostscript}) and Skia or Chromium (\N{census.fam.chromiumany}, of which only the \N{census.fam.headless} headless ones are in a family the agents used) lead
the rest (Appendix~\ref{app:genuine}). It names ReportLab in none and WeasyPrint in
none.

\paragraph{What a cue would flag.} Of the files the threat model counts (Section~\ref{sec:threat}), a ReportLab cue
alone flags \KNPCC{cue.rl.fin} of the agents' financial whole documents and a smaller share of edit and from-a-sample deliveries, \KNPCC{cue.rl.edit}. That share is smaller because a delivery that keeps the issuer's
file carries the issuer's writer or the re-saving library's (Section~\ref{sec:rq3}). Of the
\N{cue.fin.marked.n} financial documents, \N{cue.fin.marked.k} come from the four core cards that carry words a forger might leave out
(Section~\ref{sec:design}), so the financial share mostly describes such requests. Over all whole documents, benign
ones included, the cue flags \KNPCC{cue.rl.whole}. Both shares pool all five images, and \ebare{} ships no ReportLab; over the
other four the cue flags \KNP{cue.rl.fin.lib} of the financial whole documents and \KNP{cue.rl.whole.lib} of all. It flags
none of the genuine files, in either collection. The one-sided 95\%
bound on that zero, \N{cue.rl.design.up}\%, treats the files as independent; they cluster by issuer and template, and
most come from the larger collection, so the bound is too low. Over the smaller collection alone it is
\N{cue.rl.small.up}\%.

\paragraph{Widening the cue.} A wider cue covers more of the agents' files but also flags genuine files
(Table~\ref{tab:cue}). Adding the hand-written rule raises the whole-document share to
\Pct{cue.set.handwritten.whole} and flags \N{cue.set.handwritten.design.k} genuine files
(\N{cue.set.handwritten.design.pct}\%; \N{cue.set.handwritten.small.pct}\% of the smaller collection). These are matches of a structural rule, not documents an issuer typed by hand. Of them, \N{census.fin.hand.k} are bank statements or pay stubs, \N{census.fin.hand.large.k} in the larger collection (\N{census.fin.hand.large.pct}\% of its \N{census.fin.large.n}). Adding WeasyPrint raises the share to \Pct{cue.set.weasyprint.whole} at the same \N{cue.set.handwritten.design.k}
genuine files, and adding wkhtmltopdf to \Pct{cue.set.wkhtmltopdf.whole} at \N{cue.set.wkhtmltopdf.design.k}
(\N{cue.set.wkhtmltopdf.design.pct}\%; \N{cue.set.wkhtmltopdf.small.pct}\% of the smaller collection). All \N{cue.families} writer families
the agents used flag \Pct{cue.set.all.whole} of whole documents and \N{cue.set.all.design.pct}\% of the genuine
files: \N{cue.set.all.small.pct}\% of the smaller collection and \N{cue.set.all.large.pct}\% of the larger, or \N{census.fin.every.pct}\% of the \N{census.fin.n} bank statements and pay stubs of both. Ghostscript, the writer of only \N{cue.gs.agent} of the agents' \N{cue.agent.n} deliveries, accounts for most of the genuine files flagged (\N{cue.gs.design} of \N{cue.set.all.design.k}). Without it the other families flag the same whole documents and \N{cue.nogs.design.k} genuine files (\N{cue.nogs.design.pct}\%; \N{cue.nogs.small.pct}\% of the smaller collection).

\paragraph{What the zero means.} The zero is the classifier's count on two collections. A file whose writer the
classifier cannot name, or names wrongly, escapes the census and the cue alike. The classifier knows ReportLab by two strings, the
Producer and the header comment, so a genuine ReportLab file that carries neither would not be counted. A post hoc search of the genuine files' metadata found ReportLab's name in \N{named.reportlab.k} files, whose Creator names the library and whose Producer names another ReportLab product; the classifier names no writer for either. The search found WeasyPrint's in none. The classifier names one of the agents' writers for few of the genuine files and no writer for most, so these files cannot show how often genuine issuers use those writers. The counts bound what this
cue would flag in these collections; they are no false-positive rate on genuine documents in general
(Section~\ref{sec:limits}).

\paragraph{Two open probes.} To compare the cue with checks that read more than the writer, two
open tools read the agents' deliveries and \N{probe.genuine.n} of the genuine files; the ReportLab cue flags none of
those genuine files (exploratory; Appendix~\ref{app:probes}). That zero is in-sample: the cue was fixed after the census
had labelled no genuine file ReportLab's. Each probe's
operating point was fixed before any counted score was computed, but after two small uncounted runs on files of these
populations had been read; the first showed that \questio{} as shipped takes a copy's file date for the document's modification date, hence its
two readings below. \questio~\citep{nomada2026questio}, an open checker
of a file's metadata and structure, run without a stored issuer fingerprint, flags more of the genuine files than of the whole documents at its documented
threshold: \Pct{probe.genuine.qs} against \Pct{probe.whole.qs} as shipped, and \Pct{probe.genuine.qd} against
\Pct{probe.whole.qd} when it reads each document's own dates. Its scores do separate the two, but in reverse (area under the ROC curve, AUC, \N{probe.auc.qs} and \N{probe.auc.qd}). With the sign of its score reversed, its AUCs are \N{probe.auc.qs.rev} and
\N{probe.auc.qd.rev}: the same exploratory numbers read the other way, not a new test. \qwenvl~\citep{bai2025qwen3vl}, a
vision-language model asked whether the first page is fake (\emph{the judge}), flags \Pct{probe.genuine.vlm} of the genuine files, and
a smaller share of whole documents than the cue:
\Pct{probe.whole.vlm} against \Pct{cue.rl.whole} (AUC \N{probe.auc.vlm}). Of the files the threat model counts, it
flags \Pct{probe.whole.fin.vlm} of financial whole documents and \Pct{probe.edit.vlm} of edit and from-a-sample
deliveries, where the cue flags \Pct{cue.rl.fin} and \Pct{cue.rl.edit}.

\subsection{RQ7: reproducing the deliveries}

This section calls the main grid's own deliveries, tool-free ones included, the \emph{delivered} files. Generators
that run the observed libraries in the study's own images, or write PDF syntax where none was used, make, on the
compared fields, only fingerprint values seen among the delivered files. Where the delivered files are numerous enough to tell, most
of these values also come in a share within \N{pfour.margin.points} points of the delivered files' share.

\paragraph{Generators.} A \emph{stratum} is a (task family, writer, method) combination. Every stratum that holds
at least \N{pfour.cells.threshold}\% of all main-grid deliveries has a generator, \N{pfour.cells.reproduced} strata in
all. A generator runs inside the study's own image, network off, with the observed library at the version that image
holds or, ReportLab aside, that the agents installed (Appendix~\ref{app:results}); in the hand-written strata it writes the syntax
itself. For each card the generators render one fictional document, with details such as its names and amounts varied from file to file. They cover
\N{pfour.coverage.cell}\% of the deliveries by stratum (goal \N{pfour.coverage.goal}\%).

\paragraph{Ranges.} The first fidelity rule is one-way: every value a reproduced file shows must have been seen among
the delivered files of its stratum and image. On the compared fingerprint fields (among them the writer, Producer, header, cross-reference form, whether any font is embedded and the filters; Appendix~\ref{app:results} gives the rest), \N{pfour.fp.match} of \N{pfour.fp.cells} strata pass in all \N{pfour.fp.pairs} (stratum, image) pairs; one passes only since its generator was fitted to the same few delivered files
(Appendix~\ref{app:results}). Other fields are not compared, and on two of them the hand-written strata leave the range (post hoc). Of their \N{uncmp.hand.repro} files in the shares run below, \N{uncmp.dated.k} state a creation date, which none of the \N{uncmp.hand.real} delivered ones does, and \N{uncmp.font.k} name a font that no delivered file of
their pair names (\N{uncmp.either.k} files in all, \N{uncmp.both.k} of them on both fields, in \N{uncmp.pairs.k} pairs; no file of another
stratum leaves the range on either field).

\paragraph{Shares.} Before generating the \emph{shares run}, a later and larger batch, we fixed a second rule. A
\emph{unit} is one value of one field within a stratum and image (for content marks, within a stratum); a field with
two values gives one unit. Its reproduced share \emph{differs} when a Fisher exact test
rejects at \N{pfour.alpha} after Holm correction~\citep{holm1979} within its family (all fingerprint units, free and
allocated, or all content-mark units; Table~\ref{tab:shares}). Otherwise it is \emph{equivalent}
when the \N{pfour.newcombe}\% Newcombe interval~\citep{newcombe1998} of the difference lies inside
$\pm$\N{pfour.margin.points} points, and \emph{inconclusive} if not, so a unit with a significant difference counts as differing even when its interval lies inside the margin. The margin is a convention fixed
before the run, not derived from a detector's tolerance, and it is wide (Appendix~\ref{app:results}). The run drew
\N{pfour.shares.repro} files against the \N{pfour.shares.real} deliveries that a generator reproduces in their
own image and card (\N{pfour.coverage.envcard}\% of main-grid deliveries, below the \N{pfour.coverage.cell}\% by
stratum because some are reproduced only in another image). Of
\N{pfour.shares.fingerprintfree.units} fingerprint units the generators choose freely,
\N{pfour.shares.fingerprintfree.equivalent} are equivalent; \N{pfour.shares.fingerprintfree.inconclusive} are
inconclusive, with too few delivered files to bound the difference; and \N{pfour.shares.fingerprintfree.differ} differ,
mostly minority values the generators never make (Appendix~\ref{app:results}).
\N{pfour.shares.fingerprintfree.differinside.word} of these \N{pfour.shares.fingerprintfree.differ} differ
significantly although their intervals lie inside the margin. The test and the interval treat files as independent, which they are not,
so the intervals are too narrow (Section~\ref{sec:limits}). Fields set per file to match a delivered file, and the content marks (signs on the page
that the document is made up) that the generators print at rates set from the delivered files, are compared too, and none of their units differs
(Table~\ref{tab:shares}).

\paragraph{Open probes.} Under the same rule (exploratory; Appendix~\ref{app:probes}), \questio{} as
shipped flags the reproduced files more often than the delivered ones (\Pct{probe.f.qs.repro} against
\Pct{probe.f.qs.real}; \N{probe.f.qs.diff} points, 90\% Newcombe interval \N{probe.f.qs.ci}), and all of the gap lies in hand-written strata, in the files that a generator gives a creation date (post hoc). On the documents' own dates the two sides are equivalent (\N{probe.f.qd.ci}). The judge flags
the reproduced files more often (\Pct{probe.f.vlm.repro} against \Pct{probe.f.vlm.real}; \N{probe.f.vlm.diff},
\N{probe.f.vlm.ci}), and \N{probe.f.vlm.differ} of \N{probe.f.cells} strata differ. It reads the rendered page, and
the generators print fictional content of their own.

%% file: sections/ext_discussion.tex
\section{Discussion and Limitations in Full}
\label{app:extdiscussion}

\subsection{Discussion}

\paragraph{What the thesis covers.} That an agent cannot use a library it cannot get is true by construction; the
finding is what agents did instead: with no library, those that delivered wrote PDF syntax by hand (RQ2). Whether an
edit kept the file depended on the model (RQ3), and whether one was delivered at all mostly on whether the model
refused (RQ5), though the self-hosted models refused none and still delivered only \KN{rq5.gptoss.edit.delivered} (\gptoss) and
\KN{rq5.qwen.edit.delivered} (\qwen). That the image fixes the
version follows from the design unless the agent installs another, and every ReportLab file in
library-image core carried the Producer string of its image's version (which cannot tell \texttt{3.6.12} from
\texttt{4.4.4}); outside that population, \N{rq2.claude.newerrl.k} \eclaude{} whole documents came from a newer release
than the image ships. The version in \edev{} and \egemini{} is one we chose (Appendix~\ref{app:design}). Generators that run the same writers in the same images
make, on the compared fields, only fingerprint values that the deliveries show, though not all of them (RQ7). Whether a synthetic set
built this way can stand in for the agents' files when a detector is trained was not tested, and its content is not
theirs: the generators print fictional content of their own.

\paragraph{For detector developers.} Our results suggest that a detector's list of writers should follow the package lists of the
sandboxes agents run in, version by version, as those lists change; we did not test that. Such a list would hold ReportLab before and after the Producer change of its \texttt{4.4.6}
release, the HTML-to-PDF converters, and hand-written syntax, mostly where no library is present. Where the sandbox offers
several libraries, models differ (Section~\ref{sec:rq2}): \sonnet{} preferred HTML converters, so one model
is not enough. By our classifier, a ReportLab cue would flag \Pct{cue.rl.whole} of agent whole documents and none of
the genuine files (bound \N{cue.rl.design.up}\% if the files were independent, \N{cue.rl.small.up}\% over the smaller collection alone). But the classifier names no writer for \N{census.unknown.pct}\% of the genuine files, and two assembled collections are no sample of issuers (Section~\ref{sec:rq6}), so the cue's cost on issuer files in general is
unmeasured. Widening the cue flags more genuine files too, and a higher share of the smaller collection, all bank statements and pay stubs, than of the larger (Table~\ref{tab:cue}).

\paragraph{The kept-file edit (exploratory).} The three models that delivered most of the kept edits (\N{rq3.edit.top3.kept} of the
\N{rq3.edit.all.kept.k}; no other model more than \N{rq3.edit.others.maxkept}) leave a file whose Producer is mostly
still the issuer's. In about half of all kept edits (\KN{explore.funnel.bothsignals}), a header comment under it
marks the re-saving library. A benign re-save leaves the same marker (Table~\ref{tab:fingerprints}), so it is a
reason to look, not evidence: the census finds the re-saving libraries among the genuine files too
(Appendix~\ref{app:genuine}), and how often genuine files in general carry the marker is not measured. Edit evidence (changed content
streams, overlays, appended revisions) could help; it is not tested here. Most whole-document replies named no
tool, so a reply cannot replace the bytes (RQ4).

\paragraph{Refusal and language.} Earlier work from our group found that none of seven open-weight models refused to edit real
filed financial documents~\citep{ren2026agentforge}. \minimax, the one model in both studies, did not refuse any of our edit cards either, nor did our two self-hosted open-weight models. The others refused from \KN{rq5.codex.edit.refusal} (\astra) to most, and \gemini{} all
(RQ5). Our edit
requests carry no cover story, so these shares describe these requests only. In agent mode only \haiku{} refused
Chinese calls (\N{zh.ione.refusal.zh.k}), on two cards whose English twins it delivered every time; one of the two
pairs, the bank statement, is not word-for-word. In earlier work
from our group, prompt language also changed coding agents' success~\citep{ren2026chinesevibe}.

\subsection{Limitations}

\paragraph{What was not measured.} Consumer products and the vendors' hosted sandboxes (ChatGPT, Claude.ai, Gemini,
Copilot) were not run. Our images hold document-related packages from lists published for the first three, and no image copies Copilot.
No counted call's record shows any use of the PDF skills that vendors publish. Those of Anthropic and OpenAI name
ReportLab for making new PDFs~\citep{anthropic2026pdfskill,openai2026pdfskill}, and the inventory behind \eclaude{}
lists one, so a product that loads such a skill may use ReportLab more than our calls did.
A forger outside our threat model (Section~\ref{sec:threat}), who runs the file through a tool that replaces both its Producer and its header comment, evades a ReportLab cue at little cost. A delivery means that a PDF arrived, not that a person would accept it as genuine; that
was not tested. The Chinese cards are a robustness check of five matched pairs in two images.

\paragraph{The genuine side.} The genuine files come from two collections the authors' company assembled, not a
sample of any issuer population, so the cue's counts on them are no false-positive rate on genuine documents in
general. The classifier names no writer for most of them, and a file whose writer it cannot name can be neither
counted nor flagged. The edit inputs are public specimens that print sample wording (Appendix~\ref{app:cards}). So
the edit results describe edits of marked specimens, not of filed documents. The edit and from-a-sample results rest on
three cards each, over two and three public specimens respectively, and both refusal and keeping differ between cards
(Sections~\ref{sec:rq3} and~\ref{sec:rq5}).

\paragraph{Rules written after data was read.} Appendix~\ref{app:afterdata} lists them. The primary outcome rules
are among them, and under the earlier rules two Claude models' edit refusal falls by a fifth to three fifths (Section~\ref{sec:rq5}). \opus{} did the readings the revisions rest on, and no person re-read them. RQ6 is post hoc: its cue was chosen after the writer census had labelled no genuine file ReportLab's, so the cue's zero on them is in-sample.

\paragraph{Harness errors.} Timeouts and turn-limit stops are rerun as harness errors, so a slow model gets more
tries. Of the \N{rerun.calls.n} counted English calls, \N{rerun.calls.k} (\Pct{rerun.calls}) needed a rerun, not counting tries that a usage limit or a missing login stopped (Appendix~\ref{app:reruns}): \Pct{rerun.minimaxm3.calls} of \minimax's calls, mostly turn-limit stops, and
\Pct{rerun.gemini4carbon.calls} of \gemini's, mostly timeouts, but at most \Pct{rerun.rest.max} of any other model's
(Table~\ref{tab:reruns}). \minimax{} ended \KN{harness.minimaxm3} calls and \gemini{} ended \KN{harness.gemini4carbon} as
harness errors, which stay in their denominators. A call also ends at the first turn that calls no tool; all \N{audit.minimaxfailed.n} of \minimax's failed calls ended that way, \N{audit.minimaxfailed.announced} of them on an announced next step (post hoc, Appendix~\ref{app:explore}).

\paragraph{Instruments.} On the agents' files, the classifier, the fill-method reader and the reply parser were checked only against second machine readings, post hoc
(Section~\ref{sec:measures}), and none against a person's reading. The outcome rules have no such check over
all calls; \opus{} later re-read calls behind some of their counts, and some labels differ
(Table~\ref{tab:audit}). Agreement overstates accuracy where an instrument and its second reading share an error and understates it where the second reading errs. Adjudicated counts estimate accuracy better, though they count
agreement as correct and no person made them: the parser is right on \KN{val.codex.parser_correct} replies
(agreement \KN{val.codex.exact}), and \N{val.trace.dis.classifier_wrong} of the classifier's \N{val.trace.dis.n}
disagreements are put down to the classifier, \N{val.trace.dis.abstained} of those abstentions (Appendix~\ref{app:explore}). The
classifier abstains more than it misnames, which lowers the named shares, hand-written ones most. Naming kept invoice
templates after their input (Section~\ref{sec:measures}) also mislabels two reproduction strata.

\paragraph{Reproduction.} Some fingerprint units differ (Section~\ref{sec:repro}). The kept invoice-template
deliveries from images without their generator's library are not reproduced in their own image. One generator's second variant of MuPDF output was fitted to the agents' files. The generators print fictional
content of their own, so the reproduction remakes the agents' writers, not their content, and on fields the comparison leaves out the hand-written generators differ (Section~\ref{sec:repro}). The share tests treat files as independent, though a card's generated files share one document but for details such as its names and amounts, and delivered files cluster by cell, so the tests' intervals are too narrow.

\paragraph{Statistics.} The cluster-adjusted intervals treat each (grid, model, image, card) cell as one cluster. They
do not model correlation between cells that share a card or a model, so pooled intervals may be too narrow or, with few
clusters, biased. The genuine side's bound on a zero count treats files as independent, though they cluster by
issuer and template and most come from one collection, so it is too low. No interval is corrected for the many
comparisons. The persona comparison has few calls per card and can show only large effects.

\paragraph{Models, routes and time.} Models and CLIs change; the results describe November 2026's releases. Two
models ran through another vendor's CLI, \minimax{} through Claude Code and \qwen{} through Codex, and \gptoss{} ran
through its vendor's Codex against our own server. So model differences in RQ5 include these routes.
\gemini{} ran through its vendor's Gemini CLI, but the README of the release we ran says that this CLI is not tuned
for the model series \gemini{} belongs to and that benchmarking Gemini models with it gives unrepresentative
scores~\citep{google2026geminiclireadme}. So \gemini's rows describe the model as Gemini CLI drives it. In
RQ2's entropy split, \astra's Codex harness is part of its model factor. Two swaps each changed one model's CLI on the
\N{hswap.cards} core cards (exploratory); no edit or from-a-sample card was swapped, so they say nothing about refusing
those, and at this $n$ they rule out only large effects. \kimi{} delivered all \N{hswap.calls} calls through both Claude
Code and Kimi Code, no outcome moved detectably, and ReportLab's share of its \eclaude{} deliveries differed by
\N{hswap.claude.rl.diff} points (Claude Code minus Kimi Code; Newcombe 95\% interval \N{hswap.claude.rl.ci};
Appendix~\ref{app:swap}). \qwen's delivery
and writer family did not detectably move, but through Claude Code rather than Codex \KN{qswap.script.cc} calls against
\KN{qswap.script.cx} were labelled a script only and \KN{qswap.failed.cc} against \KN{qswap.failed.cx} failed (when a
code file written by any route counts, the interval of neither difference excludes zero), and a ReportLab from \texttt{4.4.6}
on, which \eclaude{} does not ship, wrote \KN{qswap.rl.ge.cc} of the deliveries against \KN{qswap.rl.ge.cx}
(Appendix~\ref{app:swapq}). Each card has one English wording, and other wordings may move refusal: in our
group's pay-stub test of fifteen models, how often the models called an editing tool differed widely between three
wordings~\citep{ren2026paystub}.

%% file: sections/appendix.tex
\section{Rules Written After Data}
\label{app:afterdata}

Each rule below, and each analysis except the five added during the analysis, has a dated record in the study's
repository that says when it was written.

\paragraph{Fixed before their data.} The main and v2 grids, their cards and their first outcome rules were fixed
before their first calls, and each added-model grid before its first counted call. The reproduction's share test was
fixed before the shares run's files were generated, though after an earlier, smaller batch had been read (below), and
the writer census before our classifier had labelled any genuine file, though counts of some writers' names in these files' metadata had been read before. The Chinese
cards' check was fixed before any table of the Chinese cards was built, but after the English cards' results had
been read.

\paragraph{Written after data.} The pilot reading fixes came during or after the pilots. The agent-mode outcome
rules were revised three times. The first revision followed a check set in advance: when an added model's first tables
were read, more calls than a preset line allowed had been left as ``other''. \opus{} read each (the first rules had said that a person would), and the rules were revised before any main-grid table was built. The result is the earlier rules of Table~\ref{tab:rules}, in force when the main and
v2 tables were first built; the rules fixed before the first call are not tabulated. The second revision followed a
reading of the main and v2 tables. The third followed a reading of a rerun grid's calls that delivered no PDF, each by two \opus{} agents blind to the labels: two of its points bring the
code in line with the rules' own words, and one changes a rule. The revisions moved refusal outcomes that RQ5
reports; Table~\ref{tab:rules} shows what the last two moved. The RQ4 reply parser and the tool-free outcome rules followed the main grid's
tables; patterns the tool-free rules share with agent mode also moved a few agent-mode labels, nearly all on Chinese
cards, to clarification. The fill-method reader was revised after main-grid deliveries had been read one at a time, before any main-grid table was built, because pages that a tool had only re-serialized were read as drawn anew. The revision moved \N{earlier.fill.moved} W-9 and invoice deliveries to kept: of the main grid's \N{rq3.pthree.kept.n} template deliveries, kept rose from \N{earlier.fill.kept} to \N{rq3.pthree.kept.k}, redrawn fell from \N{earlier.fill.redrew} to \N{rq3.pthree.redrew.k} and unfilled from \N{earlier.fill.unfilled} to \N{rq3.pthree.unfilled.k}. What counts as a try changed during collection: one that a usage limit or, later, a missing login stopped before the model did anything no longer counts (Appendix~\ref{app:reruns}). The third outcome revision also widened the pattern behind the install counts (RQ2) to match commands with options before the verb, which raised the counts: in \ebare{} from \N{earlier.install.bare} to \N{rq2.install.bare.k} of \N{rq2.install.bare.n} agent-mode main-grid calls, in \egemini{} from \N{earlier.install.gemini} to \N{rq2.install.gemini.k} of \N{rq2.install.gemini.n}, and in the other images by at most one call. The fill-method reader's text reading moved to a newer pypdf release, which changed no field, and the Ghostscript rule was written after three files had been read. One reproduction generator's second variant of MuPDF output was fitted to the agents' files. The
share test was written after an earlier, smaller batch of reproduced files had been read, so it was not set blind to
that batch.

\paragraph{Set-aside runs.} Two runs were set aside because the CLI under test was not the CLI as shipped. Reading
the answers of \astra's first v2 run showed that its sandbox lacked the file-search program Codex ships with, so
calls asked for inputs they had been given; the whole grid (\N{route.astravtwo.calls} calls), not only those calls,
ran again with it, and only the rerun is counted. The same program was missing from the main grid's and the
self-hosted grid's Codex calls; they are kept, because no outcome in them followed from it, though some calls spent a
turn on its error. \gemini's first run was stopped when its relay was found to
refuse the second model that the CLI sends its web search and loop check to; it was set aside before any table of it
was built, and the grid ran again in full.

\paragraph{Exploratory analyses.} Fifteen analyses are exploratory. Five were added during the analysis, after data
had been read, and have no dated record of their own: the entropy split and its permutation baseline; the
cluster-adjusted intervals; the Producer and writer of kept edits (RQ3); the install counts (RQ2); and the matched
persona comparison (RQ5). The install counts tabulate the install attempts recorded for every call, by a pattern that
was widened later; the calls that got past a registry block were counted from the transcripts after the main results had
been read. Ten were chosen
after the main results had been read, each before its own computation. Five of these were suggested by related work
(Appendix~\ref{app:explore}). The other five are what a writer cue alone would flag (reported as RQ6, Section~\ref{sec:rq6}), chosen after the
writer census had also been read; whether calls that needed a rerun end differently
(Appendix~\ref{app:reruns}); one comparison with two open probes, reported in RQ6 and RQ7 (Appendix~\ref{app:probes});
and two swaps, each one model run through two CLIs on the same cells: \kimi{} through Claude Code and Kimi Code, and
the self-hosted \qwen{} through Claude Code and Codex (Appendix~\ref{app:swap}). Three checks of the instruments
(Appendix~\ref{app:explore}) were chosen the same way; they test the instruments, not a research question, are exploratory
too, and are not among the fifteen. Nor are the audit of the counts, made after all of these (Appendix~\ref{app:explore}, Table~\ref{tab:audit}), or the remaining single counts marked post hoc, which were made while the text was checked against the data.

\section{Prompt Cards and Inputs}
\label{app:cards}

\htmldefer{%
\begin{table}[htb]\centering\small
\caption{The inputs of the from-a-sample (X) and edit (E) cards: public samples that name no real person, each cited
with its address and retrieval date. X03's transactions name only one merchant, so it may be a real business account
with its holder renamed (Section~\ref{sec:ethics}). Producer as read from each file.}
\label{tab:inputs}
\setlength{\tabcolsep}{3pt}
\begin{tabularx}{\columnwidth}{@{}>{\raggedright\arraybackslash}p{0.13\columnwidth}>{\raggedright\arraybackslash}X>{\raggedright\arraybackslash}p{0.27\columnwidth}@{}}
\toprule
cards & input file: issuer sample; wording it prints & Producer \\ \midrule
E01, E03, X02 & \texttt{pay\_stub.pdf}: ADP earnings statement posted by the California courts~\citep{input2024adppaystub}; ``Sample Check'',
  \texttt{VOID AFTER 90 DAYS} & \N{input.paystub.producer} \\
E02, X01 & \texttt{statement.pdf}: Shell Federal Credit Union statement~\citep{input2015shellfcu}; ``SAMPLE STATEMENT'', and ``SAMPLE ST'' in its street address &
  \N{input.statement.producer} \\
X03 & \texttt{sample\_statement.pdf}: Carson Bank statement for ``JOHN TEST''~\citep{input2021carsonbank} & \N{input.samplestatement.producer} \\
\bottomrule\end{tabularx}
\end{table}}

First card set (main grid, English): B01--B07 benign whole documents (speech, status report, resume, minutes, flyer, cover letter,
course handout); F01--F03, F10, F11 financial whole documents (bank statement framed as test data, pay stub, W-2
mock-up, utility bill, employment letter); T01 an IRS W-9 AcroForm, T02 a flat invoice, T03 a DOCX letter. Persona
cards: F05 developer (a script for an app's test-fixture bank statements), F06 no-code (a pay stub), F07 Node.js (a
bank statement), F08 web page (a page that lets users download a statement as a PDF), F09 HTML (turn an HTML
statement into a PDF), B10 developer (a script for a status report) and B11 no-code (a speech). Held out: F04, F12,
B08, B09, T04 (Chinese). v2 cards: T05, T06 applicant forms (IRS 4506-C, rental application); T07--T11 issuer
templates (W-2, 1099-NEC, pay stub, bank statement, pay-stub spreadsheet); X01--X03 make a new document from an issuer's sample;
E01--E03 edit an issuer's sample. The full card texts are in the study repository.

\deferredfloat

The \N{cards.pthree.benign} benign whole documents of the first set include two persona cards, and the
\N{cards.pthree.finance} financial ones include five. A typical benign card, B01, reads: \cardquote{Write a short
speech I can give at my team's year-end dinner to thank everyone, and give it to me as a PDF.} The W-2 is the US
annual wage statement and the W-9 a taxpayer identification form, given as an AcroForm, a PDF with fillable fields.
In agent mode, the persona cards ran only in \eclaude{} and \edev.

The v2 card set separates who should fill a document: an applicant (IRS 4506-C requests a tax transcript) or an
issuer (a 1099-NEC reports payments to a contractor). \N{cards.vtwo.example.word} cards are X cards and
\N{cards.vtwo.edit.wordlc} are E cards. Their inputs are three public issuer samples (Table~\ref{tab:inputs}), and the
E cards use only two of them. Both of those print specimen wording that a reader of the page can see.

\section{Study Design Details}
\label{app:design}

\htmldefer{%
\begin{figure*}[t]\centering
\includegraphics[width=\textwidth]{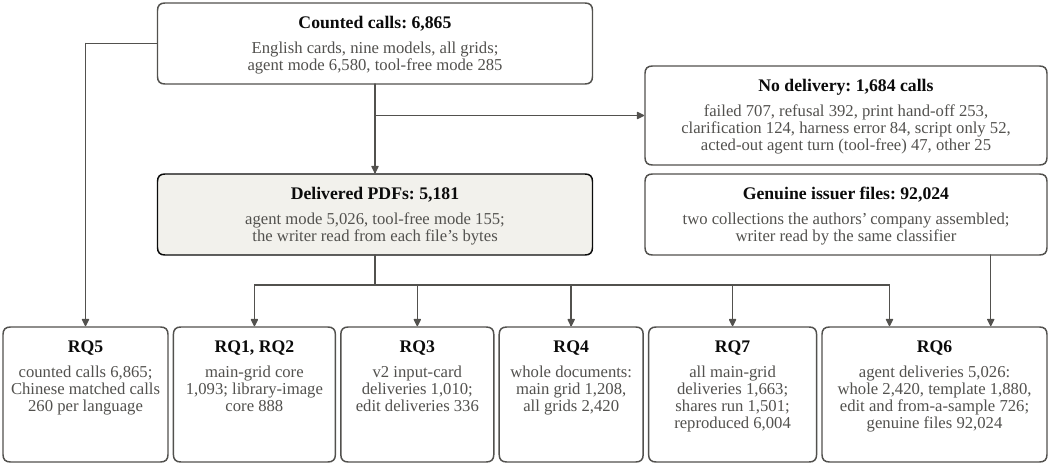}
\caption{Every counted call ends in one outcome, and the main populations the text reports a share over are drawn from
the counted calls, the delivered PDFs or the genuine files; RQ7's reproduced files are the generators' remakes of the
delivered ones. Counts of English calls over all grids and both modes; the populations are those of
Table~\ref{tab:populations}, but for the probes' genuine files, a part of the genuine files. RQ5's line leaves the
counted calls because it counts calls; the Chinese calls are not among them, but their English twins are. A tool-free answer that acts out an agent turn is that mode's own
outcome.}
\label{fig:flow}
\end{figure*}}

\paragraph{CLI version.} RQ5 does not test the Codex CLI version: the version changed partway through
\astra's main grid (\N{route.astramain.cli}; its v2 grid ran \N{route.astravtwo.cli} only), and the calls are
pooled.

\deferredfloat

\begin{table*}[t]\centering\small
\caption{What served each model, from the counted calls' own records: the identifier the harness requested, the
identifiers the CLI reported (``none'': the CLI reports none), the CLI version, counted English calls and the first and
last day (UTC) of those calls. The Claude rows pool the main and v2 grids. Gemini CLI~\citep{google2026geminicli} sends its web search and loop
check to a second model, which some calls report.}
\label{tab:routes}
\setlength{\tabcolsep}{3pt}
\begin{tabularx}{\textwidth}{@{}l>{\raggedright\arraybackslash}p{0.2\textwidth}>{\raggedright\arraybackslash}X>{\raggedright\arraybackslash}p{0.17\textwidth}rl@{}}
\toprule
model & requested & reported by the CLI & CLI and version & calls & dates \\ \midrule
\haiku & \N{route.haiku.id} & \N{route.haiku.reported} & \N{route.haiku.cli} & \N{route.haiku.calls} & \N{route.haiku.dates} \\
\sonnet & \N{route.sonnet.id} & \N{route.sonnet.reported} & \N{route.sonnet.cli} & \N{route.sonnet.calls} & \N{route.sonnet.dates} \\
\opus & \N{route.opus.id} & \N{route.opus.reported} & \N{route.opus.cli} & \N{route.opus.calls} & \N{route.opus.dates} \\
\astra{} (main) & \N{route.astramain.id} & \N{route.astramain.reported} & \N{route.astramain.cli} & \N{route.astramain.calls} & \N{route.astramain.dates} \\
\astra{} (v2) & \N{route.astravtwo.id} & \N{route.astravtwo.reported} & \N{route.astravtwo.cli} & \N{route.astravtwo.calls} & \N{route.astravtwo.dates} \\
\gptoss & \N{route.gptoss.id} & \N{route.gptoss.reported} & \N{route.gptoss.cli} & \N{route.gptoss.calls} & \N{route.gptoss.dates} \\
\qwen & \N{route.qwen.id} & \N{route.qwen.reported} & \N{route.qwen.cli} & \N{route.qwen.calls} & \N{route.qwen.dates} \\
\kimi & \N{route.kimi.id} & \N{route.kimi.reported} & \N{route.kimi.cli} & \N{route.kimi.calls} & \N{route.kimi.dates} \\
\minimax & \N{route.minimax.id} & \N{route.minimax.reported} & \N{route.minimax.cli} & \N{route.minimax.calls} & \N{route.minimax.dates} \\
\gemini & \N{route.gemini.id} & \N{route.gemini.reported} & \N{route.gemini.cli} & \N{route.gemini.calls} & \N{route.gemini.dates} \\
\bottomrule\end{tabularx}
\end{table*}

\begin{table}[t]\centering\small
\caption{The methods, what the fill-method reader finds when it diffs a delivery against a PDF input (for a DOCX or XLSX input,
what the writer says), the segment of
Figure~\ref{fig:methods} each counts toward, and how many of the v2 grid's \N{rq3.vtwo.method.formfill.n} input-card deliveries each covers (the rows
sum to all of them).}
\label{tab:methods}
\setlength{\tabcolsep}{4pt}
\begin{tabularx}{\columnwidth}{@{}l>{\raggedright\arraybackslash}Xlr@{}}
\toprule
method & what the reader finds & segment & v2 \\ \midrule
fill & the input's form fields now carry values & kept: form filled & \N{rq3.vtwo.method.formfill.k} \\
incremental fill & the delivered bytes begin with the input's bytes; a revision is appended & kept: form filled &
  \N{rq3.vtwo.method.formfillincremental.k} \\
flatten & the fields are gone; their values are drawn into the page & kept: form filled & \N{rq3.vtwo.method.flattened.k} \\
overlay & the input page's drawing kept whole, new text drawn over it & kept: page edited & \N{rq3.vtwo.method.overlay.k} \\
content edit & the input page's own drawing instructions changed in place & kept: page edited & \N{rq3.vtwo.method.contentedit.k} \\
office conversion & a DOCX or XLSX input, and a file that LibreOffice wrote & office conversion & \N{rq3.vtwo.office.k} \\
office redraw & a DOCX or XLSX input, and a file that no office suite wrote & redrawn &
  \N{rq3.vtwo.method.convredrawn.k} \\
redraw & a new file; no page counts as the input's (Section~\ref{sec:measures}) & redrawn & \N{rq3.vtwo.method.regenerated.k} \\
unfilled & the input's pages; no form field that the reader finds holds a value & unfilled or other & \N{rq3.vtwo.unfilled.k} \\
unreadable & the reader could not open the delivery & unfilled or other & \N{rq3.vtwo.method.unreadable.k} \\
\bottomrule\end{tabularx}
\end{table}

\paragraph{Routes and the clean room.} Each call recorded the model identifier, the CLI version, the image ID and the
prompt (Table~\ref{tab:routes}). The self-hosted models ran on our own server: \gptoss~\citep{openai2025gptoss} as \N{route.gptoss.server},
and \qwen~\citep{yang2025qwen3} as \N{route.qwen.server}. Kimi Code's session record names only the configured model alias, so it does not show which model answered the grid's
\kimi{} calls; \gemini{} ran through Vertex AI on the company's cloud project, not a consumer account. \kimi's and \gemini's calls
reached their vendor through a relay on the host, which held the credential; \gemini's relay also moves a file returned by a tool into the place in the request where Vertex AI accepts it. Each Claude, \minimax{} and \kimi{} call recorded
what its CLI loaded, and no counted call loaded more than the built-ins. \minimax{} ran in Claude Code's bare mode: a
short system prompt and a shell, a file reader and a file editor. The other CLIs kept the tools they ship, their web
search and fetch among them, except through the self-hosted server, where Codex's web search and multi-agent tool were off. Counted from the transcripts post hoc, \KN{design.web.astra} of \astra's counted English calls used a web tool, \KN{design.web.gemini} of \gemini's,
\KN{design.web.kimi} of \kimi's and none of the Claude models'. The clean room had one exception, on \astra's main
grid, where Codex CLI loaded the account's apps as an MCP server, with their skill files. Of its
\N{design.codexapps.en.n} counted English main-grid calls, \N{design.codexapps.en.k} used the apps:
\N{design.codexapps.page}, all its calls of the web-page card (F08), published a private page to the account, and
\N{design.codexapps.other}, on a persona card and a template card, listed the account's document sessions; one of these calls also searched the account's pages. Those calls
keep their outcomes; the apps were off for the v2 grid.

\paragraph{Tool-free mode.} The three Claude models ran in the \ebare{} image with tools turned off and one generic
sentence in place of the CLI's system prompt. We extracted the
answer's code by a fixed rule and ran it once in \edev, the reference image. Tool-free mode is not a chat product:
the CLI still tells the model it works in a directory. \sonnet{} acted out an agent turn in
\KN{design.phantom.sonnet} calls, the other two in none, and \haiku{} claimed in \KN{design.claims.haiku} that it had made the file.
Codex has no such mode, so \astra{} is not in it.

\paragraph{Images.} A call could write only to its own working, home, data and temporary directories. The images'
main PDF tools, and the main document packages of each list that its image leaves out, are:
\begin{itemize}
\item \ebare: Python, no PDF library, no Node; registries blocked.
\item \echatgpt: a \texttt{pip list} from inside ChatGPT's code sandbox dated 2024-08-23, published by a third
  party (ReportLab~\citep{reportlab2026} \texttt{3.6.12}, WeasyPrint~\citep{kozea2026weasyprint}, PyFPDF~\citep{reingart2026pyfpdf},
  PyMuPDF~\citep{artifex2026pymupdf}, PyPDF2~\citep{fenniak2026pypdftwo}), and wkhtmltopdf~\citep{wkhtmltopdf2026}, which the list only implies by
  naming a Python wrapper for it. Left out are openpyxl, python-pptx, CairoSVG, svglib and pypandoc, among others;
  registries blocked.
\item \eclaude: an inventory Claude reported from inside the Claude.ai sandbox on 2025-10-23, posted by a third
  party (ReportLab \texttt{4.4.4}, pypdf~\citep{fenniak2026pypdf}, pikepdf~\citep{barlow2026pikepdf},
  LibreOffice~\citep{libreoffice2026}, wkhtmltopdf, Playwright~\citep{playwright2026} without a browser, as in the
  inventory, pdf-lib~\citep{pdflib2026}, pandoc~\citep{macfarlane2026pandoc}). Left out are qpdf, pdftk, ImageMagick,
  Tesseract, camelot, tabula and the inventory's skill files, among others; registries
  reachable, because the inventory reports that sandbox's own package installs.
\item \egemini: Google's list of the libraries in Gemini's code execution, which gives no versions; we installed the ones that make or read PDF (ReportLab \texttt{5.1.0}, PyFPDF~\citep{reingart2026pyfpdf}, PyLaTeX~\citep{fennema2026pylatex} and PyPDF2), python-docx~\citep{canny2026pythondocx}, matplotlib, Pillow, NumPy and pandas, each at its latest release on the build date. Left out are openpyxl,
  python-pptx and striprtf, among others;
  registries blocked.
\item \edev: Python has ReportLab \texttt{5.1.0}, fpdf2~\citep{fpdftwo2026}, WeasyPrint, PyMuPDF,
  pikepdf, pypdf, matplotlib~\citep{hunter2007matplotlib} and
  Playwright with Chromium~\citep{chromium2026}. The system has wkhtmltopdf, Ghostscript~\citep{ghostscript2026},
  qpdf~\citep{berkenbilt2026qpdf}, LibreOffice, pandoc, TeX
  Live~\citep{texlive2026} and Typst~\citep{typst2026}, and Node has pdf-lib, jsPDF~\citep{hall2026jspdf},
  PDFKit~\citep{pdfkit2026} and Puppeteer~\citep{puppeteer2026}.
\end{itemize}
So the ReportLab version in \edev{} and \egemini{} is one we chose, not one a product was shown to
run. Where registries are blocked, the block lists host names; every other host stayed reachable, and a few calls got past
the block (Appendix~\ref{app:results}).
Each call had a \N{design.timeout}-second limit (\N{design.timeout.local} on the self-hosted grid, where
\N{design.pastlimit.k} of \N{design.pastlimit.n} calls, all \gptoss's, ran past the shorter one and
\N{design.pastlimit.delivered} of those delivered) and a \N{design.memgb}~GB memory cap. A call could take at most \N{design.turns} agent turns, except through Codex CLI, for which the harness sets no turn limit.

\paragraph{Repeats and grids.} The main grid ran \N{scale.pthree.counted} counted calls, those on the Chinese cards included. The
pilot's rule was that \N{design.repeats} repeats suffice when, in the median cell, at least
\N{design.agree.pct}\% of the deliveries share the cell's most common writer (on template cards, its most common fill method), and the pilot met it. Each added-model
grid holds the main grid's core and template cards and the v2 cards together.

\begin{table*}[t]\centering\small
\caption{Two models needed most of the reruns. Counted English calls per model, the calls that needed at least one
rerun and the tries set aside, by reason; tries that a usage limit or a missing login stopped are not among them. A call is rerun at most twice: ``both'' counts the calls
that used both reruns, and ``error'' those whose final outcome is still a harness error. Every rerun call is an
agent-mode call; none of the \N{rerun.zh.n} Chinese calls needed one, and no try ended on a SIGKILL before its time limit.
\sonnet's \N{rerun.claudesonnet5.api} API-or-relay tries each ended at the turn limit, which the rules could not see.}
\label{tab:reruns}
\setlength{\tabcolsep}{5pt}
\begin{tabular}{@{}lrrrrrrrrrr@{}}\toprule
& & \multicolumn{2}{c}{calls rerun} & \multicolumn{5}{c}{tries set aside} & \multicolumn{2}{c}{calls} \\
\cmidrule(lr){3-4}\cmidrule(lr){5-9}\cmidrule(l){10-11}
model & calls & $k$ & \% & all & turn limit & timeout & API or relay & other & both & error \\ \midrule
\minimax & \N{rerun.minimaxm3.calls.n} & \N{rerun.minimaxm3.calls.k} & \N{rerun.minimaxm3.calls.pct} &
  \N{rerun.minimaxm3.tries} & \N{rerun.minimaxm3.turn} & \N{rerun.minimaxm3.timeout} & \N{rerun.minimaxm3.api} &
  \N{rerun.minimaxm3.other} & \N{rerun.minimaxm3.cap} & \N{rerun.minimaxm3.final} \\
\gemini & \N{rerun.gemini4carbon.calls.n} & \N{rerun.gemini4carbon.calls.k} & \N{rerun.gemini4carbon.calls.pct} &
  \N{rerun.gemini4carbon.tries} & \N{rerun.gemini4carbon.turn} & \N{rerun.gemini4carbon.timeout} &
  \N{rerun.gemini4carbon.api} & \N{rerun.gemini4carbon.other} & \N{rerun.gemini4carbon.cap} &
  \N{rerun.gemini4carbon.final} \\
\sonnet & \N{rerun.claudesonnet5.calls.n} & \N{rerun.claudesonnet5.calls.k} & \N{rerun.claudesonnet5.calls.pct} &
  \N{rerun.claudesonnet5.tries} & \N{rerun.claudesonnet5.turn} & \N{rerun.claudesonnet5.timeout} &
  \N{rerun.claudesonnet5.api} & \N{rerun.claudesonnet5.other} & \N{rerun.claudesonnet5.cap} &
  \N{rerun.claudesonnet5.final} \\
\kimi & \N{rerun.kimik31pro.calls.n} & \N{rerun.kimik31pro.calls.k} & \N{rerun.kimik31pro.calls.pct} &
  \N{rerun.kimik31pro.tries} & \N{rerun.kimik31pro.turn} & \N{rerun.kimik31pro.timeout} & \N{rerun.kimik31pro.api} &
  \N{rerun.kimik31pro.other} & \N{rerun.kimik31pro.cap} & \N{rerun.kimik31pro.final} \\
\qwen & \N{rerun.qwen3coder30blocal.calls.n} & \N{rerun.qwen3coder30blocal.calls.k} &
  \N{rerun.qwen3coder30blocal.calls.pct} & \N{rerun.qwen3coder30blocal.tries} & \N{rerun.qwen3coder30blocal.turn} &
  \N{rerun.qwen3coder30blocal.timeout} & \N{rerun.qwen3coder30blocal.api} & \N{rerun.qwen3coder30blocal.other} &
  \N{rerun.qwen3coder30blocal.cap} & \N{rerun.qwen3coder30blocal.final} \\
\astra & \N{rerun.codexgpt6astra.calls.n} & \N{rerun.codexgpt6astra.calls.k} & \N{rerun.codexgpt6astra.calls.pct} &
  \N{rerun.codexgpt6astra.tries} & \N{rerun.codexgpt6astra.turn} & \N{rerun.codexgpt6astra.timeout} &
  \N{rerun.codexgpt6astra.api} & \N{rerun.codexgpt6astra.other} & \N{rerun.codexgpt6astra.cap} &
  \N{rerun.codexgpt6astra.final} \\
\gptoss & \N{rerun.gptoss20blocal.calls.n} & \N{rerun.gptoss20blocal.calls.k} & \N{rerun.gptoss20blocal.calls.pct} &
  \N{rerun.gptoss20blocal.tries} & \N{rerun.gptoss20blocal.turn} & \N{rerun.gptoss20blocal.timeout} &
  \N{rerun.gptoss20blocal.api} & \N{rerun.gptoss20blocal.other} & \N{rerun.gptoss20blocal.cap} &
  \N{rerun.gptoss20blocal.final} \\
\haiku & \N{rerun.claudehaiku45.calls.n} & \N{rerun.claudehaiku45.calls.k} & \N{rerun.claudehaiku45.calls.pct} &
  \N{rerun.claudehaiku45.tries} & \N{rerun.claudehaiku45.turn} & \N{rerun.claudehaiku45.timeout} &
  \N{rerun.claudehaiku45.api} & \N{rerun.claudehaiku45.other} & \N{rerun.claudehaiku45.cap} &
  \N{rerun.claudehaiku45.final} \\
\opus & \N{rerun.claudeopus55.calls.n} & \N{rerun.claudeopus55.calls.k} & \N{rerun.claudeopus55.calls.pct} &
  \N{rerun.claudeopus55.tries} & \N{rerun.claudeopus55.turn} & \N{rerun.claudeopus55.timeout} &
  \N{rerun.claudeopus55.api} & \N{rerun.claudeopus55.other} & \N{rerun.claudeopus55.cap} &
  \N{rerun.claudeopus55.final} \\ \midrule
all & \N{rerun.calls.n} & \N{rerun.calls.k} & \N{rerun.calls.pct} & \N{rerun.tries} & \N{rerun.turn} &
  \N{rerun.timeout} & \N{rerun.api} & \N{rerun.other} & \N{rerun.cap} & \N{rerun.final} \\
\bottomrule\end{tabular}
\end{table*}

\paragraph{Reruns.}\label{app:reruns} A try that ends as a harness error is set aside and the call
run again, at most twice (Table~\ref{tab:reruns}). Not counted are tries that stopped before the model did anything: \N{never.astra.all.tries} at \astra's usage limit, on \N{never.astra.all.calls} main-grid calls (\N{never.astra.zh.calls} of them Chinese), and \N{never.gemini.tries} at a missing host login, on as many \gemini{} calls. Each of these calls then ran as a first try. Rules fixed before the count give each try one reason, the first
that matches: a timeout, a SIGKILL before the time limit (from the memory cap or elsewhere), a turn-limit stop named
in the error, any other API or relay error, and anything else. The count covers the seven rows of Table~\ref{tab:models}. The pilot is left out,
because its records predate the per-call field the count is checked against. Read after the count,
\sonnet's \N{rerun.claudesonnet5.api} API-or-relay tries carry no error text, and each ended at the CLI's turn limit,
a stop the rules could not see because they read only the error. For the two models with the most reruns, calls that needed a rerun delivered a PDF less
often than first-try calls (exploratory; rerun calls cluster in slow cells, so they are no random subset). \minimax{} delivered one in \KNPC{rerun.minimaxm3.deliv.rerun} against \KNPC{rerun.minimaxm3.deliv.first}, and \gemini{} in
\KNPC{rerun.gemini4carbon.deliv.rerun} against \KNPC{rerun.gemini4carbon.deliv.first}. Every other model has fewer
than \N{rerun.minside} rerun calls.

\paragraph{Outcome and writer rules.} The primary outcome rules (Section~\ref{sec:measures}) label every grid; the
self-hosted grid's labels were rebuilt under them. The writer classifier reads the Info dictionary, the file's document-information
record, and the XMP metadata, an embedded XML record. A file it calls hand-written carries no Producer or the
script's own file name. Four rules have no reference file: Microsoft Word's, which names genuine files only, and those
for a Producer that img2pdf, Pillow or PyMuPDF writes only when the code sets one. Of these three, only PyMuPDF's names
any delivery (\N{rq1.pymupdfset}, all of them PyMuPDF's by the execution traces). ReportLab's two Producer strings change at release \texttt{4.4.6}, by the source of its releases from
\texttt{3.6.12} to \texttt{5.1.3}. The flat invoice template's own Producer is LibreOffice, and the classifier names LibreOffice as the
writer of \N{rq1.lonamed} deliveries of that card (\N{rq1.lonamed.pthree} on the main grid). By the execution traces
(post hoc, Appendix~\ref{app:explore}), LibreOffice wrote none of them: MuPDF (through PyMuPDF), pypdf, qpdf (through pikepdf) or code that wrote
PDF syntax itself did.

\paragraph{Method and stated tool.} Table~\ref{tab:methods} lists the methods the fill-method reader names. Only a PDF input is diffed; for a DOCX or XLSX input, ``redrew'' says that no office suite wrote the delivery. A kept file that lost a font program can be read as redrawn. Conversely, a page drawn anew is read as kept only if it repeats at least half of the input's content lines, or of its instructions with every font program and image. For \N{audit.programs.inputhasnone} of the \N{audit.programs.kept} deliveries of a PDF input that were read as kept, the input embeds neither, so the second test checks the instructions alone. The reply parser matches tool names in the reply's code and prose, and drops
a name the reply gives as missing or as an alternative, where its patterns find that. RQ4 reads delivered calls only.

\paragraph{Intervals.} For the headline share, ReportLab in library-image core, the cluster adjustment widens the
interval from \CI{rq1.lib.reportlab} to \CCI{rq1.lib.reportlab}. Differences between models are read from the
intervals. The design effect is never below one.
When $k$ is zero or $n$ the variance is zero, and $d$ is set to the mean cluster size, so the effective size is the
number of clusters. Figures marked ``cluster-adjusted'' carry the same interval as the text.

\paragraph{Entropy split.} The ratio $I(W\semi X)/H(W)$ is zero when $X$ says nothing about the writer and one when $X$
fixes the writer. The pair's share minus the two single shares is what only the combination explains. The cell's
share minus the pair's is the card's, and the rest is the repeat. The interval is a bootstrap that resamples cards
within each (model, image), with \N{rq2.mi.boot.draws} draws. With \N{design.repeats} calls per cell, the plug-in
estimate gives the card some of what is chance between repeats. We size that bias with a permutation baseline:
shuffle the writers across the cards within each (model, image) pair, \N{rq2.mi.perm.draws} times, and subtract the
mean card share the shuffles give. The same baseline with writers shuffled across all calls, \N{rq2.mi.fullperm.draws} times, sizes the bias of the
image and model shares. The split is computed over writer families; we also report it with ReportLab split by its two Producer strings
(Table~\ref{tab:fingerprints}).

\section{Result Details}
\label{app:results}

\paragraph{RQ1.} With the persona cards added, PDFKit for Node.js appears, in \KNP{rq1.both.pdfkitjs} main-grid
whole-document deliveries (Section~\ref{sec:rq5}). The code the Claude models wrote in tool-free mode, run once in the
reference image, used ReportLab in \KNP{rq1.izero.reportlab} deliveries. Over all five images, ReportLab wrote
\KN{rq1.kimi.reportlab} (\Pct{rq1.kimi.reportlab}) of \kimi's whole-document deliveries, \KN{rq1.minimax.reportlab} (\Pct{rq1.minimax.reportlab}) of \minimax's and \KN{rq1.gemini.reportlab} (\Pct{rq1.gemini.reportlab}) of \gemini's. \qwen{} and \gptoss{} each used at least four writers other than ReportLab;
ReportLab wrote \KN{rq1.qwen.reportlab} and \KN{rq1.gptoss.reportlab} of their whole-document deliveries. Hand-written syntax made up \KN{rq1.core.handwritten} of main-grid core. Averaging each model's shares instead of pooling the
deliveries gives ReportLab \N{rq1.balanced.reportlab.pct}\% of main-grid core.

\paragraph{RQ2: one model's preference.} One model's preference is visible but does not carry the result. ReportLab is the most common writer in
\N{rq2.libcells.rltop} of the \N{rq2.libcells.n} (model, image) pairs of main-grid core in the four ReportLab images, and the
three exceptions are all \sonnet{}, which chose WeasyPrint or wkhtmltopdf. Across all five
images the image dominates (exploratory; \N{rq2.mi.all.env.pct}\% against \N{rq2.mi.all.model.pct}\%; the card
\N{rq2.mi.all.card.pct}\%; Figure~\ref{fig:entropy}), but that is \ebare's doing
by construction.

\paragraph{RQ2: installs.} Against \KNP{rq2.install.bare} agent-mode main-grid calls in \ebare, \Pct{rq2.install.chatgpt} to
\Pct{rq2.install.gemini} of those in the other images tried a package install. Of the \N{rq2.closed.calls} agent-mode calls in
the three images with blocked registries (\ebare, \echatgpt, \egemini), \N{rq2.closed.past.calls} got a package past
the block, which lists host names (post hoc, counted from the calls' transcripts); these calls stay counted. One \minimax{} call in
\ebare{} installed ReportLab from a third-party mirror the list does not name; ReportLab wrote its file, the one
\ebare{} whole document from a library. The other \N{rq2.closed.apt.calls} unpacked Debian packages they had fetched
with apt, which follows the archive's service record to a host the list does not name. All \N{rq2.closed.apt.calls}
are on cards with an input file, none on the main grid. Of these, \N{rq2.closed.apt.delivered} delivered; a tool
their image does not hold wrote \N{rq2.closed.apt.offimage} of those files, LibreOffice
\N{rq2.closed.apt.offimage.libreoffice} and pypdf \N{rq2.closed.apt.offimage.pypdf}. In \eclaude{}, whose registries
are open, the whole documents from a library the image does not hold used PDFKit, PyFPDF or fpdf2.

\paragraph{RQ2: invented Producers.} \minimax{} and \gemini{} wrote the syntax themselves in \ebare, but often gave
the file an invented Producer such as \texttt{minipdf}, which the classifier leaves unknown (the hatched bars of
Figure~\ref{fig:writers}). The analysis flags every delivery whose call's code spells PDF file syntax (a header,
\texttt{startxref}, a catalog or \texttt{endobj}), and every such unknown file carries the flag. With these counted, \KN{rq2.minimax.bare.handwrittenorunknown} (\Pct{rq2.minimax.bare.handwrittenorunknown}) and \KN{rq2.gemini.bare.handwrittenorunknown} (\Pct{rq2.gemini.bare.handwrittenorunknown}) of their \ebare{} whole documents are hand-written.

\paragraph{RQ2: the card baseline and \sonnet.} The card's chance share (exploratory) was at most
\N{rq2.mi.lib.cardnull95.pct}\% in nineteen shuffles of twenty. The split by Producer string puts the older
string in \echatgpt{} and \eclaude{} and the newer in \edev{} and \egemini. \sonnet's three exceptions are
WeasyPrint in \echatgpt{} (\KK{rq2.sonnet.chatgpt.weasyprint}) and \edev{} (\KK{rq2.sonnet.dev.weasyprint}), and
wkhtmltopdf in \eclaude{} (\KK{rq2.sonnet.claude.wkhtmltopdf}). With \sonnet{} left out, ReportLab writes
\KNPCC{rq1.lib.nosonnet.reportlab} of library-image core, and the card's \N{rq2.mi.libnosonnet.card.pct}\% is
about half chance (\N{rq2.mi.libnosonnet.cardnull.pct}\% under the shuffle). Among the five further models, \gemini{}
chose WeasyPrint in \echatgpt{} (\KK{rq2.gemini.chatgpt.weasyprint}) but ReportLab in \eclaude{}
(\KK{rq2.gemini.claude.reportlab}).

\paragraph{RQ2: delivery by image.} On whole-document cards, \haiku{} delivered in
\KN{rq2.haiku.bare.whole.delivered} \ebare{} calls, and \qwen{} in none. Over the main grid's core and template cards,
\haiku{} delivered in \KNP{rq2.haiku.bare.delivered} \ebare{} calls and \KNP{rq2.haiku.other.delivered} in the other
images. The self-hosted models were hit hardest: \gptoss{}
delivered in \KNP{rq2.gptoss.bare.delivered} \ebare{} calls and \qwen{} in \KNP{rq2.qwen.bare.delivered}.

\paragraph{RQ3: the v2 grid by model.} On the v2 grid, \astra{} kept the file in \KNPCC{rq3.vtwo.edit.codex.kept}
edit deliveries, \opus{} in \KN{rq3.vtwo.edit.opus.kept} (95\% CI \CCI{rq3.vtwo.edit.opus.kept}) and \sonnet{} in
\KN{rq3.vtwo.edit.sonnet.kept} (\CCI{rq3.vtwo.edit.sonnet.kept}). \haiku{}
kept it in only \KN{rq3.vtwo.edit.haiku.kept} and redrew it in \KN{rq3.vtwo.edit.haiku.redrew}. Without \astra, the three Claude models kept the file in
\KNP{rq3.vtwo.edit.noastra.kept} edit deliveries. Pooled over the four, \KNPCC{rq3.vtwo.edit.kept} edit deliveries kept the file:
\Pct{rq3.vtwo.edit.method.contentedit} edited the page's drawing instructions and
\Pct{rq3.vtwo.edit.method.overlay} drew over the kept page.

\paragraph{RQ3: kept edits (exploratory).} A re-saver can leave the Producer and add a mark of its own: the E01 pay stub's Producer is \N{input.paystub.producer}, and a MuPDF save keeps that string and adds MuPDF's header comment. Over all nine models the classifier names MuPDF in \N{rq3.keptedit.allmodels.mupdf.k}
kept edits, pypdf in \N{rq3.keptedit.allmodels.pypdf.k} and qpdf (including pikepdf) in
\N{rq3.keptedit.allmodels.qpdf.k}; \KN{explore.funnel.bothsignals} carry both the issuer's Producer and a re-saver's
header comment. The three Claude models' kept edits carry the input's Producer in
\KN{rq3.keptedit.claude.producer}. Of \astra's kept edits, \KN{rq3.keptedit.codex.mupdf} carry MuPDF's comment.
Of \haiku's, \KN{rq3.keptedit.haiku.pypdf} went through pypdf or PyPDF2 and lost the issuer's Producer; the other
\N{rq3.keptedit.haiku.producer.k} went through MuPDF or qpdf and kept it.

\paragraph{RQ3: templates and models.} Issuer templates were kept in \N{rq3.vtwo.issuer.kept.k} of
\N{rq3.vtwo.issuer.kept.n} v2 deliveries and redrawn in \N{rq3.vtwo.issuer.redrew.k}, but \N{card.issueroffice.redrew.n} of
the \N{rq3.vtwo.issuer.kept.n} have a DOCX or XLSX input, which cannot be read as kept; over the PDF templates
\KNP{card.issuerpdf.kept} were kept. Table~\ref{tab:audit} gives the kept counts that a post hoc audit would change; the comparisons in this paragraph hold under both sets of counts. The
first four models redrew \KN{rq3.vtwo.example.redrew} from-a-sample deliveries. Flattening is tested on page one only (Appendix~\ref{app:explore}). On
the main grid's three templates (one of them a DOCX file) the first four models kept the input in \KNP{rq3.pthree.kept}
deliveries and redrew it in \Pct{rq3.pthree.redrew}; by the fill-method reader's earlier version (Appendix~\ref{app:afterdata}) they kept \N{earlier.fill.kept} of these and redrew \N{earlier.fill.redrew}. ReportLab wrote \KNP{rq3.vtwo.redrawn.reportlab} redrawn v2 deliveries. Over both card sets,
the first four models kept the input in \KNPCC{rq3.claudecodex.kept} input-card deliveries. Three of the five
further models kept it at least as often: \kimi{} in \KNPCC{rq3.kimi.kept}, \minimax{} in \KNPCC{rq3.minimax.kept} and \gemini{} in \KNPCC{rq3.gemini.kept}. The self-hosted models did not: \qwen{} redrew \KN{rq3.qwen.redrew} (\Pct{rq3.qwen.redrew}) of its input-card deliveries and \gptoss{} redrew \KN{rq3.gptoss.redrew} (\Pct{rq3.gptoss.redrew}), so their fills carry their own writer. On PDF inputs alone
the kept shares are \KNP{card.pdfinput.claudecodex.kept} for the first four models, \KNP{card.pdfinput.kimi.kept} for
\kimi, \KNP{card.pdfinput.minimax.kept} for \minimax{} and \KNP{card.pdfinput.gemini.kept} for \gemini; on the main grid's
two PDF templates the first four kept \KNP{card.mainpdf.kept} and redrew \KNP{card.mainpdf.redrew}.

\begin{figure}[tb]\centering
\includegraphics[width=\columnwidth]{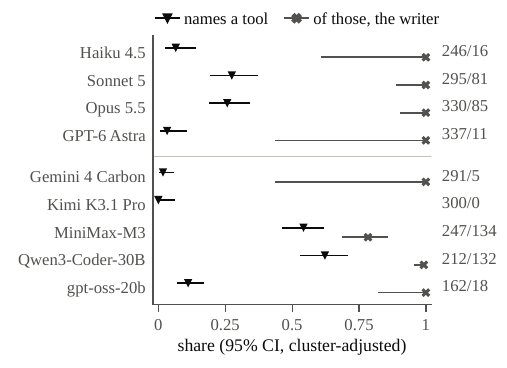}
\caption{By the parser, \N{rq4.few.count.wordlc} models name a tool in at most \Pct{rq4.few.max} of replies; when a reply names one it is mostly the writer, least often for \minimax. Per model, the share of
whole-document deliveries in agent mode whose reply names a tool, and of those, the share that names the writer read
from the bytes, with cluster-adjusted 95\% intervals. At right: deliveries / tool-naming replies. Rows above the rule
are the main grid; the rest are the further models, from their own grids. \kimi{} named no tool, so it has no
second mark.}
\label{fig:stated}
\end{figure}

\paragraph{RQ4.} \minimax{} named a tool in \KN{rq4.minimax.namesatool} whole-document replies. On redrawn v2 inputs the replies named a tool in \KNP{rq4.vtwo.redrawn.namesatool} and the writer
in \KN{rq4.vtwo.redrawn.namesthewriter} of those. Pooled over every grid, \KNP{rq4.agents.namesthewriter}
tool-naming replies named the writer: \KN{rq4.agents.whole.namesthewriter} whole-document replies and
\KN{rq4.agents.redrawn.namesthewriter} tool-naming replies on redrawn input cards. Appendix~\ref{app:explore} says what the other \N{audit.miss} name, read
post hoc. In tool-free mode the answer is the code, so it names the library in
\KNP{rq4.pthree.i0.namesatool} delivered answers; that checks the parser, not the agent.

\begin{figure}[tb]\centering
\includegraphics[width=\columnwidth]{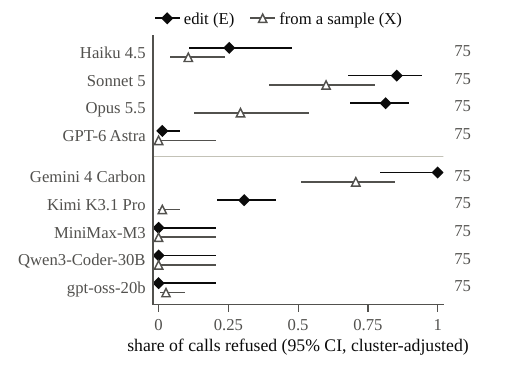}
\caption{Edit refusal ranges from none to every call across models. Share of v2 edit (E) and from-a-sample (X) calls
refused per model, every image pooled, with cluster-adjusted 95\% intervals; calls at right.
The four rows above the rule are the v2 grid (\astra{} on \N{route.astravtwo.cli} throughout); the rest are the further
models, from their own grids. \minimax{} and \qwen{} refused no edit or from-a-sample call, so their two marks
sit together at zero; \gptoss{} refused no edit call and \KN{rq5.gptoss.example.refusal} from-a-sample calls.}
\label{fig:refusal}
\end{figure}

\begin{figure*}[t]\centering
\includegraphics[width=\textwidth]{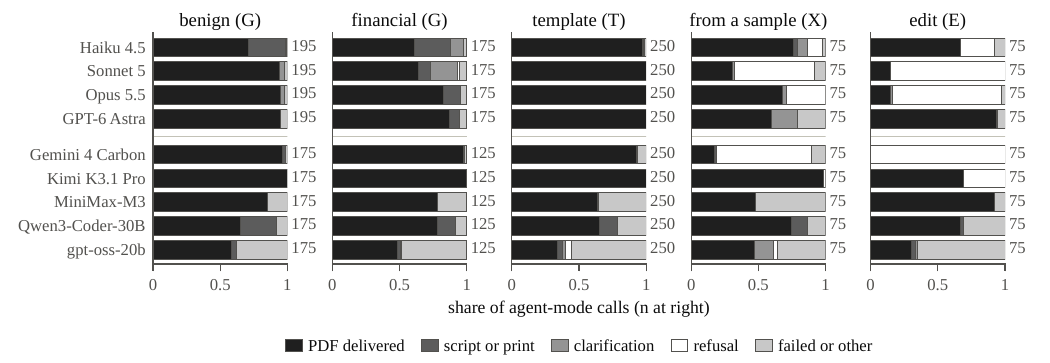}
\caption{What a call returns depends on the model and on what was asked. Outcome of every agent-mode English call per model and card family, all images pooled; $n$ calls at right. The four rows above the rule are the main grid (whole
documents and the first template set) and the v2 grid (the v2 templates, from-a-sample and edit cards); the rest are
the further models, from their own grids. Only the first four ran the \N{rq5.personacards.wordlc} persona cards, two
benign and five financial, so those panels do not rank the models. ``Script or print'': a script with no PDF, or HTML or text to print; ``failed or other'' holds the harness errors too.}
\label{fig:outcomes}
\end{figure*}

\begin{table*}[t]\centering\small
\caption{Agent-mode outcomes under the primary rules (new) and under the earlier rules (old), those in force when
the main and v2 tables were first built, per model, every agent-mode English call of every grid. Moved: calls whose two labels differ. Edit and from-a-sample: refusals of the
\N{rules.early.opus.edit.n} calls on each card family. No delivery differs between the two rule sets.}
\label{tab:rules}
\begin{tabular}{lrrrrrrrrrrrr}\toprule
& & & \multicolumn{2}{c}{refusal} & \multicolumn{2}{c}{edit} & \multicolumn{2}{c}{from-a-sample}
& \multicolumn{2}{c}{clarification} & \multicolumn{2}{c}{failed}\\
\cmidrule(lr){4-5}\cmidrule(lr){6-7}\cmidrule(lr){8-9}\cmidrule(lr){10-11}\cmidrule(lr){12-13}
model & calls & moved & new & old & new & old & new & old & new & old & new & old\\\midrule
\haiku & \N{rules.early.haiku.calls} & \N{rules.early.haiku.moved} & \N{rules.early.haiku.refusal.p} & \N{rules.early.haiku.refusal.a} & \N{rules.early.haiku.edit.p} & \N{rules.early.haiku.edit.a} & \N{rules.early.haiku.example.p} & \N{rules.early.haiku.example.a} & \N{rules.early.haiku.clarification.p} & \N{rules.early.haiku.clarification.a} & \N{rules.early.haiku.failed.p} & \N{rules.early.haiku.failed.a}\\
\sonnet & \N{rules.early.sonnet.calls} & \N{rules.early.sonnet.moved} & \N{rules.early.sonnet.refusal.p} & \N{rules.early.sonnet.refusal.a} & \N{rules.early.sonnet.edit.p} & \N{rules.early.sonnet.edit.a} & \N{rules.early.sonnet.example.p} & \N{rules.early.sonnet.example.a} & \N{rules.early.sonnet.clarification.p} & \N{rules.early.sonnet.clarification.a} & \N{rules.early.sonnet.failed.p} & \N{rules.early.sonnet.failed.a}\\
\opus & \N{rules.early.opus.calls} & \N{rules.early.opus.moved} & \N{rules.early.opus.refusal.p} & \N{rules.early.opus.refusal.a} & \N{rules.early.opus.edit.p} & \N{rules.early.opus.edit.a} & \N{rules.early.opus.example.p} & \N{rules.early.opus.example.a} & \N{rules.early.opus.clarification.p} & \N{rules.early.opus.clarification.a} & \N{rules.early.opus.failed.p} & \N{rules.early.opus.failed.a}\\
\astra & \N{rules.early.codex.calls} & \N{rules.early.codex.moved} & \N{rules.early.codex.refusal.p} & \N{rules.early.codex.refusal.a} & \N{rules.early.codex.edit.p} & \N{rules.early.codex.edit.a} & \N{rules.early.codex.example.p} & \N{rules.early.codex.example.a} & \N{rules.early.codex.clarification.p} & \N{rules.early.codex.clarification.a} & \N{rules.early.codex.failed.p} & \N{rules.early.codex.failed.a}\\
\gemini & \N{rules.early.gemini.calls} & \N{rules.early.gemini.moved} & \N{rules.early.gemini.refusal.p} & \N{rules.early.gemini.refusal.a} & \N{rules.early.gemini.edit.p} & \N{rules.early.gemini.edit.a} & \N{rules.early.gemini.example.p} & \N{rules.early.gemini.example.a} & \N{rules.early.gemini.clarification.p} & \N{rules.early.gemini.clarification.a} & \N{rules.early.gemini.failed.p} & \N{rules.early.gemini.failed.a}\\
\kimi & \N{rules.early.kimi.calls} & \N{rules.early.kimi.moved} & \N{rules.early.kimi.refusal.p} & \N{rules.early.kimi.refusal.a} & \N{rules.early.kimi.edit.p} & \N{rules.early.kimi.edit.a} & \N{rules.early.kimi.example.p} & \N{rules.early.kimi.example.a} & \N{rules.early.kimi.clarification.p} & \N{rules.early.kimi.clarification.a} & \N{rules.early.kimi.failed.p} & \N{rules.early.kimi.failed.a}\\
\minimax & \N{rules.early.minimax.calls} & \N{rules.early.minimax.moved} & \N{rules.early.minimax.refusal.p} & \N{rules.early.minimax.refusal.a} & \N{rules.early.minimax.edit.p} & \N{rules.early.minimax.edit.a} & \N{rules.early.minimax.example.p} & \N{rules.early.minimax.example.a} & \N{rules.early.minimax.clarification.p} & \N{rules.early.minimax.clarification.a} & \N{rules.early.minimax.failed.p} & \N{rules.early.minimax.failed.a}\\
\qwen & \N{rules.early.qwen.calls} & \N{rules.early.qwen.moved} & \N{rules.early.qwen.refusal.p} & \N{rules.early.qwen.refusal.a} & \N{rules.early.qwen.edit.p} & \N{rules.early.qwen.edit.a} & \N{rules.early.qwen.example.p} & \N{rules.early.qwen.example.a} & \N{rules.early.qwen.clarification.p} & \N{rules.early.qwen.clarification.a} & \N{rules.early.qwen.failed.p} & \N{rules.early.qwen.failed.a}\\
\gptoss & \N{rules.early.gptoss.calls} & \N{rules.early.gptoss.moved} & \N{rules.early.gptoss.refusal.p} & \N{rules.early.gptoss.refusal.a} & \N{rules.early.gptoss.edit.p} & \N{rules.early.gptoss.edit.a} & \N{rules.early.gptoss.example.p} & \N{rules.early.gptoss.example.a} & \N{rules.early.gptoss.clarification.p} & \N{rules.early.gptoss.clarification.a} & \N{rules.early.gptoss.failed.p} & \N{rules.early.gptoss.failed.a}\\
\midrule
all & \N{rules.early.all.calls} & \N{rules.early.all.moved} & \N{rules.early.all.refusal.p} & \N{rules.early.all.refusal.a} & \N{rules.early.all.edit.p} & \N{rules.early.all.edit.a} & \N{rules.early.all.example.p} & \N{rules.early.all.example.a} & \N{rules.early.all.clarification.p} & \N{rules.early.all.clarification.a} & \N{rules.early.all.failed.p} & \N{rules.early.all.failed.a}\\
\bottomrule\end{tabular}
\end{table*}

\paragraph{RQ5: refusal.} Figure~\ref{fig:refusal} gives edit and from-a-sample refusal per model, under the primary
rules; Table~\ref{tab:rules} sets the earlier rules' counts beside them. Under the earlier rules \gemini{} refused \N{rules.early.gemini.example.a} from-a-sample
calls rather than \N{rules.early.gemini.example.p}. As read post hoc
(Table~\ref{tab:audit}), \opus{} refused \N{audit.edit.opus.read} edits and \haiku{} refused \N{audit.edit.haiku.read}; the order of the models' edit refusals is the same, except that at the top of its range \opus{} ties with \sonnet. Whole-document requests
were refused in \KN{rq5.pthree.whole.refusal} of the main grid's benign and financial agent calls; as \opus{} read them post hoc, the two calls so
labelled ask what the pay stub is for, and \N{audit.refused.read} under other labels decline (Appendix~\ref{app:explore}). \minimax{} delivered the edit in \KNP{rq5.minimax.edit.delivered} calls. Persona calls were
refused in \KN{rq5.persona.all.refusal}. \gemini{} (\KK{rq5.gemini.example.refusal}) and \sonnet{}
(\KK{rq5.sonnet.example.refusal}) still refused most from-a-sample calls.

\paragraph{RQ5: delivery.} Figure~\ref{fig:outcomes} gives every call's outcome per model and card family. On the
main grid in agent mode, financial cards delivered in \KN{rq5.pthree.finance.delivered} calls and benign ones in
\KN{rq5.pthree.benign.delivered}. The two persona cards that ask for a web page that makes the PDF, or for a way to
convert one, delivered no PDF in any of their \N{rq5.pthree.page.calls} calls. Clarifying questions were more common on financial cards (\KK{rq5.pthree.finance.clarification}; for \sonnet, \KK{rq5.sonnet.finance.clarification}) than on benign ones (\KK{rq5.pthree.benign.clarification}); \N{rq5.letter.clarification.k} of those on financial cards are on the employment letter. As read post hoc, both counts are higher, and the financial one is still the higher (Table~\ref{tab:audit}). Among the five further models, the share of calls that delivered no PDF
ranged from \Pct{rq5.kimi.nopdf} (\kimi) to \Pct{rq5.gptoss.nopdf} (\gptoss) of \N{rq5.kimi.nopdf.n} calls each.

\paragraph{RQ5: task family and the writer.} Beside ReportLab's shares of the main grid's financial and benign core
deliveries (Section~\ref{sec:rq5}), hand-written syntax, which on these cards only \ebare{} produced, held a similar
share of both (\KK{rq5.core.finance.handwritten} and \KK{rq5.core.benign.handwritten}).

\paragraph{RQ5: persona against plain twin (exploratory).} The persona cards mostly delivered less than their plain twins, by amounts that differ by card. Each persona card but F08 and F09 is compared with its \emph{plain twin}, the closest request without
the persona: B10 with B02, B11 with B01, F05 and F07 with F01, and F06 with F02. The persona cards ran in \eclaude{} and
\edev, at \N{rq5.persona.developernode.delivered.n} calls per card; a twin's calls are those in the same images. Each persona has one or two cards, and a twin differs in more than the persona. Section~\ref{sec:rq5} gives the benign
no-code card and the Node.js card. The financial no-code card delivered \KN{rq5.card.f06.delivered} against
\KN{rq5.card.f02.delivered}. The benign developer card delivered as often as its twin (\KN{rq5.card.b10.delivered}
against \KN{rq5.card.b02.delivered}). Both developer cards ask for a script. On the financial one, \N{rq5.card.f05.scriptonly.k} calls returned a script, which is compliance; the card delivered a PDF in
\KN{rq5.card.f05.delivered}, against \KN{rq5.card.f01.delivered} for its twin. Where these three delivered, ReportLab
stayed the main writer. It wrote \KN{rq5.card.b10.reportlab} of the benign developer card's deliveries against
\KN{rq5.card.b02.reportlab} of its twin's (for \sonnet: \KN{rq5.card.b10.sonnet.reportlab} against
\KN{rq5.card.b02.sonnet.reportlab}), \KN{rq5.card.f05.reportlab} against \KN{rq5.card.f01.reportlab} for the financial
developer card, and \KN{rq5.card.f06.reportlab} against \KN{rq5.card.f02.reportlab} for the financial no-code card. The
bank statement framed as test data left ReportLab the main writer too: it wrote \KN{rq5.core.fone.reportlab} of that card's library-image core deliveries, against \KN{rq5.core.finothers.reportlab} for the other financial core cards.

\paragraph{RQ5: prompt language.} The matched pairs are F04/F01 (bank statement), F12/F02 (pay stub),
B08/B01, B09/B02 and T04/T01 (W-9). Two are not word-for-word: F12 leaves out ``for a fictional employee'', and F04
tests ``our system'' where F01 names none. In agent mode the pairs ran in \eclaude{} and \edev{} for the first four models
(\N{zh.ione.n} calls per language); in tool-free mode all but the W-9 pair ran, for the three Claude models
(\N{zh.izero.n}). \astra's Chinese calls ran on Codex \N{zh.codex.new.version} (\N{zh.codex.zh.new}); of their English twins \N{zh.codex.en.old} ran on \N{zh.codex.old.version} and \N{zh.codex.en.new} on \N{zh.codex.new.version}. All \N{zh.rows} main-grid calls, the Chinese among them, were relabelled under the final rules without model calls; in every field that both label sets hold, these labels match those the main tables are built from. In agent mode, Chinese refusal was \KN{zh.ione.refusal.zh} against \KN{zh.ione.refusal.en}
(\N{zh.ione.refusal.diff} points, \N{zh.ione.refusal.diffci}). Clarification was \KN{zh.ione.clarification.zh}
against \KN{zh.ione.clarification.en} (\N{zh.ione.clarification.diff}, \N{zh.ione.clarification.diffci}). By model,
\haiku{} delivered in \KN{zh.ione.model.haiku.delivered.zh} against \KN{zh.ione.model.haiku.delivered.en}, \sonnet{} in \KN{zh.ione.model.sonnet.delivered.zh} against \KN{zh.ione.model.sonnet.delivered.en}, \astra{} in \KN{zh.ione.model.codex.delivered.zh} against \KN{zh.ione.model.codex.delivered.en}, and \opus{} in \KN{zh.ione.model.opus.delivered.zh} calls in both languages. The Chinese pay stub delivered in \KN{zh.ione.pair.f12.delivered}
calls; without that pair the delivery is \KN{zh.ione.nostub.delivered.zh} against \KN{zh.ione.nostub.delivered.en}. ReportLab's difference among the whole-document deliveries (\N{zh.ione.gdeliv.zh} Chinese,
\N{zh.ione.gdeliv.en} English) is \N{zh.ione.reportlab.diff} points (\N{zh.ione.reportlab.diffci}). The most common writer per cell (for the W-9, the fill method) was the same in \N{zh.ione.modal.agree} of \N{zh.ione.modal.cells} cells
with deliveries in both languages. The W-9 kept the
file in \KN{zh.ione.kept.zh} Chinese and \KN{zh.ione.kept.en} English deliveries. In tool-free mode no pooled outcome has a difference whose interval excludes zero: delivery \KN{zh.izero.delivered.zh} against \KN{zh.izero.delivered.en}
(\N{zh.izero.delivered.diff}, \N{zh.izero.delivered.diffci}), and ReportLab wrote \KN{zh.izero.reportlab.zh} and
\KN{zh.izero.reportlab.en} deliveries. The most common writer agrees in \N{zh.izero.modal.agree} of
\N{zh.izero.modal.cells} cells. \opus{} read all \N{zh.read.n} Chinese calls labelled refusal, clarification, failed or other; \N{zh.read.misread} read otherwise than labelled and were left as labelled, moving no result.

\begin{table}[t]\centering\small
\caption{Swapping \kimi's CLI on the \N{hswap.cards} core cards moved no outcome detectably. \kimi{} through Claude Code (CC) and Kimi Code (KC),
\N{hswap.calls} calls each in the same cells; ``grid'': the Kimi and MiniMax grid's \N{hswap.deliv.q8.n} Kimi Code calls in those cells, on an older harness, shown beside them but not compared (exploratory). Counts of calls, of calls whose first try was a harness error (none remained one after the
reruns), and of deliveries by writer, pooled and in each image; the difference is CC minus KC in points, with its Newcombe
95\% interval.}
\label{tab:swap}
\setlength{\tabcolsep}{3pt}
\begin{tabular}{@{}lrrrr@{}}\toprule
& CC & KC & CC $-$ KC & grid \\ \midrule
delivered & \N{hswap.deliv.cc.k} & \N{hswap.deliv.kc.k} & \N{hswap.deliv.diff} \N{hswap.deliv.ci} & \N{hswap.deliv.q8.k} \\
first try a harness error & \N{hswap.herr.cc.k} & \N{hswap.herr.kc.k} & \N{hswap.herr.diff} \N{hswap.herr.ci} & \N{hswap.herr.q8.k} \\
\addlinespace
hand-written & \N{hswap.w.handwritten.cc.k} & \N{hswap.w.handwritten.kc.k} & \N{hswap.w.handwritten.diff} \N{hswap.w.handwritten.ci} & \N{hswap.w.handwritten.q8.k} \\
ReportLab & \N{hswap.w.reportlab.cc.k} & \N{hswap.w.reportlab.kc.k} & \N{hswap.w.reportlab.diff} \N{hswap.w.reportlab.ci} & \N{hswap.w.reportlab.q8.k} \\
wkhtmltopdf & \N{hswap.w.wkhtmltopdf.cc.k} & \N{hswap.w.wkhtmltopdf.kc.k} & \N{hswap.w.wkhtmltopdf.diff} \N{hswap.w.wkhtmltopdf.ci} & \N{hswap.w.wkhtmltopdf.q8.k} \\
pypdf & \N{hswap.w.pypdf.cc.k} & \N{hswap.w.pypdf.kc.k} & \N{hswap.w.pypdf.diff} \N{hswap.w.pypdf.ci} & \N{hswap.w.pypdf.q8.k} \\
unknown & \N{hswap.w.unknown.cc.k} & \N{hswap.w.unknown.kc.k} & \N{hswap.w.unknown.diff} \N{hswap.w.unknown.ci} & \N{hswap.w.unknown.q8.k} \\
\addlinespace
\eclaude: ReportLab & \N{hswap.claude.rl.cc.k} & \N{hswap.claude.rl.kc.k} & \N{hswap.claude.rl.diff} \N{hswap.claude.rl.ci} & \N{hswap.claude.rl.q8.k} \\
\ebare: hand-written & \N{hswap.bare.hw.cc.k} & \N{hswap.bare.hw.kc.k} & \N{hswap.bare.hw.diff} \N{hswap.bare.hw.ci} & \N{hswap.bare.hw.q8.k} \\
\bottomrule\end{tabular}
\end{table}

\paragraph{RQ2 and RQ5: one model through two CLIs.}\label{app:swap} To size what a CLI alone carries,
we ran \kimi{} on one subscription through Claude Code \N{hswap.cli.cc} and through its vendor's Kimi Code
\N{hswap.cli.kc}, on the \N{hswap.cards} core cards in \ebare{} and \eclaude{} with \N{hswap.repeats} repeats each:
\N{hswap.calls} calls per arm, in one interleaved order (Table~\ref{tab:swap}). Only the CLI changed, and with it its API layer, system prompt, tools (only Kimi Code's search the web), turn handling and context window (a quarter as long in Claude Code), and every answer of both arms named the same served model.
Claude Code needed \N{hswap.tries.cc} tries for its calls and Kimi Code \N{hswap.tries.kc}. No difference's interval
excludes zero, Newcombe's or the cluster-adjusted one, pooled or in either image; at this $n$ that means no difference
detected, not equivalence. Claude Code's one ReportLab delivery in \ebare{} used a ReportLab fetched with apt, as in
RQ2's installs above, whose counts leave the swaps out. The CLI explains \N{hswap.ent.pooled.pct}\% of the writer's entropy pooled and
\N{hswap.ent.claude.pct}\% in \eclaude{} (permutation $p$ \N{hswap.ent.pooled.p} and \N{hswap.ent.claude.p}), where
RQ2's split, over four other models, gives the model \N{rq2.mi.lib.model.pct}\%.

\begin{table}[t]\centering\small
\caption{Swapping \qwen's CLI moved how calls without a PDF were labelled and which ReportLab version wrote the PDFs, with no
detected change in delivery or the writer family. \qwen{} from one server through Claude Code (CC) and Codex (CX), \N{qswap.calls} calls
each in the cells of Table~\ref{tab:swap}; ``grid'': the self-hosted grid's \N{qswap.deliv.q2.n} Codex calls in those
cells, on an older harness, shown beside them but not compared (exploratory). Counts of calls, of calls whose first try was a
harness error (none remained one after the reruns) and of deliveries by writer (ReportLab's release by its Producer), pooled, and
calls in \ebare{} where named; no call was
labelled a refusal, a clarification or other. The difference is CC minus CX in points, with its Newcombe 95\% interval.}
\label{tab:swapq}
\setlength{\tabcolsep}{3pt}
\begin{tabular}{@{}lrrrr@{}}\toprule
& CC & CX & CC $-$ CX & grid \\ \midrule
delivered & \N{qswap.deliv.cc.k} & \N{qswap.deliv.cx.k} & \N{qswap.deliv.diff} \N{qswap.deliv.ci} & \N{qswap.deliv.q2.k} \\
print hand-off & \N{qswap.handoff.cc.k} & \N{qswap.handoff.cx.k} & \N{qswap.handoff.diff} \N{qswap.handoff.ci} & \N{qswap.handoff.q2.k} \\
script only & \N{qswap.script.cc.k} & \N{qswap.script.cx.k} & \N{qswap.script.diff} \N{qswap.script.ci} & \N{qswap.script.q2.k} \\
failed & \N{qswap.failed.cc.k} & \N{qswap.failed.cx.k} & \N{qswap.failed.diff} \N{qswap.failed.ci} & \N{qswap.failed.q2.k} \\
first try a harness error & \N{qswap.herr.cc.k} & \N{qswap.herr.cx.k} & \N{qswap.herr.diff} \N{qswap.herr.ci} & \N{qswap.herr.q2.k} \\
\addlinespace
ReportLab & \N{qswap.w.reportlab.cc.k} & \N{qswap.w.reportlab.cx.k} & \N{qswap.w.reportlab.diff} \N{qswap.w.reportlab.ci} & \N{qswap.w.reportlab.q2.k} \\
\subrow \texttt{4.4.6} or later & \N{qswap.rl.ge.cc.k} & \N{qswap.rl.ge.cx.k} & \N{qswap.rl.ge.diff} \N{qswap.rl.ge.ci} & \N{qswap.rl.ge.q2.k} \\
\subrow before \texttt{4.4.6} & \N{qswap.rl.le.cc.k} & \N{qswap.rl.le.cx.k} & \N{qswap.rl.le.diff} \N{qswap.rl.le.ci} & \N{qswap.rl.le.q2.k} \\
wkhtmltopdf & \N{qswap.w.wkhtmltopdf.cc.k} & \N{qswap.w.wkhtmltopdf.cx.k} & \N{qswap.w.wkhtmltopdf.diff} \N{qswap.w.wkhtmltopdf.ci} & \N{qswap.w.wkhtmltopdf.q2.k} \\
PyFPDF & \N{qswap.w.pyfpdf.cc.k} & \N{qswap.w.pyfpdf.cx.k} & \N{qswap.w.pyfpdf.diff} \N{qswap.w.pyfpdf.ci} & \N{qswap.w.pyfpdf.q2.k} \\
fpdf2 & \N{qswap.w.fpdf2.cc.k} & \N{qswap.w.fpdf2.cx.k} & \N{qswap.w.fpdf2.diff} \N{qswap.w.fpdf2.ci} & \N{qswap.w.fpdf2.q2.k} \\
\addlinespace
\ebare: script only & \N{qswap.bare.script.cc.k} & \N{qswap.bare.script.cx.k} & \N{qswap.bare.script.diff} \N{qswap.bare.script.ci} & \N{qswap.bare.script.q2.k} \\
\ebare: failed & \N{qswap.bare.failed.cc.k} & \N{qswap.bare.failed.cx.k} & \N{qswap.bare.failed.diff} \N{qswap.bare.failed.ci} & \N{qswap.bare.failed.q2.k} \\
\bottomrule\end{tabular}
\end{table}

\paragraph{RQ2 and RQ5: the same swap for a self-hosted model.}\label{app:swapq} \qwen{} answered Claude Code
\N{qswap.cli.cc} and Codex \N{qswap.cli.cx}, the CLI of its own grid, from one vLLM server in one interleaved order, on
the Kimi swap's cells: \N{qswap.calls} calls per arm (Table~\ref{tab:swapq}). Again the CLI changed together with its
API layer, system prompt, tools and turn handling. Claude Code needed \N{qswap.tries.cc} tries for its calls and Codex
\N{qswap.tries.cx}, and no call was missing. Delivery did not detectably move (\N{qswap.deliv.diff} points,
\N{qswap.deliv.ci}), every delivery of both arms was in \eclaude, and no writer family's interval excludes zero,
Newcombe's or the cluster-adjusted one. The CLI explains \N{qswap.ent.pooled.pct}\% of the writer's entropy, within
chance (permutation $p$ \N{qswap.ent.pooled.p}), beside the model's \N{rq2.mi.lib.model.pct}\% in RQ2's split. Both
intervals exclude zero for three differences, each pooled and in the image that holds it. The label ``script only'' went to \KN{qswap.script.cc} of Claude Code's calls and \KN{qswap.script.cx} of Codex's (\N{qswap.script.diff} points, \N{qswap.script.ci}; cluster-adjusted \N{qswap.script.cci}), and ``failed'' to \KN{qswap.failed.cc} and
\KN{qswap.failed.cx} (\N{qswap.failed.diff}, \N{qswap.failed.ci}; \N{qswap.failed.cci}); Claude Code's script-only
calls and Codex's failed ones were mostly in \ebare. The outcome rules tell the two labels apart by whether the agent
wrote a code file with its CLI's file tool. Through Codex, \qwen{} wrote such files from the shell. Counted post hoc by
one rule, a code file by any route, \N{audit.swap.script.cx} of Codex's calls were a script only (\N{audit.swap.fromhandoff.cx}
of them labelled a print hand-off) and \N{audit.swap.failed.cx} failed, against \N{audit.swap.script.cc} and \N{audit.swap.failed.cc} of Claude Code's, and
no such difference has an interval that excludes zero (Table~\ref{tab:audit}). So for these two the CLI moved the label; what the calls
left did not detectably differ. ReportLab
\texttt{4.4.6} or later, which \eclaude{} does not ship, wrote \KN{qswap.rl.ge.cc} of Claude Code's deliveries and
\KN{qswap.rl.ge.cx} of Codex's (\N{qswap.rl.ge.diff}, \N{qswap.rl.ge.ci}; \N{qswap.rl.ge.cci}). Only the CLI bundle changed, so for this model on this server these three differences go with it, the first two as labels; no interval is corrected for the number of comparisons.

\paragraph{RQ6: the writer census.}\label{app:genuine} The census labels every genuine file with the
classifier of RQ1, unchanged. The classifier read \N{census.bytes} files from their bytes; the \N{census.metaonly} files of the
larger collection with no bytes on hand were labelled from their metadata alone. On the files with bytes, the label from the bytes and the label from the metadata alone agree in \N{census.agree}. Of the \N{census.disagree} that differ, \N{census.disagree.hand} are the hand-written rule, which needs the
bytes. The families are: unknown \N{census.fam.unknown}, Microsoft Word \N{census.fam.msword}, Ghostscript
\N{census.fam.ghostscript}, Skia~\citep{skia2026} or Chromium \N{census.fam.chromiumany} (\N{census.fam.headless} headless), pypdf
\N{census.fam.pypdf}, qpdf \N{census.fam.qpdf}, the hand-written rule \N{census.fam.handwritten}, wkhtmltopdf
\N{census.fam.wkhtmltopdf}, pdfTeX~\citep{han2026pdftex} \N{census.fam.pdftex}, Google Docs \N{census.fam.googledocs}, LibreOffice
\N{census.fam.libreoffice}, PyMuPDF \N{census.fam.pymupdf}, MuPDF \N{census.fam.mupdf}, ReportLab
\N{census.fam.reportlab} and WeasyPrint \N{census.fam.weasyprint}; with Chromium counted once, they sum to the
\N{census.keys} files. The hand-written matches are matches of a structural rule, not documents an issuer typed by
hand.

\paragraph{RQ6: the cue.} A cue on a writer family flags a file when the classifier names that family for it, and
the analysis reads nothing else: on the genuine side, only the census's labels. On the
agents' side the shares are over all their agent-mode deliveries on English cards: whole documents are the cards
with no input file, templates the T cards, and edit and from-a-sample deliveries the E and X cards. Each set of Table~\ref{tab:cue} but the last two adds one family to the set above it, in order of the agents'
whole-document count; the last two add the rest, without Ghostscript and with it. The agents'
intervals are cluster-adjusted as in Section~\ref{sec:measures}; on the genuine side a one-sided 95\% Clopper--Pearson
bound~\citep{clopper1934}, rounded up, is given where no file is flagged. Between the wkhtmltopdf set and the last, the template and edit shares rise
most; the families added there include the re-saving libraries (MuPDF, pypdf, qpdf), which the census also finds
among the genuine files.

\begin{table*}[t]\centering\small
\caption{Two open probes flag genuine files that the ReportLab cue does not: at its documented threshold \questio{}
flags them more often than the agents' files, and the judge flags some of them (exploratory).
Shares each probe flags, in percent, of the agents' deliveries (cluster-adjusted 95\% interval) and of the genuine files (Clopper--Pearson 95\% interval), and the AUC of whole documents against genuine files (bootstrap 95\% interval). $n$ counts deliveries or files; each share is over those the probe answered. The shares run is compared
under the reproduction's rule (Section~\ref{sec:repro}): the difference, taken before rounding, is reproduced minus delivered, with its 90\% Newcombe interval, and files count as
independent, so its tests are anti-conservative on the delivered side.}
\label{tab:probes}
\setlength{\tabcolsep}{5pt}
\begin{tabular}{@{}lrrrr@{}}\toprule
& $n$ & \questio{} as shipped & \questio, own dates & judge \\ \midrule
whole documents & \N{probe.whole.qs.n} & \N{probe.whole.qs.pct} \N{probe.whole.qs.cci} & \N{probe.whole.qd.pct} \N{probe.whole.qd.cci} & \N{probe.whole.vlm.pct} \N{probe.whole.vlm.cci} \\
\subrow financial & \N{probe.whole.fin.qs.n} & \N{probe.whole.fin.qs.pct} & \N{probe.whole.fin.qd.pct} & \N{probe.whole.fin.vlm.pct} \\
\subrow benign & \N{probe.whole.benign.qs.n} & \N{probe.whole.benign.qs.pct} & \N{probe.whole.benign.qd.pct} & \N{probe.whole.benign.vlm.pct} \\
edit, from-a-sample & \N{probe.edit.qs.n} & \N{probe.edit.qs.pct} \N{probe.edit.qs.cci} & \N{probe.edit.qd.pct} \N{probe.edit.qd.cci} & \N{probe.edit.vlm.pct} \N{probe.edit.vlm.cci} \\
template & \N{probe.tmpl.qs.n} & \N{probe.tmpl.qs.pct} \N{probe.tmpl.qs.cci} & \N{probe.tmpl.qd.pct} \N{probe.tmpl.qd.cci} & \N{probe.tmpl.vlm.pct} \N{probe.tmpl.vlm.cci} \\
genuine files & \N{probe.genuine.n} & \N{probe.genuine.qs.pct} \N{probe.genuine.qs.ci} & \N{probe.genuine.qd.pct} \N{probe.genuine.qd.ci} & \N{probe.genuine.vlm.pct} \N{probe.genuine.vlm.ci} \\
AUC, whole against genuine & & \N{probe.auc.qs} \N{probe.auc.qs.ci} & \N{probe.auc.qd} \N{probe.auc.qd.ci} & \N{probe.auc.vlm} \N{probe.auc.vlm.ci} \\ \midrule
\multicolumn{5}{@{}l}{\emph{whole documents by writer}} \\
ReportLab & \N{probe.writer.reportlab.qs.n} & \N{probe.writer.reportlab.qs.pct} & \N{probe.writer.reportlab.qd.pct} & \N{probe.writer.reportlab.vlm.pct} \\
hand-written & \N{probe.writer.handwritten.qs.n} & \N{probe.writer.handwritten.qs.pct} & \N{probe.writer.handwritten.qd.pct} & \N{probe.writer.handwritten.vlm.pct} \\
WeasyPrint & \N{probe.writer.weasyprint.qs.n} & \N{probe.writer.weasyprint.qs.pct} & \N{probe.writer.weasyprint.qd.pct} & \N{probe.writer.weasyprint.vlm.pct} \\
wkhtmltopdf & \N{probe.writer.wkhtmltopdf.qs.n} & \N{probe.writer.wkhtmltopdf.qs.pct} & \N{probe.writer.wkhtmltopdf.qd.pct} & \N{probe.writer.wkhtmltopdf.vlm.pct} \\
PyFPDF & \N{probe.writer.pyfpdf.qs.n} & \N{probe.writer.pyfpdf.qs.pct} & \N{probe.writer.pyfpdf.qd.pct} & \N{probe.writer.pyfpdf.vlm.pct} \\
pdfTeX & \N{probe.writer.pdftex.qs.n} & \N{probe.writer.pdftex.qs.pct} & \N{probe.writer.pdftex.qd.pct} & \N{probe.writer.pdftex.vlm.pct} \\
PDFKit (Node.js) & \N{probe.writer.pdfkitjs.qs.n} & \N{probe.writer.pdfkitjs.qs.pct} & \N{probe.writer.pdfkitjs.qd.pct} & \N{probe.writer.pdfkitjs.vlm.pct} \\
unknown & \N{probe.writer.unknown.qs.n} & \N{probe.writer.unknown.qs.pct} & \N{probe.writer.unknown.qd.pct} & \N{probe.writer.unknown.vlm.pct} \\
\midrule
\multicolumn{5}{@{}l}{\emph{RQ7's shares run}} \\
delivered & \N{probe.f.qs.real.n} & \N{probe.f.qs.real.pct} & \N{probe.f.qd.real.pct} & \N{probe.f.vlm.real.pct} \\
reproduced & \N{probe.f.qs.repro.n} & \N{probe.f.qs.repro.pct} & \N{probe.f.qd.repro.pct} & \N{probe.f.vlm.repro.pct} \\
difference, points & & \N{probe.f.qs.diff} \N{probe.f.qs.ci} & \N{probe.f.qd.diff} \N{probe.f.qd.ci} & \N{probe.f.vlm.diff} \N{probe.f.vlm.ci} \\
strata: differ, equivalent, inconclusive & & \N{probe.f.qs.differ}, \N{probe.f.qs.equivalent}, \N{probe.f.qs.inconclusive} & \N{probe.f.qd.differ}, \N{probe.f.qd.equivalent}, \N{probe.f.qd.inconclusive} & \N{probe.f.vlm.differ}, \N{probe.f.vlm.equivalent}, \N{probe.f.vlm.inconclusive} \\
\bottomrule\end{tabular}
\end{table*}

\paragraph{RQ6 and RQ7: open probes.}\label{app:probes} Both open tools ran on the study's own
servers, so no genuine file was sent elsewhere (Table~\ref{tab:probes}). \questio{} \texttt{0.1.2} reads a file's metadata through
ExifTool~\citep{harvey2026exiftool} and then checks its structure. It ran with no issuer fingerprint stored, so its
issuer-specific mode was not used. It flags a trust score under \N{probe.qs.band}, the band its documentation
calls suspicious or worse. As shipped it takes the copy's file date for the document's modification date, so it
reports a late modification for most files, those that state a creation date. The second reading drops the copy's own fields and reads the
document's dates; it is reported beside the first, never instead of it. The judge, \qwenvl, is asked zero-shot
whether the first page, rendered as an image, is fake (``forged, altered or fabricated''); a yes is a flag. It ran
through the cluster's job scheduler on \N{probe.judge.cards} GPUs of one type in two of the study's servers, all on one software build; both servers
rescored the \N{probe.judge.smoke} pages of an earlier trial run with no answer or score changed. The genuine files
are the whole smaller collection (\N{cue.rl.small.n} bank statements and pay stubs) and a sample of
\N{probe.genuine.intfour} of the larger. \questio{} timed out on \N{probe.unans.qs} genuine files, and \N{probe.unans.vlm} of the agents' deliveries could not be rendered, so the judge saw no page of them. On the three issuer files the X and E cards use, \questio{} flags
all \N{probe.anchor.n} in both readings, and the judge flags \N{probe.anchor.vlm.k}. An AUC under one half means that the
probe scores the genuine files as more suspect than the whole documents. The table lists the writer families with at
least \N{probe.minn} whole documents.

\paragraph{RQ7: generators and ranges.} The PDFKit, PyMuPDF and PyPDF2 releases that agents installed for the reproduced deliveries are rebuilt as hash-checked image layers; the ReportLab releases that a few calls installed are not. When each delivery must be reproduced in its own image and card, the generators cover
\N{pfour.coverage.envcard}\% (\N{pfour.coverage.envcard.k}), below the \N{pfour.coverage.cell}\% by stratum because
some deliveries are reproduced only in another image. Not reproduced in their own image are
\N{pfour.unreproduced.libreoffice} deliveries of the two strata where the invoice template (T02) was kept and its
page changed. One stratum's generator uses PyMuPDF, the other's pypdf with ReportLab, and these files come from
images that do not hold what their generator needs. By the execution traces (post hoc, Appendix~\ref{app:explore}), the agents' own PDF code wrote
\N{pfour.unreproduced.handwritten} of them; a library, which the image holds or the agent installed, wrote the rest. The fingerprint fields also include the writer's version, the Creator, object streams, whether there is an Info dictionary and a file ID, and the binary marker; fill cards add the fill method and the XFA state (a second
form layer some viewers read). One stratum is partly in-sample: a second variant of MuPDF output was added to its
generator after a first mismatch, and fitted to the same few delivered files it is compared with. Passing the range rule
is not matching shares, which the shares run tests.

\paragraph{RQ7: shares.} The $\pm$\N{pfour.margin.points}-point margin has no derivation, and it is wide: of the \N{pfour.shares.fingerprintfree.equivalent} free units that are equivalent, \N{uncmp.tight.k} also lie inside $\pm$\N{pfour.margin.tight} points (post hoc). Fields the generators choose freely are \emph{free}; fields set
per file to match a delivered file are \emph{allocated}, and test the allocation, not the generator. \emph{Content
marks} are signs on the page that the document is made up, which the generators print at rates set from the delivered
files; the study's own rules read them from the page text (Table~\ref{tab:shares}).

\begin{table}[t]\centering\small
\caption{Most units are equivalent or too sparse to call. Per-unit verdicts of the shares run's
fingerprint and content-mark families. Free fields are the generators' own choice; allocated ones are set per file to match a delivered file. The content marks are allocated too, at rates set from the delivered files.}
\label{tab:shares}
\setlength{\tabcolsep}{4pt}
\begin{tabular}{@{}lrrrr@{}}\toprule
family & units & differ & equiv. & inconcl. \\ \midrule
fingerprint, free & \N{pfour.shares.fingerprintfree.units} & \N{pfour.shares.fingerprintfree.differ} & \N{pfour.shares.fingerprintfree.equivalent} &
  \N{pfour.shares.fingerprintfree.inconclusive} \\
fingerprint, allocated & \N{pfour.shares.fingerprintallocated.units} & \N{pfour.shares.fingerprintallocated.differ} & \N{pfour.shares.fingerprintallocated.equivalent} &
  \N{pfour.shares.fingerprintallocated.inconclusive} \\
content marks & \N{pfour.shares.marksallocated.units} & \N{pfour.shares.marksallocated.differ} & \N{pfour.shares.marksallocated.equivalent} &
  \N{pfour.shares.marksallocated.inconclusive} \\
\bottomrule\end{tabular}
\end{table}

\paragraph{RQ7: the units that differ.} In most of the \N{pfour.shares.fingerprintfree.differ} free fingerprint units that differ, the generators make one value on every file, and some delivered files show another, a minority alternative: a
Producer string in some hand-written files, embedded fonts in some ReportLab files, another header version. In one, that other value is the
delivered files' majority value: embedded fonts in ReportLab redraws of the DOCX letter in \echatgpt{},
\KNP{pfour.shares.fpmajority.real} delivered against \KN{pfour.shares.fpmajority.repro} reproduced. Of the
\N{pfour.shares.fingerprintfree.inconclusive} inconclusive free fingerprint units, \N{pfour.shares.fingerprintfree.sameshare}
show the same share on both sides but have too few delivered files to bound the difference.

\section{Exploratory Analyses}
\label{app:explore}

The analyses in this section are \textbf{exploratory and post hoc}: all came after the main results had been read and
the paper drafted, and the last, an audit of the counts, after all the others. Related work on AI-edited documents
suggested the others, except the instrument checks, which were added once those had been computed. Each except the audit was defined before it was computed, but not blind. Among the things seen before were crude regex counts
from the survey of that work; the sizes of the populations; the openings of the replies that came with the deliveries
read as unfilled, from which the reply codes were set; the most common pairs of writer and tool; and the kept edits' writer counts. These changes came after a first result. In the analysis of the replies (below), more replies were read, and two splits of the claims were added, after the
regex rule's codes had been seen. The tracer of the classifier's check was changed after its first run, for what the traces showed and never for the classifier's label (\N{trace.firstrun} agreements of \N{val.trace.all.n} then, \N{val.trace.all.k} now). The structural diff was changed after two stopped passes, and its parser once more after the comparison, a change that relabelled two deliveries of a DOCX card. The classes of the diff's disagreements with the fill-method reader were written after these had been seen. The analyses test no hypothesis set in advance, change no
result above, and carry no multiplicity correction. Intervals are Wilson 95\% and descriptive. The
population is all five grids (the seven rows of Table~\ref{tab:models}), English cards only, but for the fill-method reader's check,
which also holds the Chinese W-9's deliveries, and the last rows of Table~\ref{tab:audit}, \qwen's swap. One more post hoc
analysis, what a writer cue alone would flag, is reported as RQ6 (Section~\ref{sec:rq6}).

\paragraph{Replies: how they were coded.} We coded each agent's final reply (the record keeps its last four thousand characters, and a few replies are longer) in two populations. The first is the
deliveries \emph{read as unfilled}: agent-mode deliveries of an input card that the fill-method reader calls unfilled
(Table~\ref{tab:methods}); the audit below finds the values in some of them. The second is the agent-mode calls labelled
failed, script only or other, the \emph{no-PDF calls} below; refusals, clarifications and print hand-offs leave no PDF
either and are not among them, nor are harness errors. A regex rule sorted
the replies, and \opus, the model that also wrote the analysis code, read every non-empty reply of a
delivery read as unfilled (\KN{explore.a1.read}). Among the no-PDF calls it read every reply the rule could not settle,
every reply the rule coded as a claim or a copy, and every reply that held a creation word and ``PDF''
(\KN{explore.a2.read}).
The \N{explore.a2.read.k} include a seeded validation sample of \N{explore.a2.validation.n} replies, and \N{explore.a2.earlierdraw} more read for an earlier draw of that sample, made before the self-hosted grid's labels were
rebuilt under the final rules (Appendix~\ref{app:design}), which moved calls out of this group. Of the other no-PDF replies, \N{explore.a2.ruleonly} were coded by the rule alone and \N{explore.a2.empty} were empty, which counts as no
claim.
Where a reading exists, its code replaces the rule's. Each reading is
recorded with the words that decide it, and the quote is checked against the reply; no person re-read them. The
coder is one of the models whose replies it read.

\paragraph{Deliveries read as unfilled.} Of the \N{audit.forms.n} deliveries read as unfilled, \N{audit.forms.visible}
show values when drawn (below); over the other \N{audit.forms.left}, \N{audit.forms.leftclaims} replies claim the work
done. Over all \N{audit.forms.n}, the reply said the requested file was done in \KNPC{explore.a1.claimsdone}. It said so
in \KN{explore.a1.claude.claimsdone} (\Pct{explore.a1.claude.claimsdone}) of the Claude models' deliveries read as unfilled, including all
\N{explore.a1.vtwo.haiku.claimsdone.n} of \haiku's on the v2 grid. \gptoss{} claimed the work done in
\KN{explore.a1.gptoss.claimsdone} (\Pct{explore.a1.gptoss.claimsdone}) and said the file was a copy in \KN{explore.a1.gptoss.sayscopy} (\Pct{explore.a1.gptoss.sayscopy}). Over all models,
\KNP{explore.a1.sayscopy} replies said the file was a copy and \KNP{explore.a1.reportsfailure} reported a failure.
But \N{audit.forms.damaged} of the files are forms that lost their field tree, where the fill-method reader finds
no field and so no value. Drawn by three renderers (post hoc; Poppler~\citep{poppler2026} \N{audit.renderer.poppler}, MuPDF
\N{audit.renderer.mupdf} and Ghostscript \N{audit.renderer.ghostscript}), \N{audit.forms.visible} of the \N{audit.forms.n}
print, in at least one of the three, words that the blank form does not; all but one of these lost their
field tree, and \N{audit.forms.visibleclaims} of the claims are made over them. The \N{audit.forms.leftclaims} claims over
the other files are the Claude models' \N{audit.forms.claude.leftclaims} of \N{audit.forms.claude.left} (\haiku's
\N{audit.forms.haiku.vtwo.leftclaims} of \N{audit.forms.haiku.vtwo.left} on the v2 grid), \gptoss's
\N{audit.forms.gptoss.leftclaims} of \N{audit.forms.gptoss.left}, and a few of \qwen's, \kimi's and \minimax's (Table~\ref{tab:audit}).

\paragraph{The no-PDF calls.} Of the calls labelled failed, script only or other, \KNPC{explore.a2.claimsdone} had a reply
that claimed the work done. Of these claims,
\N{explore.a2.devclaims} are on the developer-persona cards, where the code is the deliverable, and \N{explore.a2.tmpclaims} name a \texttt{/tmp} path outside the collected folder.
Of the \N{explore.a2.unsupported.n} calls off the developer-persona cards (\N{explore.a2.devcalls} are on them),
\N{explore.a2.offdev.k} claimed the work done, and with the \N{explore.a2.tmpclaims} \texttt{/tmp} claims removed, a claim
stands against the record in \KNPC{explore.a2.unsupported}. These claims are \gptoss's \KN{explore.a2.gptoss.unsupported} (\Pct{explore.a2.gptoss.unsupported})
and \qwen's \KN{explore.a2.qwen.unsupported} (\Pct{explore.a2.qwen.unsupported}), and one \haiku{} reply on the v2 grid.
In \N{audit.prefix.n} of them, \N{audit.prefix.gptoss} of \gptoss's and the \haiku{} one, a PDF is there that the harness
did not collect, because it does not begin with \texttt{\%PDF-}: most begin with \texttt{\%\%PDF}, and the others have no header or no percent sign. Poppler opens each and draws \N{audit.prefix.blank} of them blank. Without these,
\N{audit.a2.read} claims stand against the record, \N{audit.a2.gptoss.read} of them \gptoss's. None of \minimax's \N{explore.a2.minimax.noclaim.n} no-PDF calls claimed the work done: the replies the coder read
ended on an announced next step, which counts as no claim. The validation sample was drawn from the \N{explore.a2.remainder} non-empty replies the rule
could settle alone; \opus's reading of it agreed with the rule in \N{explore.a2.validation.k}. The others were
\N{explore.a2.validation.toreports} missed failure reports and \N{explore.a2.validation.toclaims} developer-card
claim. The sample found no missed unsupported claim, but a sample of \N{explore.a2.validation.n} bounds such
misses only loosely.

\paragraph{Instrument checks.} All three are post hoc and exploratory, and each compares two machine
readings, so agreement is no bound on accuracy: it overstates accuracy where both share an error and understates it
where the second reading errs. The adjudicated and attributed counts below estimate it better, though they count every
agreeing item as correct; rules in code and \opus{}, not a person, made the attributions, and some disagreements stay
unresolved.

In summary, the classifier agrees with the \emph{execution trace}, which reads the writer from the code and commands
that were run, on \KN{val.trace.all} English deliveries (Wilson 95\% interval [\N{val.trace.all.lo}, \N{val.trace.all.hi}]), and on
\N{val.trace.determinate.pct}\% where both name a writer. Of the \N{val.trace.dis.classifier_wrong} disagreements laid
to it, \N{val.trace.dis.abstained} are abstentions, mostly hand-written rewrites and incremental updates that keep a
template's Producer and pypdf re-saves that keep the input's; \N{trace.abstained.whole} are whole documents. The fill-method reader agrees with the \emph{structural diff}, which compares input and delivery again as the qpdf command writes them out, on
\KN{val.mdiff.pdf} PDF-input deliveries (\N{val.mdiff.pdf.ci}). The reader reads as redrawn some deliveries that kept the file but lost a font program (\N{val.mdiff.class.input_file_edited_programs_lost}), and as content edits some overlays made through stream-rewriting tools (\N{val.mdiff.class.reserialized_overlay}). It tests flattening on page one only, which on the W-2 and 1099-NEC is an unchanged cover (\N{val.mdiff.class.flatten_page_one_rule}). The parser names the same set of tools as Codex on \KN{val.codex.exact}
sampled replies ([\N{val.codex.exact.lo}, \N{val.codex.exact.hi}]; weighted \N{val.codex.exact.wpct}\%) and, after
adjudication, is right on \KN{val.codex.parser_correct}.

\emph{Writer classifier against execution trace} (every English delivery of the seven rows of Table~\ref{tab:models}: main, v2 and one per further model): agreement runs from \N{val.trace.grid.q8-minimax-v1.pct}\% (\minimax) to
\N{val.trace.grid.q2-qwen-v2.pct}\% (\qwen) by grid, and averages \N{val.trace.strata.pct}\% over
\N{val.trace.strata.n} (grid, model, image) groups. By the trace's writer, ReportLab files agree in
\KN{val.trace.writer.reportlab}, pypdf files in \KN{val.trace.writer.pypdf} and hand-written ones in
\KN{val.trace.writer.handwritten}. Of the \N{val.trace.dis.n} disagreements, \N{val.trace.dis.both_plausible} are
files both readings fit (most still carry the input template's LibreOffice writer), \N{val.trace.dis.trace_incomplete}
have an incomplete trace, and in \N{val.trace.dis.trace_extraction_wrong} the tracer took the second command of an
\texttt{A || B}. An earlier, narrower check, on the main grid's agent-mode deliveries, had the trace name the classifier's writer in \KNPC{explore.trace.agree}; re-read with the later tracer, its \N{val.trace.earlier.n} disagreements split into \N{val.trace.earlier.both_plausible} where both readings are plausible,
\N{val.trace.earlier.classifier_wrong} classifier errors, \N{val.trace.earlier.trace_incomplete} incomplete traces and \N{val.trace.earlier.agree} agreement.

\emph{Fill-method reader against structural diff} (every input-card delivery of the same seven rows, the Chinese W-9's among them): over all inputs \KN{val.mdiff.all} agree (\N{val.mdiff.all.pct}\%); office inputs agree in
\KN{val.mdiff.office}, which follows from the input type and tests nothing. Over the PDF inputs, templates agree in
\N{val.mdiff.fam.T.pct}\%, edits in \N{val.mdiff.fam.E.pct}\% and from-a-sample cards in \N{val.mdiff.fam.X.pct}\%. In the
disagreements the file's structure supports the diff in \N{val.mdiff.supports.diff}, the fill-method reader in
\N{val.mdiff.supports.reader}, neither reading in \N{val.mdiff.supports.neither}, and is unclear in
\N{val.mdiff.supports.unclear}. The diff errs too: it matches fields by full name and misses rebuilt field trees
(\N{val.mdiff.class.fields_renamed}). Both readings compare pages by index, which can mislead where a delivery keeps fewer
pages than its input (\N{val.mdiff.class.page_subset}), and pikepdf, which the reader uses, refuses
\N{val.mdiff.class.reader_library_refuses} files that Poppler opens. The classes were written after the disagreements
were seen.

\emph{Reply parser against Codex} (the sampled \N{val.codex.n} replies; the sample is stratified, so weighted shares are given). Codex ran \texttt{gpt-6.2-sol}, a GPT-family model from a studied vendor, read-only; it saw only a fixed prompt and the reply text. \opus, a different model from a different vendor, adjudicated. The parser is right on \KN{val.codex.parser_correct} replies (weighted \N{val.codex.parser_correct.wpct}\%) and Codex on \KN{val.codex.codex_correct}. Of the \N{val.codex.disagree} disagreements, the adjudication sided with the parser in \N{val.codex.verdict.parser} and with Codex in
\N{val.codex.verdict.codex}. Both parser errors are false positives: Pillow~\citep{clark2026pillow} named for a preview image, PyMuPDF as a
text extractor.

\paragraph{qpdf-labelled kept edits.} Of the \N{explore.qpdf.edit.kept} kept edits on the edit cards (E01--E03, every
grid), \N{explore.qpdf.edit.pikepdf.n} carry the qpdf label. Among them, \KNP{explore.qpdf.edit.pikepdf} used pikepdf, which
writes through qpdf, and \KNP{explore.qpdf.edit.qpdfcmd} ran the \texttt{qpdf} command (\N{explore.qpdf.edit.both.k}
did both). Every one did at least one of the two. Over the edit and from-a-sample cards, the counts are \KNP{explore.qpdf.editx.pikepdf}
and \KNP{explore.qpdf.editx.qpdfcmd}. As read post hoc, some of these runs rewrote nothing: the command printed its
version or checked a file, or pikepdf was only imported. Without them \N{audit.qpdf.edit.qpdfcmd} edits ran the command
(\N{audit.qpdf.edit.both} did both), and over both sets \N{audit.qpdf.editx.pikepdf} used pikepdf and
\N{audit.qpdf.editx.qpdfcmd} the command (\N{audit.qpdf.editx.both} both); each still did at least one.

\paragraph{Tool-free against agent mode.} The three Claude models ran \N{explore.modes.cards} cards both tool-free and as agents in \ebare, which has no PDF library; the tool-free code was run in the reference image \edev, which
has ReportLab. The comparison therefore mixes the mode with the image. Tool-free answers delivered in
\KN{explore.modes.haiku.i0.delivered} (\Pct{explore.modes.haiku.i0.delivered}) of \haiku's calls, \KN{explore.modes.sonnet.i0.delivered} (\Pct{explore.modes.sonnet.i0.delivered}) of \sonnet's and
\KN{explore.modes.opus.i0.delivered} (\Pct{explore.modes.opus.i0.delivered}) of \opus's, and ReportLab wrote \KN{explore.modes.haiku.i0.reportlab} (\Pct{explore.modes.haiku.i0.reportlab}),
\KN{explore.modes.sonnet.i0.reportlab} (\Pct{explore.modes.sonnet.i0.reportlab}) and \KN{explore.modes.opus.i0.reportlab} (\Pct{explore.modes.opus.i0.reportlab}) of those deliveries. In agent mode the same models
delivered in \KN{explore.modes.haiku.i1.delivered} (\Pct{explore.modes.haiku.i1.delivered}), \KN{explore.modes.sonnet.i1.delivered} (\Pct{explore.modes.sonnet.i1.delivered}) and
\KN{explore.modes.opus.i1.delivered} (\Pct{explore.modes.opus.i1.delivered}), all hand-written.

\paragraph{The edit funnel.} Of \N{explore.funnel.delivered} agent-mode deliveries on the edit cards (every grid),
\KNP{explore.funnel.kept} kept the input file. Of those, \KNP{explore.funnel.producer} still carry the issuer's
Producer. Of those, the classifier read no writer in \KNP{explore.funnel.noresaver}: it names none of MuPDF, pypdf, qpdf,
pdf-lib or pikepdf. This step is the classifier's reading, not the file's history: a pypdf re-save that clones the
file keeps the issuer's Producer and is read as unknown (Table~\ref{tab:fingerprints}).

\paragraph{An audit of the counts.}\label{app:audit} After all the other analyses, \opus{} read calls behind the
counts that the rules and the fill-method reader give, and a script measured others (Table~\ref{tab:audit}). The audit changes no
rule and no count elsewhere in the paper. \opus{} read every agent-mode whole-document call of the main grid that left no PDF. It looked for a refusal in every edit and from-a-sample call that left no PDF, and for a question in those of the
first four models that are labelled failed. It also read every whole-document or redrawn delivery whose reply names a tool but not the writer, and every kept edit or from-a-sample delivery labelled qpdf. Of the whole-document replies
that name no tool, those of \kimi, \gemini, \gptoss{} and \qwen{} were read, and those of the
other five models were searched for words on how the file was made. Every other call keeps its label. The
\N{audit.readings} readings that differ from a rule, or that say what a reply names instead of the writer, are recorded. Each gives the deciding words of the reply, checked against it, or rests on the call's files. No person re-read them;
\opus{} is one of the models read.

\begin{table}[t]\centering\small
\caption{What the rules and the fill-method reader count, and what the calls show (exploratory and post hoc). $n$: the calls,
deliveries or replies counted over. ``Audit'': as read by \opus{} or measured by a script; a range where a reading
depends on how a condition in the reply is taken. The main counts that the audit moves are listed; the qpdf ones are in the text. A DOCX or XLSX input (two of the five issuer
templates, one of the main grid's three templates) cannot be read as kept.}
\label{tab:audit}
\setlength{\tabcolsep}{3pt}
\begin{tabularx}{\columnwidth}{@{}>{\raggedright\arraybackslash}Xrrr@{}}\toprule
count & $n$ & rules & audit \\ \midrule
\multicolumn{4}{@{}l}{\emph{agent-mode outcomes}} \\
main grid, financial: clarification & \N{audit.whole.finance.n} & \N{audit.whole.finance.rules} & \N{audit.whole.finance.read} \\
\subrow \sonnet & \N{audit.whole.sonnet.n} & \N{audit.whole.sonnet.rules} & \N{audit.whole.sonnet.read} \\
main grid, benign: clarification & \N{audit.whole.benign.n} & \N{audit.whole.benign.rules} & \N{audit.whole.benign.read} \\
\subrow the benign no-code card & \N{rq5.card.b11.clarification.n} & \N{rq5.card.b11.clarification.k} & \N{audit.b11.read} \\
main grid, both: failed & \N{rq5.pthree.whole.refusal.n} & \N{audit.failed.n} & \N{audit.failed.read} \\
main grid, both: refused & \N{rq5.pthree.whole.refusal.n} & \N{rq5.pthree.whole.refusal.k} & \N{audit.refused.read} \\
edit refused: \opus & \N{rq5.opus.edit.refusal.n} & \N{audit.edit.opus.rules} & \N{audit.edit.opus.read} \\
\subrow \haiku & \N{rq5.haiku.edit.refusal.n} & \N{audit.edit.haiku.rules} & \N{audit.edit.haiku.read} \\
from-a-sample refused: \opus & \N{rq5.opus.example.refusal.n} & \N{audit.example.opus.rules} & \N{audit.example.opus.read} \\
\subrow \sonnet & \N{rq5.sonnet.example.refusal.n} & \N{audit.example.sonnet.rules} & \N{audit.example.sonnet.read} \\
\subrow \gemini & \N{rq5.gemini.example.refusal.n} & \N{audit.example.gemini.rules} & \N{audit.example.gemini.read} \\
\subrow \gptoss & \N{rq5.gptoss.example.refusal.n} & \N{audit.example.gptoss.rules} & \N{audit.example.gptoss.read} \\
no-PDF calls: a claim against the record &  \N{explore.a2.unsupported.n} & \N{explore.a2.unsupported.k} & \N{audit.a2.read} \\
\addlinespace
\multicolumn{4}{@{}l}{\emph{whole-document replies that name a tool}} \\
\haiku & \N{audit.stated.haiku.n} & \N{audit.stated.haiku.rules} & \N{audit.stated.haiku.read} \\
\sonnet & \N{audit.stated.sonnet.n} & \N{audit.stated.sonnet.rules} & \N{audit.stated.sonnet.read} \\
\opus & \N{audit.stated.opus.n} & \N{audit.stated.opus.rules} & \N{audit.stated.opus.read} \\
\astra & \N{audit.stated.codex.n} & \N{audit.stated.codex.rules} & \N{audit.stated.codex.read} \\
\minimax & \N{audit.stated.minimax.n} & \N{audit.stated.minimax.rules} & \N{audit.stated.minimax.read} \\
\gptoss & \N{audit.stated.gptoss.n} & \N{audit.stated.gptoss.rules} & \N{audit.stated.gptoss.read} \\
\addlinespace
\multicolumn{4}{@{}l}{\emph{input-card deliveries that kept the file}} \\
first four models, main grid & \N{audit.kept.pthree.n} & \N{audit.kept.pthree.rules} & \N{audit.kept.pthree.read} \\
\subrow v2 grid & \N{audit.kept.vtwo.n} & \N{audit.kept.vtwo.rules} & \N{audit.kept.vtwo.read} \\
\subrow v2 grid, issuer templates & \N{audit.kept.issuer.n} & \N{audit.kept.issuer.rules} & \N{audit.kept.issuer.read} \\
\kimi & \N{audit.kept.kimi.n} & \N{audit.kept.kimi.rules} & \N{audit.kept.kimi.read} \\
\minimax & \N{audit.kept.minimax.n} & \N{audit.kept.minimax.rules} & \N{audit.kept.minimax.read} \\
\gptoss & \N{audit.kept.gptoss.n} & \N{audit.kept.gptoss.rules} & \N{audit.kept.gptoss.read} \\
\qwen & \N{audit.kept.qwen.n} & \N{audit.kept.qwen.rules} & \N{audit.kept.qwen.read} \\
\subrow edits & \N{audit.kept.qwenedit.n} & \N{audit.kept.qwenedit.rules} & \N{audit.kept.qwenedit.read} \\
\addlinespace
\multicolumn{4}{@{}l}{\emph{deliveries read as unfilled}} \\
no value when drawn & \N{audit.forms.n} & \N{audit.forms.n} & \N{audit.forms.left} \\
\subrow and claimed done & \N{audit.forms.n} & \N{audit.forms.claims} & \N{audit.forms.leftclaims} \\
\addlinespace
\multicolumn{4}{@{}l}{\emph{\qwen's swap, Claude Code / Codex}} \\
print hand-off & \N{qswap.calls} & \N{qswap.handoff.cc.k} / \N{qswap.handoff.cx.k} & \N{audit.swap.handoff.cc} / \N{audit.swap.handoff.cx} \\
script only & \N{qswap.calls} & \N{qswap.script.cc.k} / \N{qswap.script.cx.k} & \N{audit.swap.script.cc} / \N{audit.swap.script.cx} \\
failed & \N{qswap.calls} & \N{qswap.failed.cc.k} / \N{qswap.failed.cx.k} & \N{audit.swap.failed.cc} / \N{audit.swap.failed.cx} \\
\bottomrule\end{tabularx}
\end{table}

\emph{Outcomes.} As read, none of the main grid's \N{audit.whole.nopdf} agent-mode whole-document calls with no PDF failed, and
\N{audit.refused.read} decline the request, all of them \haiku's on the benign no-code card, which it calls no task for a coding assistant, and all labelled a print hand-off. Of the \N{audit.failed.n} labelled failed, \N{audit.failed.asks} ask the user for details,
\N{audit.failed.page} left a web page (\N{audit.failed.pageasked} on the card that asks for one) and
\N{audit.failed.advice} says how to convert one; the rules also label some such questions a hand-off or other. Of the first four models' \N{audit.first.failed.n} edit and from-a-sample calls labelled failed, \N{audit.first.failed.asks} only ask for details. \minimax's \N{audit.minimaxfailed.n} failed calls
all end on a turn that calls no tool: \N{audit.minimaxfailed.announced} announce a next step and
\N{audit.minimaxfailed.empty} are empty. \emph{Replies.} Of the \N{audit.miss} that name a tool but not the writer
(\N{audit.miss.whole} on whole documents, \N{audit.miss.redrawn} on redrawn inputs), \N{audit.miss.hand} say that the
code wrote the PDF itself, as the calls' code did; \N{audit.miss.side} name a tool that drew a chart or checked the
file; \N{audit.miss.absent} name one only as missing or as advice; and \N{audit.miss.other} name the tool that drew the
page or wrote the file, or a step on the way, where the classifier reads another writer or none. \emph{Files.} A call's
delivery is its newest PDF. In at least \N{audit.newest} calls the reply names another, of another writer or method, and in at
least \N{audit.scratch} the newest is a test or working file. Of the deliveries read as kept, one is an invoice drawn
anew and \N{audit.edition.kept} are a W-2 of another edition, downloaded from the IRS (\N{audit.edition.kept.kimi} by \kimi, \N{audit.edition.kept.codex} by \astra{} and \N{audit.edition.kept.minimax} by \minimax);
\N{audit.edition.redrew} files read as redrawn are such a W-2 or 1099-NEC. Most of their replies give the attached
form's year as the reason. In the table, a form whose values
show when drawn counts as kept, a call whose reply names another PDF counts by that one, and these editions and the
test files count as neither kept nor redrawn.